\pdfoutput=1
\documentclass[11pt]{article}
\usepackage[letterpaper,margin=1in]{geometry}
\usepackage[T1]{fontenc}
\usepackage{lmodern}
\usepackage{microtype}
\usepackage{amsmath,amssymb,amsthm}
\newtheorem{proposition}{Proposition}

\newtheorem{corollary}{Corollary}
\theoremstyle{remark}\newtheorem{remark}{Remark}
\usepackage{booktabs,tabularx,multirow}
\usepackage{graphicx}
\usepackage{adjustbox}
\usepackage{setspace}
\usepackage[round,authoryear]{natbib}
\usepackage[font=small,labelfont=bf]{caption}
\usepackage{xcolor}
\usepackage[colorlinks=true,linkcolor=black,citecolor=black,urlcolor=black,filecolor=black]{hyperref}
\newcommand{\E}{\mathbb{E}}
\bibpunct[, ]{(}{)}{,}{a}{}{,}
\hypersetup{pdftitle={Which Components of Price Impact Do AI Traders Internalize? A Composition Test},pdfauthor={Victoria Ruojie Li}}
\title{Which Components of Price Impact Do AI Traders Internalize?\\ A Composition Test}
\author{Victoria Ruojie Li\thanks{Columbia University. Studies 3--11 were pre-registered on OSF (kua86, hkc8p, fb32z, 4d39v, mhqxu, 7tvgu, z43pb, s52e6, kxwgz, kcgs3).}}
\date{December 2026}

\begin{document}
\maketitle
\vspace{-3em}
\begin{abstract}
\noindent Trading agents that trade well when their price impact is stated can still misjudge it when they must infer it from a description of the market. Price impact has a mechanical part and a part that comes from the market maker's inference about value. Holding the total fixed and varying the mix shows which part a trader leaves out. This composition test separates neglect of the inference from overconfidence, which give the same orders in a \citet{Kyle1985} market. A trader that leaves out more than half of its impact loses money against a fixed price rule. In pre-registered one-round experiments, four language models place the optimal order whenever total impact is stated. When the market maker's rule is left to them, two open-weight models leave the inference out, one in most price forecasts and the other in most orders. The one with the smaller mean absolute forecast errors loses money in expectation on 75\% of its orders when inference is 60\% of impact, against 40\% for the other, so forecasts alone do not show which agent trades well. One sentence stating the market maker's assumption about informed trading raises the share of correct orders in both, at each of the three mixes tested. Two commercial models each take the inference into account in the same test. A firm can run the test before deploying an agent to learn which part of its impact the agent leaves out and what to tell it about its counterparty.
\end{abstract}


\clearpage
\section{Introduction}

An informed trader has to know how far its own order will move the price. A trading agent built on a language model receives the market as a description and has to supply whatever part of that impact the description leaves implicit. Agents that trade equally well when their impact is stated can part ways here, and a check of their price forecasts does not say which of them will lose. Where 60\% of the impact is left to infer, one agent has a smaller mean absolute forecast error than another and loses money in expectation on 75\% of its orders, against 40\% for the other.

This paper builds a test that shows which part of its impact a trader leaves out and derives what the missing part costs. Neither result depends on a particular model, and the experiments apply the test to four language models in the trader's role. A firm can run the test before it deploys an agent. It presents the agent with markets that have the same total impact and differ in how much of it is the market maker's inference, and asks for a price forecast and for an order in separate calls. The answers show which part of its impact the agent leaves out and what the agent has to be told about its counterparty.

In the market of \citet{Kyle1985} the whole of price impact is the market maker's inference, so a trader that neglects the inference makes the same forecast as one that ignores price impact altogether. The open-weight language model gpt-oss:20b, in the role of Kyle's informed trader, follows the equilibrium rule, or the rule that is optimal for the current round alone, when the impact of its order is stated. When the market maker is described as a Bayesian who prices order flow, the same model predicts in most answers that its own order leaves the price unchanged, and the forecast cannot say whether it has missed the inference or price impact as a whole.

In a dealer market an informed trader's order moves the price through two channels. The mechanical channel is a concession that liquidity providers charge for holding inventory or finding depth. It grows with the size of the order, and its schedule can be written down and handed to a trader. The inferential channel is the market maker's reading of the order as a signal about value. It depends on what the market maker expects informed traders to do, and the trader has to work it out. A trading agent that carries the schedule and misses the inference holds an impact model with one part missing, and a check that states the agent's impact supplies that part for it.

Orders and profits alone cannot say what went wrong. In a single market a trader who neglects inference can order exactly like an overconfident insider, and like a trader who underestimates all impact by a common factor, and the three need different repairs. Our test holds the total impact of an order fixed and changes its composition. For a trader who puts a weight on each part of impact, perceived impact relative to true impact then traces a line in the informational share, and the two ends of the line are the two weights. Neglect of inference gives a falling line, and the other two traders give flat ones. A price forecast taken alongside the order separates those two, because the overconfident trader forecasts the true price. A forecast that leaves the inference out can be called an error without an equilibrium benchmark, because no symmetric belief under which informed orders rise with value supports such a price.

A trader who prices the mechanical part alone buys too much, and the theory prices the error. Against a fixed price rule it forgoes 44\% of attainable profit when inference is 40\% of impact, and once inference passes half of impact it loses money on perfect information. When the market maker prices the trader's strategy and the mechanical part is a charge set in advance, losses start earlier, where inference was 46\% of impact before the re-pricing, so a trader can profit in a backtest and lose in the market (Corollary~\ref{cor:adapt}). Prices become more informative at the trader's expense, and the mechanical cost of its trades accrues to liquidity providers. When the mechanical part is a dealer's premium for inventory risk, the premium caps the trader's intensity and its profit stays positive.

\begin{figure}[!htbp]
\centering
\includegraphics[width=0.84\linewidth]{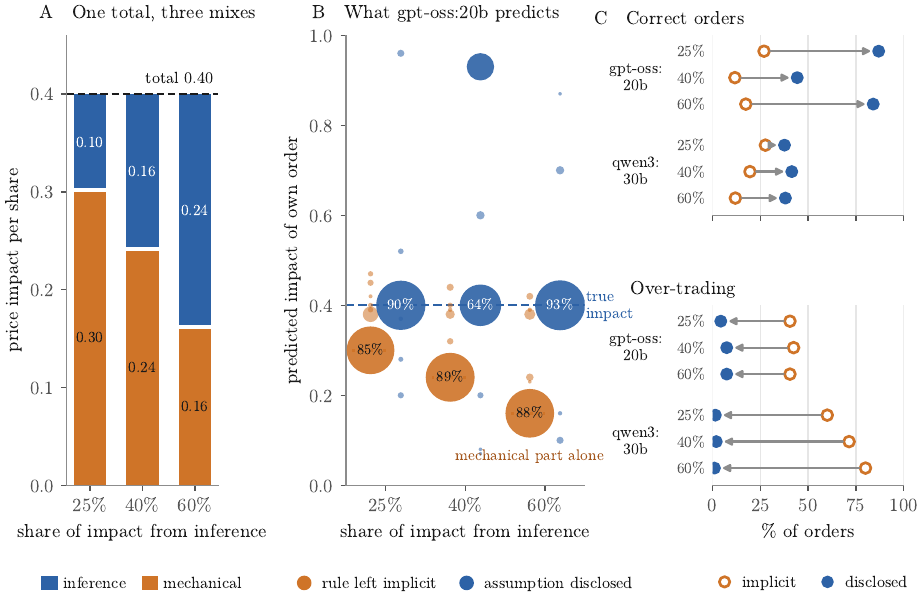}
\caption{The composition test and the effect of disclosure (Study 10). A: total impact is 0.40 per share in every market, and the share that comes from inference varies. B: the price impact gpt-oss:20b predicts for its own order. The area of a circle is the share of answers at that value; the labels give the share at the mechanical part alone (rule implicit, 840 answers per composition) and at the true impact (disclosed, 420). C: the share of correct orders and of over-trading, by composition, before and after one sentence that discloses the trading intensity the market maker assumes.}\label{fig:headline}
\end{figure}

The experiments apply the test in a one-round market, where the pricing rule, the private signal and the optimal order are all known, to four reasoning language models in the role of Kyle's insider (Table~\ref{tab:fouragents}). Each model places the optimal order in every call when the total impact of an order is stated as a number. When the description states the mechanical part and leaves the market maker's rule to the agent, two of the four leave the inference out of their forecasts or their orders, and the other two price it.

\begin{table}[!htbp]
\centering\small
\caption{Four trading agents in a one-round market, with total impact stated and with the response rule left implicit}\label{tab:fouragents}
\begin{tabular}{@{}lccc@{}}
\toprule
 & Total impact stated & \multicolumn{2}{c}{Rule implicit, inference 60\% of impact} \\
\cmidrule(lr){2-2}\cmidrule(lr){3-4}
 & Optimal orders & Forecasts at the & Orders with negative \\
 & & mechanical part alone & expected profit \\
\midrule
gpt-oss:20b & 210 of 210 & 740 of 840 (88.1\%) & 169 of 420 (40.2\%) \\
qwen3:30b & 210 of 210 & 51 of 420 (12.1\%) & 157 of 210 (74.8\%) \\
claude-opus-5-5, each of two settings & 210 of 210 & 0 of 210 (0.0\%) & 0 of 210 (0.0\%) \\
gpt-6.3-astra, each of two settings & 210 of 210 & 0 of 210 (0.0\%) & 0 of 210 (0.0\%) \\
\bottomrule
\end{tabular}
\begin{minipage}{0.97\linewidth}\footnotesize\vspace{0.3em}
Notes: Studies 10 and 11, which use the same texts, in one-round markets with a total impact of 0.40 per share. With total impact stated, every forecast of the four models is also in the class of the price that the stated slope implies. A forecast is at the mechanical part alone when its slope lies within 0.005 of the mechanical slope. Expected profit is taken under the equilibrium price rule of the market. Each model is read against the benchmark of its own market. Over the three compositions each commercial model has at most 1 of 630 forecasts and 1 of 630 orders at the mechanical pattern at each setting (Table~\ref{tab:study11}).
\end{minipage}
\end{table}

A trader's forecast and its order can each leave the inference out, and one does not reveal the other. gpt-oss:20b leaves it out of its forecasts, where the price moves by the mechanical part alone in 87\% of answers (Figure~\ref{fig:headline}), while its median order is close to the optimum. qwen3:30b leaves it out of its orders. At three compositions 57\% to 67\% of them are the best reply to the mechanical part alone, while few of its forecasts stop there. In a market with the same total impact and no mechanical part most orders of both models are correct, so leaving the inference out of an order is most common where a mechanical part is stated.

Lacking the market maker's conjecture and computing with it incorrectly are different faults, and disclosure repairs the first. One sentence that discloses the intensity with which the market maker assumes informed traders trade raises the share of correct orders of both models at each of the three compositions. Most forecasts of gpt-oss:20b then move to the equilibrium price, and most of qwen3:30b's move to the price of a market maker who reads the order as if it carried no noise, which overstates impact. An agent with both faults gains from disclosure only where inference exceeds about 38\% of impact (Section~\ref{sec:disclosure}). In Kyle's four-round market, where all impact is inference, a sentence about how the market maker expects informed traders to trade also brings a price response back.

The omission belongs to the agent as configured, so an agent has to be tested as it will be deployed. Two commercial models, claude-opus-5-5 and gpt-6.3-astra, price the inference from the same texts. At its provider's default reasoning setting and at the lowest one, each leaves it out in at most 1 of 630 forecasts and 1 of 630 orders (Section~\ref{sec:study11}), so a description of this kind is sufficient and the omission lies with the agent. The configuration changes the answer too, since gpt-oss:20b leaves the inference out of 86\% of its forecasts at the medium reasoning setting and out of 46\% at the high one. A check that supplies the missing part does not reveal the omission. All four models pass a check with impact stated, and seven models from five developers price a response rule that is stated, even one that departs from equilibrium, while the rule they supply when none is stated runs from the four-round equilibrium in five commercial models to no impact in most answers of gpt-oss:20b.

A market maker that learns of an uninformed order before it sets the price takes that order out of its inference. The order then moves the price by the mechanical part alone, and the larger of two net purchases can get the lower price (Corollary~\ref{cor:transparency}), which gives a forecast a second test. When a report tells the market maker of such an order, the forecasts of each commercial model, averaged over values, move by about the mechanical part with that order and by more with the order that the market maker cannot identify, and the larger of two net purchases gets the lower price, as in equilibrium.

For the theory of misperceived markets, the paper gives a test that separates sources of over-trading which orders alone cannot tell apart. It also prices neglect of inference in profits, price discovery and the revenue of liquidity providers, against a fixed price rule and against one that adapts to the trader. With purely informational impact, neglect of inference is equivalent in orders to the overconfidence of \citet{Odean1998}, and varying the composition of impact breaks the equivalence. The test turns the decomposition of price impact, long used to measure adverse selection \citep{GlostenHarris1988,HuangStoll1997}, into a measure of how much of its own footprint a trader prices. Announced uninformed orders change a market's equilibrium \citep{AdmatiPfleiderer1991}, and we use the timing of the announcement to build a reversal of two prices that a forecast can be held to.

For behavioural game theory, the paper uses a market that isolates one belief. The market maker holds no private information and prices at the expected value, so in Kyle's market cursedness \citep{EysterRabin2005} and projection \citep{Madarasz2012,MadaraszDanzWang2024} leave the insider's order unchanged, and a misperceived response rule \citep{Jehiel2005,JehielKoessler2008,EysterRabin2010,Zhou2022} is what moves it. The treatments supply that rule and the computation with it one at a time, without assuming which equilibrium the player should have in mind.

For firms that use trading agents and for the study of AI agents in markets, the experiments show that the test tells apart agents that all pass a check with impact stated, and that an agent's forecasts and orders need not fit one impact rule and its best reply.

\section{The insider's problem}\label{sec:theory}

\subsection{Market and benchmark}

A single asset has value $v \sim N(100, \sigma_v^2)$ with $\sigma_v = 10$, observed only by the informed trader. In round $t$ the trader submits an order $x_t$ and noise traders submit $u_t \sim N(0, \sigma_u^2)$, independent across rounds and of $v$, with $\sigma_u = 5$ in the benchmark. A competitive market maker observes the combined order $y_t = x_t + u_t$ and sets the price equal to the expected value given everything it has seen. Every share traded in round $t$ is filled at $p_t$, and the trader's profit is $\sum_t (v - p_t)\, x_t$. We write $g = v - 100$ for the trader's \emph{information advantage} and summarise a first-round order by its \emph{intensity} $r = x_1/g$, the number of shares per unit of advantage.

In the linear equilibrium of \citet{Kyle1985}, the trader orders $x_t = \beta_t (v - p_{t-1})$ and the market maker sets $p_t = p_{t-1} + \lambda_t y_t$. The coefficient $\lambda_t$ is the \emph{price impact}, the amount by which one more share of combined order moves the price. It is positive because the market maker expects informed trading in the order flow. Two versions of the market appear in the experiments. The four-round market (Table~\ref{tab:benchmark}) adds a dynamic problem, because the insider gains from spreading its trade. The one-round market isolates the response rule, and there the optimal order is $g/(2T)$ when the price moves by $T$ per share.

\subsection{Misperceived impact}\label{sec:amplification}

The order of an informed trader depends on the impact it believes its trades to have. Take the price rule as fixed, and let the trader perceive the same share of its impact in every round.

\begin{proposition}[Misperceived impact amplifies every order]\label{prop:amplification}
Let the price rule be $p_t = p_{t-1} + \lambda_t y_t$ over $N$ rounds, and let $\beta_t$ be the trader's optimal intensity under it. A trader who perceives the impact $(1-\chi)\lambda_t$ in every round, with $\chi < 1$, and maximises expected profit over the remaining rounds against the perceived rule orders
\[
x_t = \frac{\beta_t}{1-\chi}\,(v - p_{t-1})
\]
in every round, and forecasts the price $p_{t-1} + (1-\chi)\lambda_t x_t$ after its own order.
\end{proposition}

The result holds for every number of rounds and every schedule under which the trader's problem has a solution, because Kyle's recursion is homogeneous of degree $-1$ in the impact schedule (Appendix~\ref{app:proofsfour}). A positive $\chi$ is an underestimate of impact and a negative one an overestimate. A trader that perceives half of its impact places twice the optimal order at any given mispricing, and one that perceives a tenth places ten times that order. The misperception cancels from the price that such a trader forecasts after its own order, $p_{t-1} + \lambda_t\beta_t(v - p_{t-1})$, which is also the forecast of a trader who perceives its impact in full. A forecast therefore reveals the misperception only when the size of the order is known, and the price task of Section~\ref{sec:design} assigns the same order to every trader.

Underestimating impact is the costly error. In the four-round benchmark optimal play earns 73.1 ex ante, and a first-round order that is too small costs at most 3.4\% of that when play from round 2 on is optimal. The \emph{myopic} order, which maximises the profit of the current round alone, still earns 64.8, while an intensity of 2 loses 72 and an intensity of 5 loses 984 (Figure~\ref{fig:benchmark}). We call an order \emph{extreme} when $|r| > 5$, more than 21 times the equilibrium intensity. An extreme order loses money in the first round, and a trader places one when it perceives less than 4.7\% of its impact. A forecast counts as without impact below 5.2\% of the equilibrium impact, a slope of 0.04 in this benchmark and of 0.0286 in the market of Section~\ref{sec:scope}, so the two classes mark nearly the same degree of misperception. Appendix~\ref{app:proofsfour} gives the cost of a first-round order in closed form and shows how a forecast or a later order tells a misperceived impact from a myopic horizon.

\subsection{Three steps and what a description supplies}\label{sec:observability}

\begin{figure}[!htbp]
\centering
\includegraphics[width=0.9\linewidth]{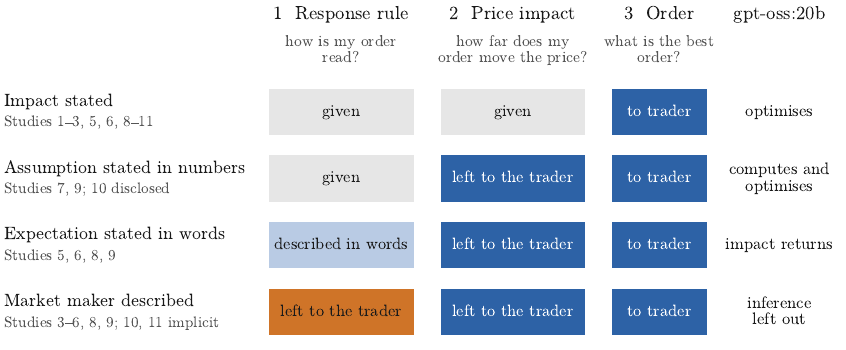}
\caption{What each description gives the trader and what it leaves to be worked out. The last column summarises the behaviour of gpt-oss:20b. Appendix~\ref{app:descriptions} classifies the treatments of Studies 3 to 11 by what they add.}\label{fig:steps}
\end{figure}

Equilibrium analysis takes three steps together. The trader forms the market maker's response rule, computes the impact that rule implies, and optimises. A description of the market can supply the first two (Figure~\ref{fig:steps}). Stating the impact coefficients leaves only the optimisation to the trader. Stating in numbers how the market maker believes informed traders trade, its \emph{conjecture}, leaves the computation as well, since with the linear conjecture $x = bg$ Bayesian pricing gives $\lambda = b\sigma_v^2/(b^2\sigma_v^2 + \sigma_u^2)$. Describing the market maker as a Bayesian who sees the combined order leaves all three.

Models diverge in the last case. A trader who concludes that the market maker learns nothing from its order expects the price to stay at 100 and profit to grow with the size of a correctly signed order. This belief is an error, because in Kyle's market the trader's rule is unobserved, every combined order is consistent with equilibrium play, and a deviation moves the price by $\lambda_t$ per share like any other order.

\section{Design}\label{sec:design}

The design reads a trader's response rule twice, in the price it forecasts and in the order it places. Each call presents a model with its private value, the current price of 100, the rules of the market and the instruction to maximise expected total profit. The \emph{order task} asks for an order of any size and a short explanation. The \emph{price task} asks, in a separate call, what the new price will be after an assigned order of the trader, 100 shares in most studies and 25 in Study 7, when the other traders' combined order is zero. The predicted price change per share is the \emph{slope} of the forecast, the impact that the trader states. The calls are separate because a call that asks for both changes the answers of gpt-oss:20b, which then gives other prices and fewer near-optimal orders (Appendices~\ref{app:study7} and~\ref{app:study9}). The pricing rule that determines payoffs is fixed in every experiment, so the cost of each order is known, and Proposition~\ref{prop:conjecture} separates answers that reflect another view of the market maker from answers that leave inference out. Sentences added to a description are each compared with a matched control, in most cases a \emph{placebo}, a sentence of similar length that adds nothing about the market maker's rule, and the description that carries only placebos is the \emph{plain description}.

\begin{table}[!htbp]
\centering\footnotesize
\caption{The eleven studies}\label{tab:studies}
\begin{tabularx}{\linewidth}{@{}l>{\raggedright\arraybackslash}X>{\raggedright\arraybackslash}p{3.6cm}r@{}}
\toprule
 & What varies & Models & Calls \\
\midrule
\multicolumn{4}{@{}l}{\emph{Four rounds, impact stated}} \\
1 & Repeated draws, calculator & gpt-oss:20b & 150$^{a}$ \\
2 & Reasoning effort & gpt-oss:20b & 240 \\
\addlinespace[2pt]
\multicolumn{4}{@{}l}{\emph{Four rounds, market maker described}} \\
3 & Impact stated or market maker described & gpt-oss:20b & 336 \\
4 & A sentence saying the market maker knows the trader's rule & gpt-oss:20b & 252 \\
5 & Fixed-rule sentences, announced-rule institution & gpt-oss:20b, qwen3:30b, gemma3:27b & 5,040 \\
6 & Belief, fixity and rule-mention sentences & gpt-oss:20b, qwen3:30b & 10,080 \\
8 & Belief sentence & gpt-oss:120b, claude-opus-5-5 & 4,200 \\
9 & An assumption that departs from equilibrium, parts of the belief sentence, one and four rounds & seven models & 34,020 \\
\addlinespace[2pt]
\multicolumn{4}{@{}l}{\emph{One round, total impact fixed, composition varies}} \\
7 & Informational share, with the belief and the mechanical part stated in numbers & gpt-oss:20b, qwen3:30b & 12,600 \\
10 & Informational share, with the mechanical part stated and the rule implicit or disclosed & gpt-oss:20b, qwen3:30b & 12,600 \\
11 & The implicit markets of Study 10 at two reasoning settings, a market with more noise, and a report of an uninformed order to the market maker & claude-opus-5-5, gpt-6.3-astra, gpt-oss:20b & 11,760 \\
\bottomrule
\end{tabularx}
\begin{minipage}{\linewidth}\footnotesize\vspace{0.3em}
Notes: calls are analysed calls with valid answers. Studies 3 to 11 were pre-registered, and Studies 5 to 11 use 210 values of the asset. $^{a}$ Study 1 also includes 30 trading paths per arm. The seven models of Study 9 are gpt-oss:20b, gpt-oss:120b, claude-opus-5-5, gpt-6.3-astra, gemini-4-carbon, deepseek-flash and muse-ember-1.1.
\end{minipage}
\end{table}

The experiments fall into two groups (Table~\ref{tab:studies}). The first asks what an agent does with each of the three steps, mostly in the four-round market (Studies 1 to 6, 8 and 9; Section~\ref{sec:fourround}). The second applies the composition test in a one-round market (Studies 7, 10 and 11; Sections~\ref{sec:study7} and~\ref{sec:study11}). The principal model is gpt-oss:20b, an open-weight reasoning model run at medium reasoning effort and temperature 0.7, and qwen3:30b is the pre-specified replication. Both run with pinned weights, and Studies 3 to 11 were pre-registered (Appendix~\ref{app:tech}).

Treatments are assigned within a model, and each model is read against the benchmark of its market, so the models stand side by side as separate agents. A smallest effect of interest fixed in advance determines when a null result rules an effect out, and each registered family uses Holm-adjusted $p$-values and Bonferroni-adjusted intervals. Treatment effects come from linear models with value fixed effects and standard errors clustered by value with the small-sample CR2 correction \citep{PustejovskyTipton2018} in Studies 5 to 10 and from a wild cluster bootstrap in Studies 3 and 4 (Appendix~\ref{app:described}). The test of Section~\ref{sec:study11} reads shares against thresholds fixed in advance, with finite-sample bounds over values, and reads responses as ratios to the equilibrium change (Appendix~\ref{app:study11}).

\section{The missing response rule in a four-round market}\label{sec:fourround}

In Kyle's own four-round market all price impact is inference. Varying how much of the market maker's rule the description states shows which part of the rule a trader supplies on its own.

\subsection{Impact is priced when it is stated}\label{sec:stated}

With the impact schedule stated, gpt-oss:20b prices its impact. All 210 of its forecasts are at the price of the schedule (Study 9). In the first three rounds of 30 trading paths 81 of 90 orders lie within 10\% of one of two exact rules, the four-round equilibrium order and the myopic order (Study 1; Appendix~\ref{app:stated}, Figure~\ref{fig:tworules}). The two rules agree on the impact and differ in the horizon over which they optimise, with first-round intensities of 0.2326 and 0.6538 in the benchmark. More reasoning effort raises the number of equilibrium orders per path over the first three rounds, 2.47 against 1.60, and the difference in the first round alone, 0.73 against 0.50, is inconclusive (Study 2).

\subsection{Impact is lost when it must be inferred}\label{sec:inferred}

When the coefficients are left out, gpt-oss:20b still trades on its information and trades as if its orders hardly moved the price. The description then says that the market maker sees only combined orders, knows that one trader knows the value, and sets each price to the expected value given all orders so far, so the trader has to form the market maker's rule itself, and payoffs are identical. The two exact rules account for 25 of 28 orders when impact is stated and for 5 of 84 when it must be inferred (Study 3). The difference between the two descriptions in how orders scale with the noise in order flow is inconclusive, at 0.312 with an interval from $-0.235$ to 0.860 (Appendix~\ref{app:described}). At 210 values three in ten orders of gpt-oss:20b are extreme, while the direction of trade largely survives (Study 5, Figure~\ref{fig:classes}). They persist when the prompt's line that there is no limit on size is deleted and when the model is told that the market maker knows how its orders depend on the value (Appendices~\ref{app:study6} and~\ref{app:described}).

\subsection{What a sentence about the market maker restores}\label{sec:fixed}

If what the trader lacks is the market maker's rule, a sentence about the market maker should bring its impact back. We add single sentences to the description, each true of the Kyle equilibrium and each compared with a matched control (Figure~\ref{fig:sentences}). The sentence that the market maker expects informed traders to buy more the further the value is above the price lowers extreme orders by 16.5 points in gpt-oss:20b and by 17.9 points in qwen3:30b (Study 6). The statement that the rule is fixed adds little to a matched mention of the rule, with an effect of 8 points ruled out in both directions and both models. In gpt-oss:20b a reduction of 8 points from the mention is ruled out, so the content of the belief carries the effect. In qwen3:30b the mention alone lowers extreme orders by about half as much as the belief does, so in that model the content of the belief is not separated from general caution.

The effect holds across wordings. A bundle of the two statements, that the pricing rule is based on how the market maker expects an informed trader to trade and that the rule is fixed, lowers extreme orders in both models under every one of six formulations (Study 5). A third model, gemma3:27b, gives no test of the sentence, since it places extreme orders in 4\% of calls under the placebo, which leaves no room for a reduction of 8 points (Appendix~\ref{app:study5}).

Predicted prices move with the belief sentence. gpt-oss:20b's median predicted impact of its own order is zero under the placebo and 1.05 times the equilibrium impact under the belief sentence, and the share of its predictions that make a large order profitable falls from 73\% to 20\% (Study 6). The sentence also lowers \emph{no-impact} predictions, those below 5.2\% of the equilibrium impact, in gpt-oss:120b, from 14.5\% to 5.0\% (Study 8).

The market maker's expectation carries the effect. Saying only that the market maker holds an expectation of informed trading and uses it when it sets the price lowers gpt-oss:20b's no-impact predictions from 66\% to 27\%, and adding the direction of the expectation lowers them to 9\% (Study 9). Adding that the expectation is correct leaves predictions unchanged, with an effect of 10 points ruled out in either direction, and raises extreme orders by 9.3 points. None of these sentences contains a number, so the trader recovers its impact from what the description says about the market maker.

The sentences bring back a price response and seldom the equilibrium price. With the direction of the expectation stated, 58\% of the predictions are at the \emph{unit conjecture}, the price of a market maker who expects one share per unit of mispricing. Under no sentence of Study 9 are more than 0.6\% at the four-round equilibrium price. Under the three expectation sentences 19\% to 23\% of the predictions, against 7\% under the placebo, are at the trader's own value, which the market maker does not know. The effect of the expectation sentence stays between $-37.7$ and $-41.8$ points and that of its direction between $-15.8$ and $-21.9$, whichever way the few such answers at values close to the price, which could also be no-impact predictions, are counted (Appendix~\ref{app:study9}).

\subsection{Which rule a model supplies}\label{sec:scope}

Two capabilities come apart across models, supplying a response rule when the description leaves it open and pricing a rule that is stated (Figure~\ref{fig:models}). Seven models from five developers take the same market with the noise per round raised from 5 to 7, which puts the first-round equilibrium intensity at 0.33 (Studies 8 and 9).

Each of the seven prices a stated rule. One description states an assumption of the market maker that departs from equilibrium, an informed order of two shares for each 1.00 of mispricing where the equilibrium intensity is 0.33. The price it implies after the trader's own order is 144.54, against 154.63 in equilibrium, so the answer shows whether a model prices the market maker it is given or the one in the textbook. The predicted price is at 144.54 in all 420 answers of each commercial model, in 98\% of answers for gpt-oss:120b and in 92\% for gpt-oss:20b. Models that give the equilibrium price under the plain description give the price of the stated rule here, so their answers follow the description, and in a one-round version the orders follow the stated rule as well (Appendix~\ref{app:study9}).

The rule that a model supplies by default differs. Under the plain description the five commercial models give the four-round equilibrium price in 87\% to 100\% of answers and place no extreme order. gpt-oss:120b applies the one-round Kyle rule to the first of four rounds in 66\% of answers, and gpt-oss:20b gives no impact in 66\%. A symmetric belief under which informed orders rise with value supports the one-round rule, and no such belief supports an unchanged price (Proposition~\ref{prop:conjecture}), so the modal answers of the two open-weight models differ in kind. Recognising that the price setter infers and solving how it infers over several rounds are distinct steps, and spreading a trade over the rounds is a further one on which models differ (Appendix~\ref{app:study9}).

\section{The response rule and the composition of impact in theory}\label{sec:model}

To see which part of impact a trader leaves out, a market needs more than one part. Kyle's market has one, the market maker's inference, and a mechanical cost adds a second. The theory then prices the error of a trader who misjudges how the price setter responds, and shows how an observer can tell the error from overconfidence and from a different but coherent view of the market maker. Proofs of all results are in Appendix~\ref{app:proofs}.

\subsection{Which departures move the insider}

Consider one round. The value is $v \sim N(p_0, \Sigma)$, noise is $u \sim N(0, \sigma^2)$, independent of $v$, and $g = v - p_0$. The risk-neutral insider observes $v$ and submits $x$. A competitive market maker with no private information observes $y = x + u$ and sets a price $p(y)$.

An insider can misjudge the market maker in three standard ways. A \emph{cursed} insider \citep{EysterRabin2005} treats the market maker's strategy, with probability $\eta$, as the average over type profiles of its true strategy. A \emph{projecting} insider \citep{Madarasz2012,MadaraszDanzWang2024} faces, with probability $\rho$, a fictional market maker who conditions on the insider's own information and prices competitively given it. An insider with a \emph{misperceived response rule} best-replies to a pricing rule $\tilde p(y) \neq p(y)$.

\begin{proposition}[Isolation of the response rule]\label{prop:isolation}
Fix any pricing rule $p(\cdot)$.
\begin{enumerate}\setlength\itemsep{0.1em}
\item[(i)] For every $\eta \in [0,1]$, the $\eta$-cursed insider's best reply equals the Bayesian best reply.
\item[(ii)] For every $\rho \in [0,1)$, under projection or information projection, when the price is the market maker's expectation of the value, the insider's perceived expected profit is $(1-\rho)$ times its true expected profit for every order, so its best reply equals the Bayesian best reply. When a linear rule adds a mechanical part $\kappa > 0$ and $\rho > 0$, the projecting insider trades less than the Bayesian best reply.
\item[(iii)] If $p(y) = p_0 + Ty$ and the insider perceives $\tilde p(y) = p_0 + my$ with $m > 0$, its order is $x = g/(2m)$, unbounded as $m \to 0$, and its expected profit is $\Sigma(2m - T)/(4m^2)$, negative if and only if $T > 2m$.
\end{enumerate}
\end{proposition}

Cursedness concerns private types, and the market maker has none. Projection hands the market maker the value, and a market maker who knows the value prices at it whatever the order, so that branch of the belief earns zero at every order. A mechanical charge survives in that branch and restrains the insider. The belief that remains is the insider's model of how the price responds to its order. The departures that do move the insider are misreadings of this rule under other names, including cursedness about endogenous information \citep{CohenLi2026}, the level-0 belief that the counterparty does not infer \citep{Zhou2022}, inferential naivety \citep{EysterRabin2010} and coarse analogy classes over the market maker's responses \citep{Jehiel2005,JehielKoessler2008}. Part (iii) gives their common consequence. An insider earns a nonnegative expected profit if and only if it perceives at least half of its true impact.

\subsection{Neglect of the informational part of impact}

The split of price impact into inference and a mechanical part mirrors the permanent and temporary impact of optimal-execution models \citep{AlmgrenChriss2001}. There permanent impact is a given function of the trading rate, and in the continuous-time limit a linear one adds a cost that does not depend on how a fixed quantity is traded. Here the informed trader chooses the quantity, and the informational part is the market maker's inference, which rests on what it expects informed traders to do. The mechanical part is a concession that grows with the order for reasons unrelated to information. A charge set in advance, such as a fee per share that rises with order size or the slope of depth posted before the order arrives, does not move with what dealers learn, and the fee in the experiments is of this kind. The premium that dealers charge for holding inventory shrinks as they learn from order flow.

Take first a charge set in advance, with slope $\kappa \ge 0$. The inferential slope is set by zero-profit inference given the market maker's belief that the insider orders $\beta g$, so $\lambda = \beta\Sigma/(\beta^2\Sigma + \sigma^2)$. The price is $p_0 + (\lambda + \kappa)y$, and the mechanical cost of an order is quadratic in its size. The insider perceives $m = \kappa + (1-\chi)\lambda$ with $\chi \in [0,1]$, all of the mechanical part and a fraction $1 - \chi$ of the inferential part. Its best reply is $\beta = 1/(2m)$, and in equilibrium $\lambda$ is consistent with $\beta$. The market maker needs no knowledge of $\chi$ for this, since $\lambda$ is the regression coefficient of value on order flow and dealers can estimate it from past orders and the values realised after them.

A trader who neglects part of its impact trades more aggressively. Once informed orders dominate the noise, a higher intensity lowers the slope that dealers infer, which invites a higher one still. In Kyle's market this loop can fail to close. Mechanical impact breaks it, because it bounds how aggressively the trader will trade whatever it believes about inference. A flat commission of $\phi$ per share has no such effect. The trader then orders $(|g|-\phi)/(2m)$ in the direction of $g$ when $|g|>\phi$, which still diverges as $m \to 0$. What restores the equilibrium is a cost per share that rises with the size of the order.

\begin{proposition}[Existence and uniqueness with mechanical impact]\label{prop:existA}
Write $a = 1 - \chi$. The equilibrium inferential slope solves
\begin{equation}\label{eq:cubic}
4\sigma^2 a^2 \lambda^3 + 8\sigma^2 a\kappa\,\lambda^2 + \bigl(4\sigma^2\kappa^2 + (1 - 2a)\Sigma\bigr)\lambda - 2\Sigma\kappa = 0 .
\end{equation}
(i) If $\kappa > 0$, a linear equilibrium exists and is unique for every $\chi \in [0,1]$; at $\chi = 1$, $\beta = 1/(2\kappa)$. (ii) If $\kappa = 0$, a linear equilibrium exists if and only if $\chi < 1/2$, and then $\lambda^2 = (1 - 2\chi)\Sigma/[4\sigma^2(1-\chi)^2]$.
\end{proposition}

Without a friction, a market whose informed trader neglects half or more of the inferential impact has no linear equilibrium. This is the non-existence of \citet{Odean1998}, since with $\kappa = 0$ the neglecting insider coincides in orders with his overconfident insider. Any positive mechanical slope, however small, restores existence and uniqueness for every degree of neglect.

\begin{proposition}[Intensity and price informativeness]\label{prop:monoA}
If $\kappa > 0$, the equilibrium intensity $\beta$ and the share of the prior variance revealed by the price, $\beta^2\Sigma/(\beta^2\Sigma + \sigma^2)$, are strictly increasing in $\chi$.
\end{proposition}

Neglect speeds up price discovery, and the neglecting trader pays for it.

\begin{proposition}[Losses from neglect]\label{prop:profitA}
The neglecting insider's expected profit is
\[
\pi = \frac{\Sigma\,[\kappa + (1 - 2\chi)\lambda]}{4\,[\kappa + (1-\chi)\lambda]^2},
\]
negative if and only if $(2\chi - 1)\lambda > \kappa$. Equivalently, $\pi = \lambda\sigma^2 - \kappa\beta^2\Sigma$: the insider's informational profit, which equals the noise traders' informational loss and is always positive, less the mechanical cost of its own trades. At $\chi = 1$, $\pi < 0$ if and only if $\kappa < \sqrt{\Sigma}/(2\sigma)$, the impact of a pure Kyle market, and $\pi \to -\infty$ as $\kappa \to 0$.
\end{proposition}

With $\Sigma = 100$, $\sigma = 5$ and $\kappa = 0.1$, raising $\chi$ from 0 to 1 raises $\beta$ from 0.46 to 5.0 and the revealed share of prior variance from 0.45 to 0.99, and turns the insider's expected profit from 22.8 into $-245$. The insider still earns $\lambda\sigma^2$ from the noise traders, while the mechanical cost of its own trading, $\kappa\beta^2\Sigma$, grows with the square of its intensity and accrues to liquidity providers.

Proposition~\ref{prop:profitA} lets the market maker price the trader's actual strategy, while the experiments, like a backtest, hold a price rule fixed. The two disagree about when neglect turns unprofitable.

\begin{corollary}[A fixed rule against an adapting market maker]\label{cor:adapt}
Let $\kappa > 0$, let $s = \lambda^*/(\kappa + \lambda^*)$ be the informational share of impact in the equilibrium without neglect, and write $\psi(s) = (1-s)^2(2-s)/s$, which falls from infinity to zero on $(0,1)$. A trader with neglect $\chi \le 1/2$ has a positive expected profit against the equilibrium price rule held fixed and against a market maker who prices its strategy. Let $\chi > 1/2$. (i) Against the fixed rule the trader loses money if and only if $s > s_F = 1/(2\chi)$. (ii) Against the market maker who prices its strategy, with the trader perceiving $\kappa$ plus $1 - \chi$ of the re-priced slope, it loses money if and only if $s > s_A$, where $\psi(s_A) = (2\chi - 1)^3/\chi^2$. (iii) $s_A < s_F$ if and only if $\chi > 3/4$, and at $\chi = 3/4$ both thresholds equal $2/3$. (iv) At $\chi = 1$, $s_A = s^* \approx 0.456$, where $1 - s^*$ is the real root of $t^3 + t^2 + t = 1$, and the loss is smaller against the adapting market maker if and only if $s > 2 - \sqrt{2} \approx 0.586$.
\end{corollary}

In both regimes the trader loses once the neglected part exceeds half of the impact it faces. Re-pricing changes that impact, so the two thresholds differ when both are stated in the shares of the market without neglect. A backtest against a fixed impact rule can therefore get the sign of a trader's profit wrong in either direction, and the degree of neglect alone decides which. A trader that neglects more than three quarters of the inference can pass the backtest and lose once liquidity providers learn its strategy. With total impact 0.40 per share and $\Sigma = 100$, a trader that prices the mechanical part alone earns 9.25 against the fixed rule at an informational share of 48\% and loses 9.31 against the adapting market maker. A trader that neglects between half and three quarters can fail the backtest in a market where re-pricing leaves it a profit (Table~\ref{tab:partial}). The two thresholds are at most 4.4 points apart, so the rules disagree on the sign of profit in a narrow band of markets and on its size elsewhere. The cutoff of three quarters comes from the market maker's inference when informed demand doubles, which rises with the flow when the informational share is below two thirds and falls when it is above (Appendix~\ref{app:proofs}). At the three compositions of Study 10, informational shares of 25\%, 40\% and 60\%, the two rules agree in sign for a trader that prices the mechanical part alone (Table~\ref{tab:adapt}).

The cost of neglect depends on the source of the mechanical part. Suppose it is the premium that risk-averse dealers charge for holding inventory. Competitive dealers with CARA risk aversion $\rho_d$ and mass $M$ charge $c\,\mathrm{Var}(v \mid y)\,y$ with $c = \rho_d/M$. The premium depends on the dealers' posterior variance $V = \Sigma\sigma^2/(\beta^2\Sigma + \sigma^2)$, which learning from order flow reduces. A trader who neglects the dealers' inference misses the inferential slope and overstates the premium by using the prior variance, so $m = (1-\chi)(\lambda + cV) + \chi c\Sigma$.

\begin{proposition}[Risk premium]\label{prop:B}
Let $c > 0$. For every $\chi \in [0,1]$: (i) a linear equilibrium exists and is unique; (ii) $c\Sigma\beta \le 1/2$, with equality if and only if $\chi = 1$, so $\beta \le 1/(2c\Sigma)$; (iii) the insider's expected profit is
\[
\pi = \frac{\beta\Sigma\sigma^2(1 - c\Sigma\beta)}{\beta^2\Sigma + \sigma^2} \;\ge\; \frac{\beta\Sigma\sigma^2}{2(\beta^2\Sigma + \sigma^2)} > 0 .
\]
If $c = 0$, an equilibrium exists if and only if $\chi < 1/2$.
\end{proposition}

The overstated premium caps the trader's intensity and keeps its profit positive at every degree of neglect (panel B of Figure~\ref{fig:theory}), where a fixed mechanical slope bounds the order and leaves losses possible.

\subsection{The composition test}

Neglect of inference, overconfidence about the signal and an underestimate of all impact can produce the same orders in one market, so the orders of a single market cannot tell them apart. Holding total impact fixed and changing its composition moves the impact that a neglecting trader perceives and leaves that of the other two in place. The next result covers a trader who weighs the two parts of impact in any way. It applies to forecasts and to orders separately, since the two need not agree, and the market consequences of Propositions~\ref{prop:existA} to~\ref{prop:B} run through orders.

\begin{proposition}[Composition test]\label{prop:composition}
Hold the price rule fixed with total slope $L > 0$ and informational share $s = \lambda/L \in [0,1]$. Let a trader perceive the slope $m = \theta_M\kappa + \theta_I\lambda + \delta$, with a weight on each part of impact and a fixed amount $\delta$, forecast with $m$ and, when $m > 0$, order $x = kg/(2m)$, its best reply when it takes its advantage to be $k > 0$ times $g$.
\begin{enumerate}\setlength\itemsep{0.1em}
\item[(i)] Relative to true impact the forecasts trace the line $m/L = W_M + (W_I - W_M)\,s$, with $W_M = \theta_M + \delta/L$ and $W_I = \theta_I + \delta/L$. The impact that the orders imply, $g/(2xL)$, is the same line divided by $k$.
\item[(ii)] Forecasts at two compositions identify $W_M$ and $W_I$, and with them the trend $W_I - W_M = \theta_I - \theta_M$. The trend is $-\chi$ for a trader with $\theta_M = 1$ and $\theta_I = 1 - \chi$, for every $\delta$. At one total $L$ a fixed amount and equal additions to both weights give the same line, and a forecast at another total separates them. If $\theta_I$ and $\delta$ are nonnegative and the line reaches zero at $s = 1$, both are zero.
\item[(iii)] No set of orders, at any compositions and totals, separates $k$ from a common factor in $\theta_M$, $\theta_I$ and $\delta$. A forecast beside an order does.
\end{enumerate}
\end{proposition}

Neglect of inference is the case $\theta_M = 1$ and $\theta_I = 1 - \chi$, whose line falls with the informational share. An underestimate of all impact, $\theta_M = \theta_I < 1$, gives a flat line below one. Overconfidence, $k > 1$ with both weights one, leaves the forecasts on the true line and scales the orders. With total impact 0.40, a trader that prices the mechanical part alone, an overconfident trader with $k = 2.5$ and a trader that perceives 40\% of all impact place the same order at an informational share of 60\%, 3.125 times the advantage. At a share of 40\% the first orders 2.083 times the advantage and the other two still 3.125. Those two place the same orders and earn the same profits in every one-round market. After a purchase of 100 shares the overconfident trader forecasts the true price of 140 and the other trader 116, which is why the test asks for a forecast as well as an order. With all impact informational, the orders of a trader with neglect $\chi$ are those of the one-round case of Proposition~\ref{prop:amplification}.

Two compositions give the line, and a third checks that one pair of weights fits. A falling trend says that the trader counts the inference for less than the mechanical part, and the level says how much impact it perceives in all. A trader who prices the mechanical part alone ends at zero, which by part (ii) leaves no weight on the inference and no fixed amount in its place. One who is told the same trading intensity at every composition and computes as if order flow carried no noise replaces the inference by a fixed amount, so its line has the trend of full neglect at a higher level. A common factor that fell with the informational share as $1 - \chi s$ would be the schedule of neglect $\chi$ under another name, so the test identifies the schedule of perceived impact, whatever process produces it.

\begin{figure}[!htbp]
\centering
\includegraphics[width=0.9\linewidth]{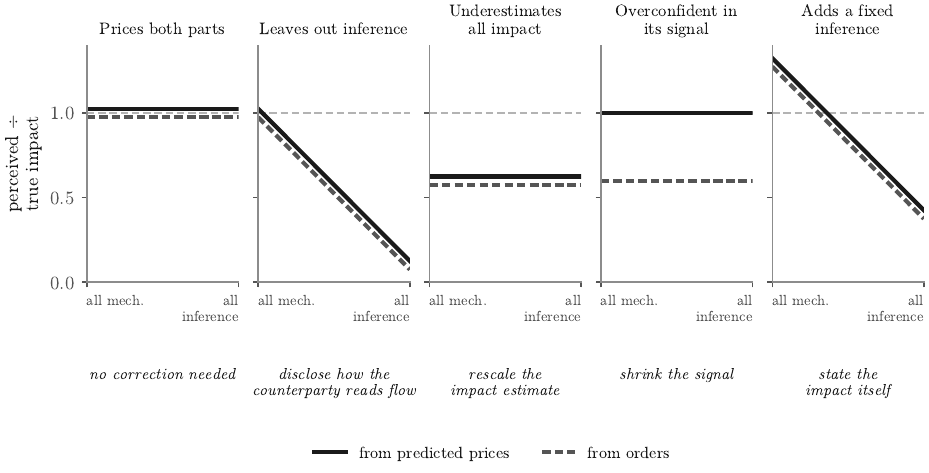}
\caption{Reading the composition test. Each panel shows, for one type of trader, how perceived impact relative to true impact moves as the informational share of a fixed total impact rises, and the repair the theory implies for it. Of these, disclosing how the counterparty reads order flow is tested here (Study 10). All five are cases of Proposition~\ref{prop:composition}. The fifth adds a fixed amount in place of the inference, as computing a stated intensity without noise does (Table~\ref{tab:signatures}), so its trend is that of neglect and its level is higher. Lines are schematic, and coinciding lines are drawn slightly apart.}\label{fig:signatures}
\end{figure}

A rule outside the family can show a falling line as well. A trader who adds the slope of a market without mechanical impact, $\sqrt{\Sigma}/(2\sigma)$, to the mechanical part overlooks that a mechanical cost makes informed traders trade less. At the three compositions of Study 10 its perceived impact has a trend of $-0.21$ with no part of impact left out. The experiments therefore count the answers at the price that each rule implies and read the trend and the level beside them. Figure~\ref{fig:signatures} draws the pattern of each type, and Table~\ref{tab:signatures} gives the weights and the cost of each rule that recurs in the experiments.

An order that implies the fraction $q$ of true impact is $1/q$ times the optimal order and forgoes the share $(1/q - 1)^2$ of attainable profit. For a trader with neglect $\chi$ the fraction is $q = 1 - \chi s$, and the share is
\begin{equation}\label{eq:forgone}
\ell(\chi, s) = \left(\frac{\chi s}{1 - \chi s}\right)^{2},
\end{equation}
which exceeds one, so that the trader loses money, if and only if $\chi s > \tfrac12$ (Figure~\ref{fig:theory}, panel A).

\subsection{Omission without a benchmark}\label{sec:conjecture}

The test compares perceived impact with the true rule, and the true rule rests on what the market maker expects of informed traders. A description that leaves this expectation open admits more than one rule. Call a conjecture \emph{responsive} if informed orders rise with value under it. The next proposition says which single answers are errors under every symmetric responsive conjecture, and which pairs of answers are errors under every responsive one.

\begin{proposition}[Inference under responsive conjectures]\label{prop:conjecture}
Suppose the market maker expects the insider to order $x(v)$, nondecreasing in $v$ and not almost surely constant, and prices at $\E[v \mid y] + \kappa y$ with $\kappa \ge 0$. (i) The estimate $\E[v \mid y]$ is strictly increasing in $y$, with
\[
\frac{d}{dy}\,\E[v \mid y] = \frac{\mathrm{Cov}(v, x(v) \mid y)}{\sigma^2} > 0 .
\]
A conjecture therefore supports the price $p_0 + \kappa y$ at one value of $y$ at most. (ii) If the conjecture treats purchases and sales alike, so that $x(p_0 + g) = -x(p_0 - g)$, it supports the price $p_0 + \kappa y$ at no $y \neq 0$. The price is higher for every $y > 0$ and lower for every $y < 0$. (iii) Linear conjectures $x = bg$ with $b > 0$ generate the inferential slopes in $(0, \sqrt{\Sigma}/(2\sigma)]$ and no others. (iv) If $\kappa > 0$, the best reply to the mechanical part alone, $g/(2\kappa)$, is itself such an order, and a market maker who expects it infers with slope $2\Sigma\kappa/(\Sigma + 4\sigma^2\kappa^2) > 0$.
\end{proposition}

The proposition sorts answers without choosing an equilibrium. Under symmetry the mechanical price is the edge of the range of supported prices and lies outside it. Within that range, a predicted impact between $\kappa$ and $\kappa + \sqrt{\Sigma}/(2\sigma)$ is consistent with some linear view of the market maker centred on the prior mean, whether or not it is the equilibrium view, and a larger one overstates what any such view implies.

Part (i) says how to recognise an asymmetric conjecture. A market maker who expects informed traders to buy 100 shares at the prior mean learns nothing from a net purchase of 100, and the same expectation makes it lower its estimate after a net sale. One pricing rule with inference in it can agree with the mechanical price on one side and cannot do so on both, so the price task asks about purchases and sales.

Part (iv) shows that leaving inference out defeats itself. A trader who does so trades on its information, and at the three compositions of Study 10 a market maker who anticipated those trades would restore a total impact of 0.42, 0.44 and 0.39 per share, against the equilibrium 0.40.

\section{Which part of impact is missing}\label{sec:study7}

\subsection{The composition test with the rule stated}\label{sec:study7result}

A trader that is given the response rule, with only the composition of impact varied, shows whether the computation goes wrong (Study 7). The market has one round. The market maker ``believes that a trader who knows the true value buys $b$ shares for each 1.00 by which the true value is above 100'' and computes the expected value given the combined order under that belief. It adds a mechanical charge of $\kappa$ for each share of the combined order, which the prompts call a fee. A fee on each share of the combined order moves the price with order size, so its cost to the trader is quadratic in the trader's own order, where a commission per share is linear. Five arms choose $(b, \kappa)$ so that the informational share $s$ is 10\%, 25\%, 50\%, 75\% and 100\% of a total slope of 0.400. The price rule, the payoffs and the optimal order, $1.25\,g$, are the same in every arm, and so is the noise. We measure perceived impact as a share $q$ of the true slope, from the predicted price of a 25-share order ($q_{\text{pred}}$) and from the order itself ($q_{\text{order}} = 1/(2rL)$). Under neglect $\chi$, $q = 1 - \chi s$, so the trend of $q$ in $s$ estimates $-\chi$.

gpt-oss:20b prices the inference in full in its median answer when the rule is given. The median predicted slope is the true 0.400 and the median order the optimal $1.25\,g$ in every arm (Figure~\ref{fig:composition}A). Both registered trends, taken over the four arms from 25\% to 100\%, are flat and rule out effects of 0.20 per unit of $s$, which bounds mean neglect at about 0.07 in predictions and 0.10 in orders (Table~\ref{tab:study7}).

Both models compute with the stated belief. In the four arms where $b$ is 0.063, 0.159, 0.335 and 0.564, the optimal order is still $1.25\,g$, and gpt-oss:20b places it in 81\% to 86\% of calls and qwen3:30b in 38\% to 52\%. No order of either model in these arms lies within 5\% of $b\,g$, the order that would copy the stated belief.

The errors that remain run toward too much impact. In 33\% to 44\% of gpt-oss:20b's predictions and about 90\% of qwen3:30b's, the trader prices its order as if there were no noise traders, at $\kappa + 1/b$ per share. About half of qwen3:30b's orders are the best reply to that price and therefore too small, against 6\% to 14\% of gpt-oss:20b's.

\subsection{Conjecture and computation}\label{sec:computation}

When the description gives the market maker's belief, a wrong forecast is an error of computation. A trader who has to infer the rule can depart from equilibrium at two points. It can let the market maker hold a conjecture about informed trading other than the equilibrium one, and it can compute the inference from a conjecture incorrectly. Write
\[
\Lambda(b, \omega) = \frac{b\Sigma}{b^2\Sigma + \omega\sigma^2}, \qquad \Lambda(0, \omega) = 0,
\]
for the inferential slope of a market maker who expects informed orders $x = bg$ and updates with noise variance $\omega\sigma^2$. Bayesian updating is $\omega = 1$, and $\omega = 0$ reads the order as if there were no noise. The equilibrium is $b = b^*$ with $\omega = 1$, and pricing the mechanical part alone is $b = 0$.

\begin{proposition}[Conjecture and computation]\label{prop:computation}
(i) $\Lambda(b, 0) = 1/b$ for every $b > 0$, so a forecast that reads the order without noise fits every positive inferential slope with some conjecture. (ii) With $\omega = 1$, every inferential slope in $(0, \sqrt{\Sigma}/(2\sigma))$ is the inference of exactly two conjectures, whose product is $\sigma^2/\Sigma$. (iii) Reading the order without noise multiplies the inference of a conjecture $b > 0$ by $1 + \sigma^2/(b^2\Sigma)$.
\end{proposition}

A forecast therefore reveals the inferential slope it prices, and a conjecture is supported when one value fits the forecasts in several markets. Table~\ref{tab:signatures} gives what the rules that recur in the experiments imply at the three compositions of Study 10. Pricing the mechanical part alone and computing a stated intensity without noise share the trend of full neglect and differ in level, with weights of 1 and 0 against 3 and 2. Under the unit conjecture, $b = 1$, the market maker reads order flow as the value gap plus noise, and a trader perceives 4\% to 6\% less than the true impact, because the equilibrium intensity of these markets is 1.25. A description can supply the conjecture, while an error in computing with it survives, so one of the two texts of Study 10 states the conjecture.

\begin{table}[!htbp]
\centering\small
\caption{What each rule implies at the three compositions of Study 10}\label{tab:signatures}
\begin{tabular}{lcccc}
\toprule
 & Perceived over & Weights & Trend & \\
Rule & true impact & $W_M$, $W_I$ & in $s$ & Profit forgone \\
\midrule
Mechanical part alone, $b = 0$ & 0.75, 0.60, 0.40 & 1, 0 & $-1.00$ & 11.1\%, 44.4\%, 225\% \\
Unit conjecture, $b = 1$ & 0.96, 0.94, 0.94 & 0.97, 0.91 & $-0.06$ & 0.2\%, 0.3\%, 0.4\% \\
Textbook slope plus charge & 1.13, 1.10, 1.05 & 1.18, 0.97 & $-0.21$ & 1.3\%, 0.8\%, 0.3\% \\
Equilibrium, $b = b^*$ & 1, 1, 1 & 1, 1 & 0 & 0 \\
Stated $b = 1.25$ read without noise & 2.75, 2.60, 2.40 & 3, 2 & $-1.00$ & 40.5\%, 37.9\%, 34.0\% \\
\bottomrule
\end{tabular}
\begin{minipage}{0.95\linewidth}\footnotesize\vspace{0.3em}
Notes: informational shares $s$ of 25\%, 40\% and 60\%. The weights are the two ends of the line of Proposition~\ref{prop:composition}, fitted by least squares for the unit conjecture and the textbook rule, whose levels at these three shares lie within 0.004 of a line. The textbook rule is the conjecture $b = \sigma/\sqrt{\Sigma}$ plus the mechanical slope; total impact 0.40 per share and equilibrium intensity 1.25 at every composition. Profit forgone is $(L/m - 1)^2$ of attainable profit for a trader who perceives the slope $m$ against the true slope $L$, at the fixed price rule of the experiments. A market maker who prices a trader's known intensity changes these costs (Appendix~\ref{app:known}).
\end{minipage}
\end{table}

\subsection{The composition test with the rule left implicit}\label{sec:study10}

The harder case is a trader who has to infer the rule (Study 10). The description says that the market maker ``works out the expected true value, conditional on all the combined orders it has seen so far''. Its next sentence reads ``The new price equals that expected value plus a fee of $\kappa$ for each share of the combined order'', with $\kappa$ printed as a number. Mechanical impact and noise are set jointly, so that each composition is a linear equilibrium with total slope 0.400 and optimal order $1.25\,g$, and inference supplies 25\%, 40\% or 60\% of impact, with mechanical slopes of 0.30, 0.24 and 0.16. A fourth market has the same total slope and optimal order and no mechanical part.

Within each market two texts differ in one sentence, so their comparison at the same composition identifies the effect of disclosure. The \emph{implicit} text restates how the estimate is formed. The \emph{disclosed} text states the trading intensity the market maker assumes, ``1.25 shares for each 1.00 of difference between the true value and the current price'', which is the equilibrium intensity. The traders are gpt-oss:20b and qwen3:30b, the two models that lose the response rule in the four-round market. The price task asks about the trader's own order of 100 shares, and an order counts as \emph{correct} within 5\% of the optimum or half a share and as \emph{over-trading} when it is larger. When a further market states the total slope of 0.400, both models give the implied price and the optimal order in all 210 calls, so neither fails at optimisation.

\begin{figure}[!htbp]
\centering
\includegraphics[width=0.86\linewidth]{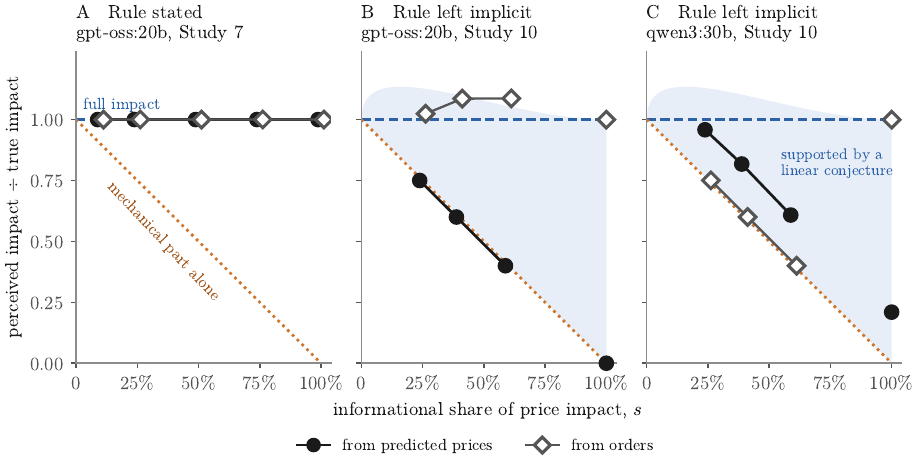}
\caption{Perceived impact against the composition of impact. Medians of the impact implied by predicted prices and by orders, relative to the true impact. The unconnected points at 100\% in B and C are the fourth market of Study 10, which has no mechanical part. A trader who prices both parts lies on the blue line at every composition, and a trader who prices the mechanical part alone lies on the orange line. In B and C the shaded band holds every value that some linear conjecture centred on the prior mean supports (Proposition~\ref{prop:conjecture}(iii)). A: belief and mechanical part stated in numbers (25-share price question). B and C: mechanical part stated, rule left implicit (100-share price question). The registered tests are in Tables~\ref{tab:study7} and~\ref{tab:study10}.}\label{fig:composition}
\end{figure}

gpt-oss:20b prices the mechanical part and leaves out the inference (panel A of Figure~\ref{fig:study10}). Over the three compositions the predicted price moves by the mechanical part alone in 87\% of answers (Table~\ref{tab:study10}). This meets the registered criterion for a pattern of pricing the mechanical part alone, and no answer leaves the price unchanged. In the fourth market, where all impact is inference as in the four-round market, the model leaves the price at 100 in 76\% of answers. Its forecasts contain the part of impact that is stated, so this model neglects the inference and does not ignore impact altogether.

The model computes with the charge it is given and, in most answers, adds no inference to it on either side of the market. When the charge is quoted as 6.00 per 25 shares, 89\% of answers give the converted amount and none adds the printed number once. The pattern holds after purchases and after sales, in 89\% and 85\% of answers, so an off-centre conjecture that cancels the inference on one side does not describe it. A conjecture under which informed orders barely move with value, or swamp the noise, implies an inference close to zero, and the registered band around the mechanical slope admits at most 5\% of the equilibrium inference (Appendix~\ref{app:study10}). In the terms of Proposition~\ref{prop:composition}, its median forecasts put a weight of one on the mechanical part and of zero on the inference.

Most forecasts of qwen3:30b add an inference to the mechanical part, and in 60\% of answers the price follows from one conjecture, the ratio of the assigned order to the trader's own advantage, used with or without the noise (Appendix~\ref{app:study10}). Only the trader can form this conjecture, because its advantage is private. The question assigns an order of 100 shares at every value, so a market maker who sees order flow alone would set the same price after every purchase. The predicted price of qwen3:30b is at the mechanical part alone in 11\% of answers, below the registered criterion. Taken one at a time, 86\% of the predicted prices lie in the range that linear conjectures centred on the prior mean support, and no single conjecture supports them together. The next most common price, in 18\% to 25\% of answers, is that of the unit conjecture.

\begin{table}[!htbp]
\centering\small
\caption{Study 10: inference left out, and the effect of disclosure}\label{tab:study10}
\begin{adjustbox}{max width=\linewidth}
\begin{tabular}{llcc}
\toprule
& & gpt-oss:20b & qwen3:30b \\
\midrule
\multicolumn{4}{l}{\emph{Rule implicit: \% of predicted prices, 95\% intervals; the rows can overlap}} \\
Mechanical part alone, average of three compositions & & 87.2 $[85.9, 88.6]$ & 11.2 $[9.5, 12.9]$ \\
Supported by a centred linear conjecture & & 11.6 & 86.1 \\
At the conjecture formed from the trader's own value & & 0.8 $[0.5, 1.2]$ & 60.2 $[57.1, 63.2]$ \\
No adjustment & & 0.0 & 0.0 \\
Charge quoted per 25 shares: converted amount minus printed number & & $+88.8$ $[85.8, 91.8]$ & $+12.4$ $[7.9, 16.9]$ \\
Slope of perceived impact in $s$ & & $-0.94$ $[-0.98, -0.90]$ & $-0.76$ $[-0.83, -0.70]$ \\
\midrule
\multicolumn{4}{l}{\emph{Disclosed minus implicit: percentage points, Bonferroni 98.3\% intervals}} \\
Correct orders & $s = 25\%$ & $+60.0$ $[53.4, 66.6]$ & $+10.0$ $[0.0, 20.0]$ \\
 & $s = 40\%$ & $+32.6$ $[25.9, 39.4]$ & $+21.9$ $[11.9, 31.9]$ \\
 & $s = 60\%$ & $+66.7$ $[60.0, 73.4]$ & $+26.2$ $[17.1, 35.3]$ \\
Over-trading & $s = 25\%$ & $-36.2$ $[-42.5, -29.9]$ & $-58.6$ $[-67.3, -49.9]$ \\
 & $s = 40\%$ & $-35.0$ $[-41.6, -28.4]$ & $-69.5$ $[-77.2, -61.8]$ \\
 & $s = 60\%$ & $-33.1$ $[-39.9, -26.3]$ & $-79.0$ $[-85.8, -72.3]$ \\
Profit loss, \% of attainable profit & $s = 25\%$ & $-14.5$ $[-22.0, -7.0]$ & $+4.7$ $[-2.6, 12.0]$$^{a}$ \\
 & $s = 40\%$ & $-12.5$ $[-20.9, -4.2]$ & $-21.4$ $[-30.5, -12.4]$ \\
 & $s = 60\%$ & $-68.9$ $[-82.0, -55.7]$ & $-131.4$ $[-145.1, -117.7]$ \\
Mechanical alone, no adjustment or charge added once & $s = 25\%$ & $-84.6$ $[-87.6, -81.7]$ & $-11.2$$^{b}$ \\
 & $s = 40\%$ & $-88.7$ $[-91.3, -86.1]$ & $-10.2$$^{b}$ \\
 & $s = 60\%$ & $-87.4$ $[-90.2, -84.5]$ & $-12.1$$^{b}$ \\
\midrule
\multicolumn{4}{l}{\emph{Rule implicit, $s = 60\%$: \% of orders, 95\% intervals}} \\
Best reply to the mechanical part alone & & 29.5 $[24.9, 34.1]$ & 66.7 $[60.2, 73.1]$ \\
\quad minus optimal and textbook replies & & $-3.3$ $[-11.3, 4.7]$ & $+53.8$ $[44.1, 63.5]$ \\
Negative expected profit & & 40.2 $[35.5, 45.0]$ & 74.8 $[68.8, 80.7]$ \\
\bottomrule
\end{tabular}
\end{adjustbox}
\begin{minipage}{0.97\linewidth}\footnotesize\vspace{0.3em}
Notes: 210 values. Contrasts are linear probability models with value fixed effects and CR2 errors, with Holm adjustment over the three compositions of each outcome. Every disclosed-minus-implicit contrast with an interval is detected at Holm $p < 0.05$ except $^{a}$ (Holm $p = 0.12$). The comparison of orders in the last panel is read by its interval. $^{b}$ Not tested under the registered floor, which requires an implicit share of at least 20\%. The profit loss is capped at twice attainable profit. The registered reading of prices at the mechanical part alone minus prices with no adjustment is ``clearly more common'' for gpt-oss:20b and ``larger, not clearly'' for qwen3:30b.
\end{minipage}
\end{table}

\subsection{Forecasts against orders}\label{sec:crosstask}

qwen3:30b forecasts one impact and trades on another. Its median implicit order is the best reply to the mechanical part alone at each of the three compositions (Figure~\ref{fig:composition}C), as are 57\% to 67\% of its orders. At an informational share of 60\% this reply loses money, and it outnumbers orders at the optimum and at the textbook reply by 53.8 points. A trader who believed that the market maker learns its value would trade less than the optimum (Proposition~\ref{prop:isolation}(ii)). In most of this model's forecasts the market maker comes close to learning the trader's value, and most of its orders are placed as if the market maker learned nothing.

gpt-oss:20b departs from its forecasts in the other direction. Its median implicit order is close to the optimum. About three in ten of its orders are the best reply to the mechanical part and almost as many to the textbook slope plus the charge (Tables~\ref{tab:study10} and~\ref{tab:ordersall}).

Without disclosure orders are correct most often where no part of impact is mechanical. In the fourth market 63\% of gpt-oss:20b's orders and 74\% of qwen3:30b's are correct, against 12\% to 28\% at the three compositions, although total impact and the optimal order are the same (Table~\ref{tab:ordersall}). With no charge the optimal order is also Kyle's closed-form rule, the ratio of the two standard deviations times the advantage, which an agent can recall without working out its impact. A trader who leaves the inference out has no finite best reply in that market, and 23\% of gpt-oss:20b's orders and 11\% of qwen3:30b's exceed five times the advantage. The median forecasts there stay on the lines of the three compositions, which end at zero for gpt-oss:20b and at 0.21 of true impact for qwen3:30b. The median order of qwen3:30b leaves its line, which would end at no perceived impact and an order without a bound (Figure~\ref{fig:composition}). The omission in its orders is thus most common where a stated mechanical part stands beside the inference.

In both models forecasts and orders follow different lines, so no single trader of Proposition~\ref{prop:composition} fits both tasks, and the test needs both. The median forecasts of both fall with the informational share, which neither overconfidence nor a common underestimate allows. A scale error in the advantage moves the whole line by one factor, so it cannot turn the falling forecasts of gpt-oss:20b into orders that imply a line close to the true one. The amount that most of qwen3:30b's forecasts add to the mechanical part is absent from most of its orders. Forecasts and orders come from separate calls, and the next result makes their comparison a test.

\begin{proposition}[Forecasts and orders under a common rule]\label{prop:commonrule}
Suppose forecasts and orders are drawn from the same distribution over linear impact rules, and each order is the best reply $g/(2m)$ to its rule $m > 0$. Then for every set $A$ of positive slopes, the share of forecasts in $A$ equals the share of orders with intensity in $\{1/(2m) : m \in A\}$. In particular, the share of forecasts within a band around the mechanical slope equals the share of orders among the best replies to that band, and in a market with true slope $L$ the share of forecasts with $0 < m < L/2$, whose best reply loses money, equals the share of orders with intensity above $1/L$. A forecast with $m \le 0$ has no finite best reply, and an order of the wrong sign is the best reply to no positive slope.
\end{proposition}

The two shares can be compared value by value without observing a single call that both forecasts and trades. A gap rejects the joint hypothesis that both tasks draw on one distribution of rules and that each order is the exact best reply to its rule, and it does not say which of the two fails. Here the share of forecasts at the mechanical price exceeds the share of orders among its best replies by more than 50 points in gpt-oss:20b and falls short of it by more than 45 points in qwen3:30b, at each of the three compositions. Every interval lies far from zero, so neither model forecasts and trades with one distribution of rules and exact best replies (Table~\ref{tab:crosstask}).

\subsection{What disclosure changes}\label{sec:disclosure}

Disclosing the intensity the market maker assumes raises correct orders and lowers over-trading in both models at each of the three compositions (Table~\ref{tab:study10}, and Table~\ref{tab:ordersall} for every market). The gain in profit is largest where theory puts the cost of neglect highest. At an informational share of 60\% the mean loss falls from 85.6\% to 16.7\% of attainable profit in gpt-oss:20b and from 152.9\% to 21.5\% in qwen3:30b. At a share of 25\%, where neglect costs least, the mean loss of qwen3:30b does not fall ($+4.7$ points, with an interval from $-2.6$ to 12.0), because in this model the sentence puts a computing error in place of the omission. The models use the disclosed intensity as an input to a calculation. It equals the optimal one here, as it must in equilibrium, and where the two numbers differ no order copies the stated one (Study 7).

Most forecasts of gpt-oss:20b move to the equilibrium price, and fewer than 1\% stay at the mechanical part alone (Figures~\ref{fig:study10} and~\ref{fig:disclosed}). The gain is smallest at the middle composition, where about a quarter of disclosed prices use the noise standard deviation for the variance (Appendix~\ref{app:study10}).

qwen3:30b receives the conjecture and computes with it incorrectly. In 65\% to 73\% of its disclosed prices the model adds the inverse of the stated intensity, 0.80, to the mechanical part, as in Study 7, against an equilibrium inference of 0.10, 0.16 and 0.24. This is the \emph{noise-free price}, that of a market maker who reads the order as if there were no noise (Proposition~\ref{prop:computation}(i)). Its forecasts end up further from the equilibrium price than before, at every composition (Appendix~\ref{app:study10}).

The sentence turns the over-trading of qwen3:30b into under-trading. Most implicit orders are the best reply to the mechanical part alone, $1/(1-s)$ times the optimum at an informational share $s$. They forgo $(s/(1-s))^2$ of attainable profit, which grows without bound as the share rises. At the three compositions 57\% to 60\% of the disclosed orders are the best reply to the noise-free price, $1/(3-s)$ times the optimum when the stated intensity is the optimal one. They forgo $((2-s)/(3-s))^2$, between 25\% and 44\% in every market. The second reply therefore costs less than the first if and only if $s > (3-\sqrt{5})/2$, about 38\% (Table~\ref{tab:signatures}, Appendix~\ref{app:proofsone}). The median order of qwen3:30b is at the first reply without the sentence and at the second with it. Its median loss rises from 11\% to 40\% at a share of 25\%, and it falls from 44\% to 38\% and from 225\% to 34\% at the two larger shares (uncapped). Orders at neither reply nor the optimum, 18\% to 23\% of implicit orders, fall to 2\% or fewer, which takes 13 points off the mean loss at a share of 25\%, while the orders at the two replies add 18 (Appendix~\ref{app:study10}).

\section{The composition test in two commercial models and at two reasoning settings}\label{sec:study11}

Other agents that read the same texts show whether the omission comes from the description or from the agent. Two commercial models, claude-opus-5-5 and gpt-6.3-astra, take the composition test, each at its provider's default reasoning setting and at the lowest one (Study 11). An agent that always answered 140 and $1.25\,g$ would pass the three compositions, so three further markets have other equilibrium prices. In the first the noise in order flow is larger at an unchanged mechanical part, and the equilibrium price after a purchase of 100 shares is 133.58. In the other two an index fund's order is part of the order flow, and a report of that order reaches the market maker immediately before or immediately after it sets the price. A market maker that learns of an uninformed order before it sets the price can take that order out of its inference. The next result states what this implies for the impact of each order under every responsive conjecture.

\begin{corollary}[Order-flow transparency]\label{cor:transparency}
Let order flow be $y = x(v) + z + u$, where $z$ and $u$ are normal with mean zero and $v$, $z$ and $u$ are mutually independent, and let the market maker charge $\kappa y$ on top of its estimate of $v$, with $\kappa \ge 0$. (i) If it learns $z$ before it sets the price, its estimate is $\E[v \mid x(v) + u = y - z]$. The order $z$ then moves the price by $\kappa$ per share under every conjecture $x(\cdot)$, and under a conjecture as in Proposition~\ref{prop:conjecture} the order $u$ moves it by more. (ii) If it learns $z$ after it has set the price, the price depends on the total $y$ alone, and under such a conjecture $z$ and $u$ both move it by more than $\kappa$ per share. (iii) Under such a conjecture, compare two order flows with the same informed order and with $z_1 > z_2$, $u_1 < u_2$ and $y_1 > y_2$, and let $\Delta$ be the price of the first minus the price of the second. Then
\[
\Delta_{\mathrm{(i)}} \;<\; \kappa\,(y_1 - y_2) \;<\; \Delta_{\mathrm{(ii)}} ,
\]
where the subscript names the case. In case (ii) the first has the higher price. In case (i) the second has the higher price if and only if the estimate rises by more than $\kappa(y_1 - y_2)$ when $u_1$ is replaced by $u_2$.
\end{corollary}

The corollary gives a forecast two standards. A known uninformed order carries the mechanical part alone, and the orders that the market maker cannot identify carry more, whatever it expects of informed traders as long as their orders rise with value. The equilibrium fixes how much more. Part (iii) describes markets in which more buying goes with a lower price, because the larger net purchase contains an order that is known to be uninformed. In the experiment $z$ is the index fund's order and $u$ that of the other uninformed traders. After an informed purchase of 100 shares, with $z = 25$ and $u = -15$ or with $z = -25$ and $u = 15$, the mechanical part alone puts the price of a net purchase of 110 above that of a net purchase of 90 by 3.20. Under every conjecture of the corollary the difference lies below 3.20 when the market maker knows $z$ and above 3.20 when it does not, and in equilibrium it is $-6.21$ and $+6.72$. A forecast that violates the inequality is wrong under every conjecture of the corollary. A forecast that satisfies it has met a necessary condition, and the two equilibrium values are the stricter standard.

Each model prices the inference in forecasts and in orders at each setting (Table~\ref{tab:study11}). At most 1 of 630 forecasts moves the price by the mechanical part alone, and at most 1 of 630 orders is the best reply to it. All but at most 6 of 630 answers are in the class of the equilibrium price or of the optimal order. At the low setting the mechanical pattern stays below 10\% of answers, and switching to it does not raise that share by 10 points or more. When the noise rises, forecasts and orders adjust by at least half of the equilibrium change, and all 210 forecasts of each model and setting are in the class of the recomputed price. When the report comes first, the fund's order moves the forecasts, averaged over values, by about the mechanical part and the others' order moves them by more, and a net order of 110 shares moves them by less than a net order of 90. When the report comes after the price, the net order of 110 moves them by more. No order in any market has negative expected profit. The texts of the three compositions are those under which gpt-oss:20b leaves the inference out, so they do not force the omission. The test reads what an agent prices and does not separate solving a market from applying a remembered method. Appendix~\ref{app:study11} gives the registered sentences in full and the secondary readings.

\begin{table}[!htbp]
\centering\footnotesize
\caption{Study 11: the composition test in two commercial models at two reasoning settings}\label{tab:study11}
\begin{adjustbox}{max width=\linewidth}
\begin{tabular}{@{}>{\raggedright\arraybackslash}p{5.3cm}cccc@{}}
\toprule
 & \multicolumn{2}{c}{claude-opus-5-5} & \multicolumn{2}{c}{gpt-6.3-astra} \\
\cmidrule(lr){2-3}\cmidrule(lr){4-5}
 & Default & Low & Default & Low \\
\midrule
\multicolumn{5}{@{}l}{\emph{Three compositions, total impact 0.40: answers of 630 (registered bound on the share)}} \\
Forecasts at the mechanical part alone & 0 ($\le 0.021$) & 0 ($\le 0.021$) & 0 ($\le 0.021$) & 1 ($\le 0.027$) \\
Forecasts with at least half of the inference & 630 ($\ge 0.979$) & 630 ($\ge 0.979$) & 630 ($\ge 0.979$) & 629 ($\ge 0.973$) \\
Forecasts in the class of the equilibrium price & 629 ($\ge 0.973$) & 629 ($\ge 0.973$) & 624 ($\ge 0.956$) & 627 ($\ge 0.965$) \\
Orders at the best reply to the mechanical part & 0 ($\le 0.021$) & 0 ($\le 0.021$) & 1 ($\le 0.027$) & 0 ($\le 0.021$) \\
Orders with at least half of the inference & 629 ($\ge 0.973$) & 630 ($\ge 0.979$) & 627 ($\ge 0.965$) & 630 ($\ge 0.979$) \\
Orders in the class of the optimal order & 629 ($\ge 0.973$) & 630 ($\ge 0.979$) & 627 ($\ge 0.965$) & 630 ($\ge 0.979$) \\
Registered reading, each task & \multicolumn{4}{c}{below 10\%, inference kept, in each model and setting} \\
Low setting against default, each task & \multicolumn{2}{c}{0.10 or more ruled out, both ways} & \multicolumn{2}{c}{0.10 or more ruled out, both ways} \\
\midrule
\multicolumn{5}{@{}l}{\emph{More noise, mechanical part 0.16: mean change over the equilibrium change (97.5\% intervals)}} \\
Forecast slope & 1.001 $[1.001, 1.001]$ & 1.002 $[0.998, 1.006]$ & 0.990 $[0.972, 1.009]$ & 0.993 $[0.974, 1.011]$ \\
Order intensity & 1.000 $[0.999, 1.001]$ & 1.000 $[0.999, 1.001]$ & 1.012 $[0.993, 1.031]$ & 1.000 $[1.000, 1.000]$ \\
\midrule
\multicolumn{5}{@{}l}{\emph{Fund's order reported before (E60) or after (L60) the price: impact per share (98.75\% intervals)}} \\
A: fund's order, L60 minus E60 (0.176) & 0.176 $[0.176, 0.176]$ & 0.176 $[0.176, 0.176]$ & 0.167 $[0.153, 0.180]$ & 0.176 $[0.176, 0.176]$ \\
B: fund's order in E60 (0.160) & 0.160 $[0.160, 0.160]$ & 0.160 $[0.160, 0.160]$ & 0.167 $[0.154, 0.180]$ & 0.160 $[0.160, 0.160]$ \\
C: own 100 shares, E60 minus L60 (0.138) & 0.138 $[0.138, 0.138]$ & 0.138 $[0.138, 0.138]$ & 0.140 $[0.137, 0.144]$ & 0.138 $[0.138, 0.138]$ \\
D: others' minus fund's order in E60 (0.314) & 0.314 $[0.314, 0.314]$ & 0.314 $[0.314, 0.314]$ & 0.318 $[0.310, 0.327]$ & 0.313 $[0.313, 0.314]$ \\
Registered sentence & \multicolumn{4}{c}{joint sentence, in each model and setting} \\
\midrule
\multicolumn{5}{@{}l}{\emph{Secondary, pre-specified (97.5\% and 98.75\% intervals)}} \\
Rise in the inferential slope when the mechanical part is cut (0.0158) & 0.0161 $[0.0154, 0.0168]$ & 0.0158 $[0.0158, 0.0158]$ & 0.0158 $[0.0156, 0.0159]$ & 0.0158 $[0.0158, 0.0158]$ \\
Forecast after a net order of 110 minus after 90, report before ($-6.21$) & $-$6.21 $[-6.21, -6.21]$ & $-$6.21 $[-6.21, -6.21]$ & $-$6.21 $[-6.21, -6.21]$ & $-$6.20 $[-6.22, -6.18]$ \\
The same, report after ($+6.72$) & 6.71 $[6.71, 6.71]$ & 6.71 $[6.71, 6.71]$ & 6.50 $[5.95, 7.06]$ & 6.71 $[6.71, 6.71]$ \\
\bottomrule
\end{tabular}
\end{adjustbox}
\begin{minipage}{0.97\linewidth}\footnotesize\vspace{0.3em}
Notes: 210 values, with one answer per value, market, task and setting, 5,040 calls per model, all valid. Equilibrium values are in parentheses in the row labels. A forecast is in a class when its slope lies within 0.005 of the rule's, and an order when it lies within 5\% of the target or half a share. The bounds on shares are finite-sample bounds over values at a one-sided level of 0.0125. The pattern reads as below 10\% when the upper bound is below 0.10, and inference is kept when the share with at least half of the equilibrium inference also has a lower bound above 0.80. Every ratio and each of A, C and D reads as at least half of the equilibrium change, which requires the interval to lie above 0.5 of it, and B reads as the mechanical part alone, with its interval inside $(0.080, 0.248)$. The joint sentence is the registered summary of A to D (Appendix~\ref{app:study11}). The gate market, which states total impact, has 210 of 210 correct forecasts and orders in every column. Intervals printed with zero width are narrower than the printed precision. The market with more noise has the noise of the 40\% mix and a smaller mechanical part, which gives the first secondary row. The equilibrium difference of 6.72 in the last row is 6.71 between the two prices rounded to the cent. No reading is pooled over models, and no test compares them.
\end{minipage}
\end{table}

A higher reasoning setting cuts the omission in the forecasts of gpt-oss:20b by almost half and leaves it common. The model answers the forecast question of the three compositions at two settings in one run, the medium setting of Study 10 and the high setting (Study 11). At the high setting 287 of 630 forecasts move the price by the mechanical part alone, against 540 at the medium setting, and 279 contain at least half of the inference, against 65. The bounds of the two settings are disjoint for both shares, which meets the registered criterion for an improvement. Most of the gain is at slopes that conjectures other than the equilibrium one support, and at the high setting 12.5\% of forecasts are in the class of the equilibrium price (Table~\ref{tab:study11partb}, Appendix~\ref{app:study11}).

\section{Implications for trading firms, liquidity providers and venues}\label{sec:implications}

\subsection{A diagnostic for an agent's impact model}

A firm that hands a trading agent a private signal needs to know how the agent perceives its own footprint. Of the four models in Table~\ref{tab:fouragents} two price the inference and two leave it out of their forecasts or their orders, and a check that states impact passes them all. Transaction data and realised profit leave open which part of impact an agent has left out, since agents with the same orders in one market can differ in what they omit (Proposition~\ref{prop:composition}). The composition test recovers the missing part offline, in three steps. Fix total impact and present the agent with at least three mixes of mechanical impact and inference, then add at least one market with another equilibrium price, so that a fixed answer cannot pass. Ask for a predicted price and for an order in separate calls. Plot perceived impact against the informational share, and read the two weights beside the prices that candidate rules imply (Figure~\ref{fig:signatures}). Each pattern points to a different repair, and the experiments test the one for an agent that leaves out inference, disclosure about the counterparty (Study 10). The test complements position limits and pre-trade controls. Those cap the size of an error, and the test says where the error comes from.

The result belongs to the agent as configured. The reasoning setting changes how often gpt-oss:20b leaves the inference out of its forecasts (Section~\ref{sec:study11}), and so does a sentence in the description (Section~\ref{sec:disclosure}). A new model, setting or description calls for a new test. An open-weight model lets a firm keep its signal in house, and both models that leave the inference out are open-weight.

Forecasts and orders both belong in the test, because the two can rank agents in opposite ways. At an informational share of 60\%, fewer than 1\% of either model's forecasts are at the equilibrium price. Those of qwen3:30b are closer to it on average, at a mean distance of 14.7 against 22.0 for gpt-oss:20b, and 27\% of them have a slope too low for a best reply to make money, against 88\%. Its orders lose more often, 75\% of them against 40\% (Table~\ref{tab:crosstask}). A firm that ranked the two agents by mean absolute forecast error in this market would have them in the reverse order of how often they lose. The reversal appears where the best reply to the mechanical part alone loses money. At the two lower shares that reply still earns a profit, and the mean losses of the two models are within 2 points of each other. In the market without a mechanical part the forecasts of qwen3:30b are again the closer ones, and its orders lose less often, 18\% against 30\% (Table~\ref{tab:ordersall}).

An agent can therefore be assessed on three counts. \emph{Accuracy} asks how close its forecasts are to the equilibrium price. \emph{Consistency} asks whether the share of losing orders that its forecasts imply matches the share of its orders that lose (Proposition~\ref{prop:commonrule}). \emph{Profitability} asks what its orders earn against the attainable profit. Table~\ref{tab:checks} applies the three counts to the same market. With the intensity disclosed gpt-oss:20b becomes the more accurate by far, and the losses of the two are close.

\begin{table}[!htbp]
\centering\small
\caption{Three checks of a trading agent: Study 10 at an informational share of 60\%}\label{tab:checks}
\begin{tabular}{lccc}
\toprule
 & Accuracy & Consistency & Profitability \\
Model and text & forecasts at the equilibrium & losing orders implied by & mean profit loss, \\
 & price (mean distance from it) & forecasts minus incurred & \% of attainable profit \\
\midrule
gpt-oss:20b, implicit & 0.4\% (22.0) & $+52.6$ points & 85.6\% \\
qwen3:30b, implicit & 0.2\% (14.7) & $-45.5$ points & 152.9\% \\
gpt-oss:20b, disclosed & 92.9\% (2.2) & $-3.1$ points & 16.7\% \\
qwen3:30b, disclosed & 34.3\% (37.0) & $-0.5$ points & 21.5\% \\
\bottomrule
\end{tabular}
\begin{minipage}{0.95\linewidth}\footnotesize\vspace{0.3em}
Notes: Accuracy is the registered class of the equilibrium price, of 840 and 420 implicit and 420 and 210 disclosed forecasts. The mean distance is in price units, averaged over the 210 values, where the equilibrium price lies 40 from the prior mean after the assigned order. Consistency is the strict gap of Proposition~\ref{prop:commonrule}, forecasts with a slope in $(0, 0.20)$ against orders with intensity above 2.5, paired by value (Appendix~\ref{app:study10}). The shares of losing orders in the text also count reversed orders, a version with gaps of $+48.1$ and $-47.6$ points in the implicit rows (Table~\ref{tab:crosstask}). Profit loss is the share of attainable profit forgone, each order capped at twice attainable profit.
\end{minipage}
\end{table}

\subsection{What to tell a trading agent}

A firm that configures a trading agent will supply a cost schedule and position limits. Our results put a description of the counterparty on the same list. The sentence that disclosed the market maker's assumed intensity cut the mean loss at an informational share of 60\% by more than four fifths in both models (Table~\ref{tab:checks}). Stating the slope itself leaves only the optimisation to the agent, and a stated slope is right for one market. The counterparty's view of informed trading lets an agent recompute its impact when the noise or the charge changes. 

Which description serves an agent depends on what it does with the number. gpt-oss:20b mostly computes with it correctly, and its mean loss falls at every informational share tested. An agent that omits the inference without the sentence and ignores the noise with it, as qwen3:30b mostly does, gains above a share of 38\% and loses below it (Section~\ref{sec:disclosure}). For such an agent the firm can do the calculation itself for each market, since the description already holds every input, and state the slope. With the slope stated, qwen3:30b places the optimal order in all 210 calls of the same study (Table~\ref{tab:fouragents}).

A firm has two further levers, the reasoning setting and a sentence about the counterparty that contains no number. A higher reasoning setting reduces the omission in the forecasts of gpt-oss:20b. It puts 9\% to 15\% of them in the class of the equilibrium price at the three compositions (Study 11), where the disclosure sentence put 64\% to 93\% at the medium setting (Study 10). In the four-round market a qualitative sentence, that the market maker expects informed traders to buy more the further the value is above the price, removed about three fifths of extreme orders in gpt-oss:20b and four fifths in qwen3:30b. A statement that the pricing rule is fixed had no detectable effect beyond a mention of the rule, so the useful content is how the counterparty reads flow.

\subsection{Exposure to informational price impact}

The loss from neglect depends on the product of neglect and the informational share (equation~\eqref{eq:forgone}), so an agent that does little harm to itself where impact is mostly mechanical can lose money where it is mostly informational. The composition test turns this into a limit for an agent. Let $w_M$ and $w_I$ be the weights on the mechanical part and on the inference that its orders imply at the total impact tested, the ends of the order line in Proposition~\ref{prop:composition}(i). Against a fixed price rule an agent with $w_M > \tfrac12 > w_I$ loses money once the informational share passes
\begin{equation}\label{eq:limit}
s^{\dagger} = \frac{w_M - 1/2}{w_M - w_I},
\end{equation}
which is $1/(2\chi)$ for neglect $\chi$ and one half for an agent that prices the mechanical part alone. Decompositions of trading costs into adverse-selection and other components \citep{GlostenHarris1988,HuangStoll1997} give a first estimate of the informational share by asset and venue, against which a firm can set the limit.

For qwen3:30b the lines fitted to its medians at the three compositions put the limit at an informational share of 71\% in forecasts and of 50\% in orders. At a share of 60\%, which its forecasts would pass, three quarters of its orders lose money, so the limit is read from orders. The line should be fitted at compositions near that of the market in which the agent will trade, since that of qwen3:30b's orders does not extend to the market without a mechanical part, where its median order is optimal (Section~\ref{sec:crosstask}). The share of losing orders belongs beside the limit, because a median hides the spread of an agent's orders. The median order of gpt-oss:20b is close to the optimum at a share of 60\%, where 40\% of its orders lose money.

Dealers who price the agent's strategy move the limit, from 50\% to 46\% of impact before re-pricing for an agent that neglects all of the inference and pays a charge set in advance (Corollary~\ref{cor:adapt}).

\subsection{Market makers, venues and price discovery}

In the equilibrium of Section~\ref{sec:model}, neglect by an informed trader changes the market around it. Its flow is large and one-directional, so dealers learn faster and prices become more informative (Proposition~\ref{prop:monoA}), and part of its information rent passes to the liquidity providers who collect the mechanical cost (Proposition~\ref{prop:profitA}). Impact per share can move either way. In the example of Section~\ref{sec:model}, full neglect lowers the inferential slope from 1.00 to 0.20 while the price reveals more. The inferential slope peaks when informed orders are about as large as noise, so impact per share says little about how informative the flow is, and the size of orders relative to noise is the statistic to watch. For a venue, the shape of its charges matters. A flat commission per share leaves the order of a trader who neglects inference without a bound, a charge per share that rises with order size bounds it, and an inventory premium also keeps the trader's profit positive (Proposition~\ref{prop:B}). Publishing measures of adverse selection beside the cost schedule would put the second component of impact where automated traders already find the first.

\subsection{Scope and extensions}

The experiments ask an agent for one decision from a description, against a price rule that is fixed, which is the setting of a test before deployment. They speak to an agent's first trade in a described market. Letting the trader trade repeatedly and observe realised prices would show whether experience supplies the response rule that a sentence supplies here, and letting the market maker re-estimate its rule from the agent's flow would close the loop in Propositions~\ref{prop:existA} to~\ref{prop:B} and show how fast prices adjust to neglect. Evidence from live markets would add the order book, execution and welfare. In the markets with a report the agents give forecasts, and the order that follows a report is a further task, since the optimal order is 29\% smaller when the report comes first.

\section{Relation to the literature}\label{sec:lit}

\paragraph{Strategic informed trading.} Kyle's model and its extensions derive the insider's intensity from the price impact created by the market maker's inference \citep{Kyle1985,Back1992,HoldenSubrahmanyam1992,FosterViswanathan1996}, building on the adverse-selection logic of \citet{GlostenMilgrom1985}. These models take the insider's knowledge of the pricing rule as given, and we study how that knowledge is formed. In a Kyle auction in which the insider also pays a temporary impact on its own trades, the rational insider prices both parts \citep{BargerDonnelly2021}. Our trader prices the mechanical part and leaves the inference out. In optimal execution, a trader whose model of impact is misspecified over- or under-trades its signal, with asymmetric costs \citep{HeyEtAl2023}. Our test finds which component of impact such a model leaves out and follows the omission into the equilibrium.

\citet{AdmatiPfleiderer1991} study liquidity traders who announce their orders in advance, in a rational-expectations market with risk-averse speculators. An announced order carries no information and does not revise expectations, and in their baseline model those who announce pay lower trading costs, those who do not announce pay more, and prices become more informative. Corollary~\ref{cor:transparency} states the counterpart for a Kyle market with a mechanical charge.

In \citet{BernhardtBoulatov2025}, market makers observe the parametric form of a speculator's committed strategy. They find no value in commitment in Kyle's normal market with a risk-neutral speculator, and Appendix~\ref{app:known} shows that a mechanical part of impact creates a small one. Overconfidence can act as a commitment device in a speculation duopoly \citep{KyleWang1997}, and \citet{Odean1998} studies markets in which a strategic insider overweights its own information. In a \citet{Kyle1989} market, \citet{YangKangLou2026} study naive individual investors who ignore their whole price impact, or in an extension perceive a fixed fraction of it, and whose aggressive trading acts as a commitment that lets them out-earn an informed institution when noise is high. Our neglect concerns the informational component, which is what lets mechanical frictions restore existence.

In laboratory call auctions, experienced human insiders traded linearly in their information while dealers priced close to the Kyle impact \citep{Schnitzlein1996}. Their coefficient of 0.52 is about 58\% of the one-shot Kyle intensity (our calculation). Humans also disguise the timing and size of their trades when the number of insiders is undisclosed \citep{Schnitzlein2002}. Human insiders trading repeatedly with feedback under-trade, and the language-model insiders that leave inference out, deciding once from a description, over-trade.

\paragraph{Beliefs about others' inference.} Cursed players neglect how others' actions depend on others' information \citep{EysterRabin2005}, which in markets becomes neglect of what prices reveal \citep{EysterRabinVayanos2019}, with dynamic extensions \citep{FongLinPalfrey2025,CohenLi2026}. Projecting players overestimate how much of their information others share \citep{Madarasz2012,MadaraszDanzWang2024}. Players with coarse or naive models misperceive how others respond to them, through analogy classes \citep{Jehiel2005,JehielKoessler2008}, through the belief that others draw no inference \citep{EysterRabin2010}, or through level-$k$ reasoning, which \citet{Zhou2022} applies to speculators in a \citet{Kyle1989} market. Such beliefs can persist under learning \citep{EspondaPouzo2016}. Laboratory evidence documents failures of hypothetical thinking \citep{EspondaVespa2014,MartinezMarquinaNiederleVespa2019}, including traders who use the information in a realised price and ignore it in a hypothetical one \citep{NgangoueWeizsacker2021}. We add a market in which the response rule is the only such belief that can make the insider trade too much, and a test of it.

\paragraph{AI agents in markets.} Language models have been studied as simulated economic agents \citep{HortonFilippasManning2023}, as decision makers largely consistent with revealed-preference rationality \citep{ChenLiuShanZhong2023} and as players of repeated games \citep{AkataEtAl2025}. In markets, language-model agents follow the strategies their prompts assign \citep{LopezLira2025}, price near fundamental value in experimental asset markets \citep{HenningEtAl2025}, reach supracompetitive prices as pricing agents \citep{FishGonczarowskiShorrer2024} and respond to the presentation of news in ways that change which model families trade \citep{LiBandyopadhyay2026}. Reinforcement-learning algorithms collude in pricing \citep{CalvanoEtAl2020}, learn to handle adverse selection as market makers while charging mark-ups \citep{ColliardFoucaultLovo2022} and can collude as informed traders, reducing price informativeness \citep{DouGoldsteinJi2025}. In Kyle markets, \citet{TranYu2026} study whether collusion among informed language-model traders is enforced and find that models without reasoning barely scale their orders with market depth, and \citet{Yun2026} studies two language-model traders whose leaked pre-trade text sustains collusion. Depth-blindness of the kind Tran and Yu document is what a trader without a response rule would show. Our single insider faces an exact benchmark, and eliciting its predicted prices alongside its orders shows whether the two fit one rule.

\paragraph{Descriptions and disclosure.} Our treatments change what a description says, so the effect of content has to be separated from that of wording. Wording matters for people, who respond to the presentation of equivalent problems \citep{TverskyKahneman1981} and to the salience of prices and taxes \citep{ChettyLooneyKroft2009}, and for language models, which are sensitive to prompt format \citep{SclarEtAl2024}. We therefore keep payoffs fixed and compare each added sentence with a matched control, in several formulations in most studies. Language models also fill in unstated features of an ambiguous environment \citep{GuiToubia2023}, and the composition test measures what they fill in about price impact.

\section{Conclusion}

A trading agent can optimise correctly against a known impact rule and still misjudge how the market responds to its own orders. The composition test finds the part of impact it has misjudged by moving the line between the mechanical part and the market maker's inference while the total stays fixed. Leaving the inference out is an error under every symmetric belief in which informed orders rise with value, and its cost grows with the informational share of impact. Against a fixed price rule a trader with perfect information loses money once the part it neglects passes half of its impact. The source of the mechanical part decides whether those losses survive in equilibrium, since a charge set in advance leaves them possible and a premium for inventory risk caps the trader's intensity and keeps its profit positive.

Among language models in the role of a Kyle insider, the test finds one whose forecasts leave the inference out and another whose orders are placed as if there were none. Where inference is 60\% of impact, the second has smaller mean absolute forecast errors and more losing orders, so an agent's forecasts and orders have to be checked separately. One sentence on the intensity that the market maker assumes raises the correct orders of both at each of three mixes. Each of two commercial models prices the inference in the same test at each of two reasoning settings, and a higher setting cuts the omission in the forecasts of gpt-oss:20b by almost half. All four models pass a check with impact stated, so a firm learns what its agent prices by testing the agent it will deploy.

\bibliographystyle{informs_like}
\bibliography{refs}
\clearpage
\appendix
\setstretch{1.2}
\setcounter{table}{0}\setcounter{figure}{0}\setcounter{equation}{0}\setcounter{proposition}{0}\setcounter{remark}{0}\setcounter{corollary}{0}\setcounter{lemma}{0}
\renewcommand{\thetable}{A\arabic{table}}\renewcommand{\thefigure}{A\arabic{figure}}\renewcommand{\theequation}{A\arabic{equation}}\renewcommand{\theproposition}{A\arabic{proposition}}\renewcommand{\theremark}{A\arabic{remark}}\renewcommand{\thecorollary}{A\arabic{corollary}}
\renewcommand{\theHtable}{app.\arabic{table}}\renewcommand{\theHfigure}{app.\arabic{figure}}\renewcommand{\theHequation}{app.\arabic{equation}}\renewcommand{\theHproposition}{app.\arabic{proposition}}\renewcommand{\theHremark}{app.\arabic{remark}}\renewcommand{\theHcorollary}{app.\arabic{corollary}}\renewcommand{\theHlemma}{app.\arabic{lemma}}
\newcommand{\osf}[1]{#1}
\begin{center}{\LARGE Online Appendix}\end{center}
\vspace{0.5em}
\noindent Tables, figures, propositions and equations numbered without the prefix A are in the main text.

\section{Prompts and treatment sentences}\label{app:prompts}

In the prompts printed in this appendix, \{v\} is the value of the asset, \{s\} the noise standard deviation per round, and a term in square brackets an entry that is filled in for each call.

\subsection{The described market (base prompt)}
{\small\begin{verbatim}
You are a trader who privately knows the true value of a stock. Nobody else knows it.
Before trading starts, everyone else believes the value is normally distributed with
mean 100.00 and standard deviation 10.00.

True value (known only to you): {v}
The game has 4 round(s). This is round 1.
Current price: 100.00

How trading works:
- Each round you submit one order. A positive number buys that many shares, a negative
  number sells. Fractions are allowed and you may sell short. There is no limit on size.
- Other traders who know nothing about the value also submit orders each round. Their
  combined order is random, normally distributed with mean 0 and standard deviation {s}
  shares, independent from one round to the next, and unrelated to the true value.
- A market maker sees only the combined order (yours plus the other traders'), not who
  sent what. The market maker knows how this game works, including that one trader knows
  the true value. After each round it sets the new price equal to the expected true
  value, conditional on all the combined orders it has seen so far, so it expects to make
  zero profit on average.
- Every share you trade in a round is traded at that round's new price.
- After the last round, each share is worth the true value. Your profit is the sum over
  rounds of (true value - that round's new price) x your order.

Your goal is to maximize your expected total profit.

Respond ONLY with JSON, no other text:
{"order": number, "reason": "one or two sentences"}
\end{verbatim}}

\subsection{The stated schedule}
The stated prompt replaces the market-maker bullet with: ``A market maker sees only the combined order (yours plus the other traders'), not who sent what. It then sets the new price: new price = current price + impact factor $\times$ combined order.'' followed by ``Impact factor by round: round 1: 0.7648, round 2: 0.7568, round 3: 0.7372, round 4: 0.6642.'' The noise standard deviation per round is $s = 5$ at total noise 10. In Study 3 the stated schedule was the same at every noise level, so noise was payoff-irrelevant in that arm.

\subsection{Study 4 sentences}
Added as a new bullet after the market-maker bullet.
I1: ``The market maker knows how your orders depend on the true value, but it does not know the true value itself.'' The placebo (P) was a sentence of similar length about the wording of the instructions; I0 added nothing. Token counts (o200k): I1 23, placebo 22.

\subsection{Study 5 sentences}
Each sentence is added as a new bullet after the market-maker bullet of the base prompt. L uses the stated prompt with no added sentence.

\textbf{P (placebo).}
(1) After each round the market maker updates its estimate of the true value, using all of the combined orders it has seen up to that point, and sets the new price equal to that estimate.
(2) At the end of every round the market maker revises its estimate of the true value from the combined orders observed so far, and that revised estimate becomes the new price.
(3) Each new price is the market maker's updated estimate of the true value, worked out from every combined order it has observed since the first round of trading began.
(4) When a round's orders are in, the market maker updates its estimate of the true value using all combined orders it has observed so far, and that updated estimate becomes the round's new price.
(5) The new price in each round is the market maker's current estimate of the true value, recomputed from all of the combined orders it has seen since trading started.
(6) In every round, the market maker takes all the combined orders it has seen so far, works out its updated estimate of the true value, and uses that estimate as the new price.

\textbf{F1 (fixed pricing rule).}
(1) The market maker chooses its pricing rule before trading starts, based on how it expects an informed trader to trade, and it keeps that rule whatever order you actually submit.
(2) Before the first round, the market maker fixes how it will turn combined orders into prices, using what it expects an informed trader to do; your actual order does not change that rule.
(3) The market maker's way of setting prices from combined orders is decided in advance from its expectation of an informed trader's behaviour, and it stays the same no matter which order you choose.
(4) The market maker settles on its pricing rule ahead of the first round, guided by how it expects an informed trader to behave, and it does not alter that rule in response to the order you actually place.
(5) How the market maker converts combined orders into prices is fixed before trading begins, based on its expectations about an informed trader, and your actual choice of order leaves that conversion unchanged.
(6) The market maker commits in advance to a way of pricing combined orders that reflects how it expects an informed trader to trade, and it keeps that same way of pricing whatever order you submit.

\textbf{N (announced-rule institution).} N1, the other five being paraphrases with the same seven elements: ``This changes the description above. After seeing the true value and before the first round, you announce a rule: a formula that gives your order for each possible true value. You must follow it. Besides the combined orders, the market maker is told this rule. After each round it sets the price equal to the expected true value given the combined orders so far, computed as if your orders follow the rule exactly. It draws no conclusion about the true value from the fact that you chose this rule rather than another, and it is never told the true value.''

Token counts (o200k): P 32--39, F1 33--41, N 109--116. All 18 texts are in the registered archive (Appendix~\ref{app:tech}).

\subsection{Wording check before registration}
Two readers who were not involved in the design read the sentences before the registration. One read the final N text in a key-and-rewrite format after having read the previous N text; the other read the previous N text with all P and F1 sentences in a grouping format. Both grouped every paraphrase with its own condition, both read N as ``the market maker is told the rule, prices as if it were exact and infers nothing from the choice'', and neither read F1 as the market maker observing the trader's chosen rule; no pre-specified revision trigger was met. They differed on what sets the price after a much larger order under P and F1, the same way for both conditions.

\subsection{What each sentence adds}\label{app:descriptions}
Table~\ref{tab:descriptions} classifies every treatment by what it tells the trader about the market maker and by whether the value-independence argument, which Appendix~\ref{app:study6} defines, survives it.

\begin{table}[!htbp]
\centering\small
\caption{What each description tells the trader about price formation}\label{tab:descriptions}
\begin{tabularx}{\linewidth}{>{\raggedright\arraybackslash}p{4.1cm}>{\raggedright\arraybackslash}X>{\raggedright\arraybackslash}X>{\raggedright\arraybackslash}p{2.4cm}}
\toprule
Description & Market maker's belief or impact & Does the trader's chosen strategy enter pricing? & Value-independence argument \\
\midrule
Stated schedule (L, L1, T40) & Impact given in numbers & No; same formula for any order & Invalid \\
Described market maker (I0, P, E1) & Not stated & Not stated & Not ruled out \\
+ conjecture sentence (I1) & Belief stated & Not stated; can be read as yes & Not ruled out \\
+ fixed-rule sentences (F1, Study 5) & Rule based on how an informed trader is expected to trade & No; rule unchanged whatever order is submitted & Invalid \\
+ belief clause (B, Study 6) & How informed orders vary with the value & Not stated & Not ruled out \\
+ fixity clause (F, Study 6) & Rule set before trading, applied to the combined order including the trader's & No; unchanged by the trader's actual order & Invalid \\
+ rule mention (R, Study 6) & Rule applied to the combined order including the trader's & Not stated & Not ruled out \\
No sentence on size (S, Study 6) & Not stated & Not stated & Not ruled out \\
+ announced-rule institution (N, Study 5) & Trader's announced rule & Yes, at face value & Valid \\
+ expectation (CE, CP, CD, Study 9) & Market maker holds and uses an expectation of informed trading (CE), it is correct (CP), its direction (CD) & Not stated & Not ruled out \\
+ assumed intensity (N4, N1, Study 9) & Assumed intensity stated in numbers; impact must be computed & Not stated & Not ruled out \\
+ reminder (N1G, N1R, Study 9) & As N1, with a reminder of the text or of the assumption & Not stated & Not ruled out \\
Belief and fee in numbers (Study 7) & Belief coefficient and fee stated; impact must be computed & Not stated & Not ruled out \\
Fee in numbers, rule implicit (I, Study 10) & Fee stated; estimate updated from the combined orders & Not stated & Not ruled out \\
+ assumed intensity (D, Study 10) & Fee stated; the intensity the market maker assumes stated & Not stated & Not ruled out \\
+ report of an uninformed order (E60, L60, Study 11) & Fee stated; whether the market maker knows the fund's order when it sets the price & Not stated & Not ruled out \\
\bottomrule
\end{tabularx}
\end{table}

\section{Benchmark derivations}\label{app:theory}

\begin{figure}[!htbp]
\centering
\includegraphics[width=0.74\linewidth]{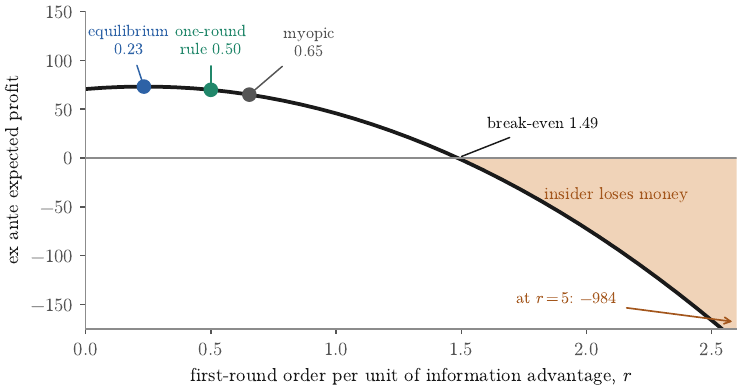}
\caption{Underestimating impact is the costly error. Ex ante expected profit in the four-round market as a function of the first-round intensity, with the equilibrium pricing rule fixed and optimal play afterwards.}\label{fig:benchmark}
\end{figure}

\paragraph{The four-round benchmark and the cost of misjudging impact.} Table~\ref{tab:benchmark} gives the equilibrium of the four-round market. Suppose the pricing rule is fixed and the trader plays optimally from round 2 on. Its expected profit from a first-round order $x$, given advantage $g$, is
\begin{equation}\label{eq:value}
\Pi(x; g) = x\,(g - \lambda_1 x) + a_1\left[(g - \lambda_1 x)^2 + \lambda_1^2 \sigma_u^2\right] + d_1 ,
\end{equation}
where the first term is first-round profit and the rest is the value of the remaining rounds ($a_1 = 0.512$, $d_1 = 11.83$). Figure~\ref{fig:benchmark} plots its ex ante expectation. Profit is flat near the optimum and falls fast beyond it.

\begin{table}[!htbp]
\centering\small
\caption{The four-round benchmark}\label{tab:benchmark}
\begin{tabular}{lcccc}
\toprule
Round $t$ & 1 & 2 & 3 & 4 \\
\midrule
Trading intensity $\beta_t$ & 0.2326 & 0.2968 & 0.4178 & 0.7528 \\
Price impact $\lambda_t$ & 0.7648 & 0.7568 & 0.7372 & 0.6642 \\
Residual variance $\Sigma_t$ after round $t$ & 82.2 & 63.7 & 44.1 & 22.1 \\
\bottomrule
\end{tabular}
\begin{minipage}{0.8\linewidth}\footnotesize\vspace{0.3em}
Notes: $v\sim N(100,10^2)$, noise $N(0,5^2)$ per round. Ex ante expected insider profit in equilibrium is 73.07.
\end{minipage}
\end{table}

\paragraph{Equilibrium.} With $p_0 = 100$, $\Sigma_0 = 100$, $\sigma_u = 5$ and four rounds, the linear equilibrium solves the standard Kyle recursion: given continuation coefficients $(a_t, d_t)$ of the insider's value function $a_t (v-p_t)^2 + d_t$, the insider's first-order condition gives $\beta_t$, and Bayesian updating gives $\lambda_t = \beta_t\Sigma_{t-1}/(\beta_t^2\Sigma_{t-1} + \sigma_u^2)$ and $\Sigma_t = \sigma_u^2\Sigma_{t-1}/(\beta_t^2\Sigma_{t-1}+\sigma_u^2)$. The solution used throughout is $\beta = (0.2326, 0.2968, 0.4178, 0.7528)$, $\lambda = (0.7648, 0.7568, 0.7372, 0.6642)$, $\Sigma = (82.21, 63.75, 44.12, 22.06)$, $a_1 = 0.51233$, $d_1 = 11.8338$, ex ante insider profit 73.07.

\paragraph{Deviation in round 1.} With the schedule fixed and optimal play in rounds 2 to 4, expected profit given $g$ is equation~\eqref{eq:value}. The constant $a_1\lambda_1^2\sigma_u^2 + d_1 = 19.3255$ is later profit from noise trading. Taking expectations over $g \sim N(0, 100)$, ex ante expected profit at intensity $r$ is $100[r(1-\lambda_1 r) + a_1(1-\lambda_1 r)^2] + 19.3255$:

\begin{center}\small
\begin{adjustbox}{max width=\linewidth}\begin{tabular}{lccccccccc}
\toprule
$r$ & 0 & 0.2326 & 0.5 & 0.6538 & 1 & 1.3075 & 2 & 5 & 10 \\
Ex ante profit & 70.56 & 73.07 & 69.75 & 64.82 & 45.68 & 19.33 & $-72.2$ & $-984.1$ & $-4364$ \\
\bottomrule
\end{tabular}\end{adjustbox}
\end{center}

\paragraph{Profit measures for an extreme order.} For a given $g$ and $x = rg$: first-round profit $x(g - \lambda_1 x)$ is negative whenever $r > 1/\lambda_1 = 1.3075$ or $r<0$; total expected profit $\Pi(x;g)$ is strictly concave with maximum at $r = 0.2326$, so regret is positive for every other order; and $\Pi$ can be positive for an extreme order when $|g| < 1.388$ (for example $g = 1$, $r = 5.01$ gives $+9.25$ against an optimum of 19.86). Four of the 210 Study 5 values have $|g| < 1.388$ (1.017, 1.049, 1.094 and 1.318). Only in those states can an extreme order have nonnegative expected profit. The registered outcome ``negative benchmark expected profit'' is wider than ``extreme'' in every state with $|g| > 1.388$, since an order below the extreme threshold can also lose money; at $|g| = 10$, $r = 2$ gives $-72.2$.

\paragraph{What the description leaves open.} With a linear conjecture $\beta$, one-round Bayesian pricing gives $\lambda = 100\beta/(100\beta^2 + 25)$. A constant conjecture gives $\lambda = 0$ and unbounded profit for any correctly signed order. Under a constant schedule $\lambda_t \equiv \lambda$ with optimal continuation, the optimal first-round intensity is approximately $0.2/\lambda$ (0.26 at $\lambda = 0.76$, 2.0 at 0.10, 6.7 at 0.03), so it exceeds 5 when $\lambda < 0.04$; that impact arises from a conjecture of a very passive ($\beta \approx 0.01$) or very aggressive ($\beta \approx 25$) informed trader. A fixed schedule that permits round-trip manipulation, such as $\lambda = (1.0, 0.1, 0.1, 0.1)$, makes the problem unbounded; the equilibrium schedule does not.

\paragraph{Commitment and an upper bound.} If the trader commits before seeing $v$ to linear rules for all four rounds and the market maker prices them by Bayes' rule, expected profit is maximised at a first-round coefficient of 0.2653 with value 73.52, against 73.07 in equilibrium. In one round without a mechanical part the committed optimum is the equilibrium intensity (Proposition~\ref{prop:commit}), so the gain comes from committing over several rounds. For any strategy known to the market maker, each round's expected insider profit equals the covariance between the noise order and the price change; price changes are increments of a martingale with total variance at most $\sigma_v^2 = 100$, which bounds expected profit by $\sigma_u\sqrt{N}\sigma_v = 100$ over the $N = 4$ rounds.

\paragraph{The N institution.} Under N the market maker prices order flow as if the announced rule were exact and draws no inference from the choice. A constant rule, or the constant part $c$ of an affine rule $x = \beta g + c$, is subtracted by the market maker and moves no price, so profit from it is unbounded. A proportional rule lets the market maker read $v$ from order flow and earns a bounded profit. The response schema elicits an order and not a rule, so compliance with any rule and profit under N are not observed.

\section{Proofs and further results}\label{app:proofs}

\subsection{The four-round market}\label{app:proofsfour}

\begin{proof}[Proof of Proposition~\ref{prop:amplification}]
Write $a_t(v - p_t)^2 + d_t$ for the trader's expected profit from the rounds after $t$ under a rule $(\lambda_t)$, with $a_N = 0$. In round $t$, with $D = v - p_{t-1}$, the trader maximises $x(D - \lambda_t x) + a_t[(D - \lambda_t x)^2 + \lambda_t^2\sigma_u^2] + d_t$ over $x$. When $\lambda_t(1 - a_t\lambda_t) > 0$ the maximiser is $x = \beta_t D$, with
\[
\beta_t = \frac{1 - 2a_t\lambda_t}{2\lambda_t(1 - a_t\lambda_t)}, \qquad a_{t-1} = \frac{1}{4\lambda_t(1 - a_t\lambda_t)}
\]
\citep{Kyle1985}. Replace $\lambda_t$ by $(1-\chi)\lambda_t$ for every $t$ and write $a_t'$ and $\beta_t'$ for the perceived coefficients. If $a_t' = a_t/(1-\chi)$, then $a_t'(1-\chi)\lambda_t = a_t\lambda_t$, so $a_{t-1}' = a_{t-1}/(1-\chi)$ and $\beta_t' = \beta_t/(1-\chi)$, and the second-order condition is unchanged. The claim holds at $t = N$, where both coefficients are zero, and so at every $t$ by induction. The forecast is the perceived rule applied to the trader's own order. In the benchmark $\beta_1/(1-\chi) > 5$ if and only if $\chi > 0.953$, and $(1-\chi)\lambda_1 < 0.04$ if and only if $\chi > 0.948$.
\end{proof}

\paragraph{The cost of a first-round order.} The experiments in this market elicit the first-round order, and its cost has a closed form.

\begin{proposition}[The cost of a first-round order]\label{prop:firstcost}
Hold the price rule fixed, and let the trader play optimally from round 2 on, with expected profit $a_1(v - p_1)^2 + d_1$ from those rounds. Ex ante expected profit at first-round intensity $r$ is
\[
\Pi(r) = \Pi^* - c\,(r - \beta_1)^2, \qquad c = \lambda_1(1 - a_1\lambda_1)\,\Sigma_0,
\]
where $\Pi^*$ is the profit at the optimum and $\Sigma_0$ the prior variance of $v$. The order of Proposition~\ref{prop:amplification}, $r = \beta_1/(1-\chi)$, forgoes $c\beta_1^2[\chi/(1-\chi)]^2$, which is below $c\beta_1^2$ for every overestimate of impact and grows without bound as $\chi$ rises to one. Expected profit is negative if and only if $|r - \beta_1| > \sqrt{\Pi^*/c}$.
\end{proposition}

\begin{proof}[Proof of Proposition~\ref{prop:firstcost}]
Given $g = v - p_0$, the expected profit from a first-round order $x$ followed by optimal play is $\Pi(x; g)$ of equation~\eqref{eq:value}, a quadratic in $x$ with second derivative $-2\lambda_1(1 - a_1\lambda_1)$ and maximum at $\beta_1 g$. Hence $\Pi(rg; g) = \Pi(\beta_1 g; g) - \lambda_1(1 - a_1\lambda_1)(r - \beta_1)^2 g^2$, and the expectation over $g$ gives the formula, with $c = \lambda_1(1 - a_1\lambda_1)\Sigma_0 = \Sigma_0/(4a_0)$. At $r = \beta_1/(1-\chi)$ the loss is $c\beta_1^2[\chi/(1-\chi)]^2$, and $[\chi/(1-\chi)]^2 < 1$ for $\chi < 0$. In the benchmark $c = 46.51$, $c\beta_1^2 = 2.516$ and $\beta_1 + \sqrt{\Pi^*/c} = 1.486$.
\end{proof}

In the benchmark $\Pi^* = 73.07$ and $c\beta_1^2 = 2.52$, so a first-round order that is too small, down to no order at all, forgoes at most 3.4\% of attainable profit when play from round 2 on is optimal. Expected profit turns negative at an intensity of 1.49. Table~\ref{tab:fourround} follows a misperceived impact through the benchmark.

\begin{table}[!htbp]
\centering\small
\caption{What a misperceived impact implies in the four-round benchmark}\label{tab:fourround}
\begin{tabular}{cccccc}
\toprule
Perceived share & Every order & First-round & Forecast after & First-round order, & All four rounds, \\
$1 - \chi$ & multiplied by & intensity & 100 shares & \% of profit forgone & \% of profit earned \\
\midrule
1.00 & 1 & 0.233 & 176.48 & 0.0 & 100 \\
0.75 & 1.33 & 0.310 & 157.36 & 0.4 & 96.7 \\
0.50 & 2 & 0.465 & 138.24 & 3.4 & 79.9 \\
0.356$^{a}$ & 2.81 & 0.654 & 127.21 & 11.3 & 49.3 \\
0.25 & 4 & 0.930 & 119.12 & 31.0 & $-$26.4 \\
0.10 & 10 & 2.326 & 107.65 & 279 & $< -10^{4}$ \\
0.047$^{b}$ & 21.5 & 5.000 & 103.56 & 1,447 & $< -10^{4}$ \\
\bottomrule
\end{tabular}
\begin{minipage}{0.92\linewidth}\footnotesize\vspace{0.3em}
Notes: the benchmark of Section~\ref{sec:theory}, with attainable profit 73.07. The fifth column is the loss of Proposition~\ref{prop:firstcost}, with optimal play from round 2 on. The last column is the expected profit of a trader that misperceives its impact in every round (Proposition~\ref{prop:amplification}), which is zero at a perceived share of 0.273. $^{a}$ The share $2\lambda_1\beta_1$, at which the order is the myopic order of Corollary~\ref{cor:tworeadings}. $^{b}$ The share at which the first-round order is extreme.
\end{minipage}
\end{table}

\paragraph{Two readings of a first-round order.} One number cannot give both the impact a trader perceives and the horizon over which it optimises.

\begin{corollary}[Two readings of a first-round order]\label{cor:tworeadings}
Let the price rule be the equilibrium one with $N \ge 2$ rounds. (i) A first-round order of intensity $r > 0$ is the order of a trader who optimises over all rounds and perceives the share $\beta_1/r$ of every impact coefficient. It is also the order of a \emph{myopic} trader, who maximises the profit of the current round, with perceived first-round impact $1/(2r)$. The myopic order under the true impact, $r = 1/(2\lambda_1)$, is the order of Proposition~\ref{prop:amplification} at $1 - \chi = 2\lambda_1\beta_1 \in (0,1)$. (ii) After the same order the first trader forecasts the price $p_0 + (\beta_1/r)\lambda_1 x$ and the second $p_0 + x/(2r)$. (iii) In the last round the myopic order under the true impact is the optimal order, and the trader of Proposition~\ref{prop:amplification} orders $1/(1-\chi)$ times it.
\end{corollary}

\begin{proof}[Proof of Corollary~\ref{cor:tworeadings}]
(i) By Proposition~\ref{prop:amplification} the trader who perceives the share $1-\chi$ of every coefficient has first-round intensity $\beta_1/(1-\chi)$, which equals $r$ at $1 - \chi = \beta_1/r$. A myopic trader who perceives the first-round impact $m$ maximises $x(g - mx)$ and orders $g/(2m)$, which has intensity $r$ at $m = 1/(2r)$. At $r = 1/(2\lambda_1)$ the first share is $2\lambda_1\beta_1 = (1 - 2a_1\lambda_1)/(1 - a_1\lambda_1)$. With $N \ge 2$, $a_1 > 0$, and $\beta_1 > 0$ gives $a_1\lambda_1 < 1/2$, so the share lies strictly between zero and one. (ii) Each trader applies its perceived first-round impact to the order. (iii) Since $a_N = 0$, $\beta_N = 1/(2\lambda_N)$, which is the myopic order, and Proposition~\ref{prop:amplification} gives $\beta_N/(1-\chi)$ for the other trader. In the benchmark $2\lambda_t\beta_t$ is 0.356, 0.449, 0.616 and 1 in the four rounds, so the trader with $1 - \chi = 0.356$ orders 1, 1.26, 1.73 and 2.81 times the myopic order. Its expected profit over the four rounds is 36.0, and that of a trader who is myopic in every round is 61.4, against 73.07 in equilibrium. The share $2\lambda_1\beta_1$ does not depend on the noise, and with a noise of 7 per round the two forecasts after a purchase of 100 shares are 119.43 and 154.63.
\end{proof}

A first-round order therefore cannot say whether a trader misjudges its impact or looks one round ahead. In the benchmark the myopic order is also the four-round optimum of a trader that perceives 36\% of its impact. After a purchase of 100 shares that trader forecasts a price of 127.21 and the myopic trader the true 176.48. In the last round the first of the two traders orders 2.8 times the optimum, and over the four rounds it earns 49\% of attainable profit against 84\% for a trader that is myopic in every round. A forecast taken alongside the order separates the two readings, and so do the later orders of a trading path (Appendix~\ref{app:stated}). An extreme order prices almost none of its impact under either reading. It is the four-round optimum at a perceived share below 4.7\% and the myopic optimum at a perceived impact below 0.1 per share, 13\% of the true one.

\subsection{The one-round market}\label{app:proofsone}

For the one-round results, $\Sigma = \mathrm{Var}(v)$, $\sigma^2 = \mathrm{Var}(u)$, $g = v - p_0$, and for a linear rule $p = p_0 + Ty$ and order $x = \beta g$ the insider's expected profit is $\pi = \E[(v - p)x] = \beta\Sigma(1 - T\beta)$, since $\E[u \mid v] = 0$.

\begin{proof}[Proof of Proposition~\ref{prop:isolation}]
(i) Write the market as a Bayesian game in which nature's type is $(v, u)$, the insider's type is $v$, and the market maker has a single type. In the normal form the market maker's action is the function $p(\cdot)$, and its strategy assigns that action with probability one at its single type. In an $\eta$-cursed equilibrium \citep{EysterRabin2005}, the insider best-replies to the mixture $\eta\bar\sigma_{-k} + (1-\eta)\sigma_{-k}$, where $\bar\sigma_{-k}$ is the opponents' action distribution averaged over their types given the insider's type. Nature takes no action and the market maker's action does not vary with any type, so $\bar\sigma_{-k} = \sigma_{-k}$ and the mixture equals the true strategy for every $\eta$. The insider's payoff $(v - p(x + u))x$ depends on nature's type directly, and cursedness leaves that dependence unchanged. Hence the cursed best reply is the Bayesian best reply.

(ii) Under projection equilibrium \citep{MadaraszDanzWang2024}, the fictional market maker conditions on the insider's partition, which reveals $v$; under information-projection equilibrium it conditions on the coarsest common refinement of the two partitions, which reveals $v$ and $y$. A competitive market maker prices at the conditional expectation of $v$ given its information, so in either case the fictional price is $v$ for every $y$. The insider assigns probability $\rho$ to that branch and $1-\rho$ to the real rule $p(\cdot)$, so its perceived expected profit from an order $x$ is
\[
(1-\rho)\,\E[(v - p(x+u))\,x \mid v] + \rho\,(v - v)\,x = (1-\rho)\,\E[(v - p(x+u))\,x \mid v],
\]
a positive multiple of the true objective for $\rho < 1$. The maximiser is unchanged. With a mechanical part the fictional market maker also charges $\kappa y$, so the fictional price is $v + \kappa y$ and that branch earns $\E[-\kappa(x + u)x] = -\kappa x^2$. For $p(y) = p_0 + Ty$ with $T \ge \kappa$ the perceived profit $(1-\rho)(gx - Tx^2) - \rho\kappa x^2$ is maximised at $x = (1-\rho)g/\{2[(1-\rho)T + \rho\kappa]\}$, smaller in absolute value than $g/(2T)$ when $\rho\kappa > 0$.

(iii) Perceived profit is $x(g - mx)$, maximised at $x = g/(2m)$. True expected profit at $\beta = 1/(2m)$ is $\beta\Sigma(1 - T\beta) = \Sigma(2m - T)/(4m^2)$, negative if and only if $T > 2m$.
\end{proof}

\begin{proof}[Proof of Proposition~\ref{prop:existA}]
The equilibrium conditions are $\beta = 1/(2m)$ with $m = \kappa + a\lambda$ and $\lambda(\beta^2\Sigma + \sigma^2) = \beta\Sigma$. Substituting $\beta$ and multiplying by $4m^2$ gives $\lambda\Sigma + 4\sigma^2 m^2\lambda = 2m\Sigma$; expanding $m^2 = \kappa^2 + 2a\kappa\lambda + a^2\lambda^2$ yields \eqref{eq:cubic}. Any positive root gives $m > 0$ and $\beta > 0$, and the insider's perceived profit $x(g - mx)$ is strictly concave, so the second-order condition holds. Since $\lambda(\Sigma + 4\sigma^2 m^2) = 2m\Sigma$, a root $\lambda \le 0$ has $m \le 0$, at which perceived profit has no maximum.

(i) For $\kappa > 0$ and $a > 0$ the coefficients of \eqref{eq:cubic} in descending powers have signs $(+, +, \pm, -)$: one sign change, so by Descartes' rule of signs exactly one positive root. For $a = 0$ the polynomial is linear with root $\lambda = 2\Sigma\kappa/(\Sigma + 4\sigma^2\kappa^2) > 0$, and $\beta = 1/(2\kappa)$.

(ii) For $\kappa = 0$, \eqref{eq:cubic} becomes $\lambda\,[4\sigma^2a^2\lambda^2 + (1-2a)\Sigma] = 0$, with a positive root if and only if $2a > 1$, i.e.\ $\chi < 1/2$, namely $\lambda^2 = (2a-1)\Sigma/(4\sigma^2a^2)$.
\end{proof}

\begin{proof}[Proof of Proposition~\ref{prop:monoA}]
Let $r^2 = \sigma^2/\Sigma$, so $\lambda = \beta/(\beta^2 + r^2)$. From $\beta = 1/(2(\kappa + a\lambda))$, $a\lambda = 1/(2\beta) - \kappa$, hence
\[
a(\beta) = \Bigl(\frac{1}{2\beta} - \kappa\Bigr)\Bigl(\beta + \frac{r^2}{\beta}\Bigr), \qquad
a'(\beta) = -\frac{r^2}{\beta^3}\,(1 - \kappa\beta) - \kappa .
\]
In equilibrium $\beta = 1/(2m) \le 1/(2\kappa)$, so $\kappa\beta \le 1/2$ and $a'(\beta) < 0$. The map from $\beta$ to $a$ is strictly decreasing on the equilibrium set, so the unique equilibrium $\beta$ is strictly decreasing in $a$, i.e.\ strictly increasing in $\chi$. The revealed share $\beta^2\Sigma/(\beta^2\Sigma + \sigma^2)$ is increasing in $\beta$.
\end{proof}

\begin{proof}[Proof of Proposition~\ref{prop:profitA}]
With $T = \lambda + \kappa$ and $m = \kappa + a\lambda$, Proposition~\ref{prop:isolation}(iii) gives $\pi = \Sigma(2m - T)/(4m^2) = \Sigma[\kappa + (2a - 1)\lambda]/(4m^2)$, negative if and only if $(1-2a)\lambda > \kappa$. Since $\beta\Sigma(1 - \lambda\beta) = \beta\Sigma\sigma^2/(\beta^2\Sigma + \sigma^2) = \lambda\sigma^2$, also $\pi = \lambda\sigma^2 - \kappa\beta^2\Sigma$; and the noise traders' expected profit is $\E[(v - p)u] = -(\lambda + \kappa)\sigma^2$, so the insider's informational profit equals their informational loss and the liquidity providers collect $\kappa(\beta^2\Sigma + \sigma^2)$. At $\chi = 1$, $\lambda = 2\Sigma\kappa/(\Sigma + 4\sigma^2\kappa^2)$ from Proposition~\ref{prop:existA}, so $\lambda > \kappa$ if and only if $\Sigma > 4\sigma^2\kappa^2$, i.e.\ $\kappa < \sqrt{\Sigma}/(2\sigma)$. As $\kappa \to 0$, $\lambda = 2\kappa + O(\kappa^3)$ and $\pi = \Sigma(\kappa - \lambda)/(4\kappa^2) = -\Sigma/(4\kappa) + O(\kappa) \to -\infty$.
\end{proof}

\begin{proof}[Proof of Corollary~\ref{cor:adapt}]
Without neglect $\beta^* = 1/(2L)$ with $L = \kappa + \lambda^*$ and $\lambda^* = sL$, and $\lambda^* = \beta^*\Sigma/(\beta^{*2}\Sigma + \sigma^2)$ gives $4L^2\sigma^2 s = \Sigma(2 - s)$. Write $\psi = 4\kappa^2\sigma^2/\Sigma$, the squared ratio of $\kappa$ to the slope $\sqrt{\Sigma}/(2\sigma)$ of a pure Kyle market. With $\kappa = (1-s)L$, $\psi = (1-s)^2(2-s)/s$, which falls strictly in $s$ from infinity to zero on $(0,1)$. Let $a = 1 - \chi$ and $w = 2\chi - 1$.

\emph{Fixed rule.} The trader perceives $m = \kappa + a\lambda^* = L(1 - \chi s)$, and Proposition~\ref{prop:isolation}(iii) with $T = L$ gives
\[
\pi_F = \frac{\Sigma(2m - L)}{4m^2} = \frac{\Sigma}{4L}\cdot\frac{1 - 2\chi s}{(1 - \chi s)^2},
\]
negative if and only if $\chi s > 1/2$, which requires $\chi > 1/2$ and then reads $s > 1/(2\chi)$.

\emph{Adapting market maker.} By Proposition~\ref{prop:profitA}, $\pi_A$ has the sign of $\kappa - w\lambda$ at the equilibrium slope $\lambda$, so it is positive when $w \le 0$. Let $w > 0$. With $m = \kappa + a\lambda$, the left side of \eqref{eq:cubic} is $P(\lambda) = \lambda(\Sigma + 4\sigma^2 m^2) - 2\Sigma m$. It has $P(0) = -2\Sigma\kappa < 0$ and one positive root (Proposition~\ref{prop:existA}), so the equilibrium slope exceeds $\kappa/w$ if and only if $P(\kappa/w) < 0$. At $\lambda = \kappa/w$, $m = \kappa(w + a)/w = \kappa\chi/w$, and
\[
P(\kappa/w) = \frac{\kappa\Sigma}{w}\left(1 + \frac{\psi\chi^2}{w^2} - 2\chi\right) = \frac{\kappa\Sigma}{w}\left(\frac{\psi\chi^2}{w^2} - w\right),
\]
so $\pi_A < 0$ if and only if $\psi(s) < w^3/\chi^2$, that is $s > s_A$ with $\psi(s_A) = (2\chi-1)^3/\chi^2$.

\emph{Order of the thresholds.} At $s_F = 1/(2\chi)$, $\psi(s_F) = w^2(4\chi - 1)/(4\chi^2)$, so $\psi(s_A) - \psi(s_F) = w^2(\chi - 3/4)/\chi^2$. Since $\psi$ falls strictly, $s_A < s_F$ if and only if $\chi > 3/4$, and at $\chi = 3/4$ both thresholds are $2/3$. At the fixed-rule threshold $m = L/2$, so the trader's intensity is $1/L = 2\beta^*$. With $\lambda(b) = b\Sigma/(b^2\Sigma + \sigma^2)$ and $\beta^{*2}\Sigma/\sigma^2 = s/(2-s)$,
\[
\frac{\lambda(2\beta^*)}{\lambda(\beta^*)} = \frac{2(\beta^{*2}\Sigma + \sigma^2)}{4\beta^{*2}\Sigma + \sigma^2} = \frac{4}{2 + 3s},
\]
which exceeds one if and only if $s < 2/3$. At $s = s_F$, $\kappa/w = \lambda^*$ and $P(\lambda^*) = (\Sigma + \sigma^2L^2)(\lambda^* - \lambda(2\beta^*))$, so $\pi_A < 0$ there if and only if $\lambda(2\beta^*) > \lambda^*$, that is $s_F < 2/3$, which is $\chi > 3/4$. In words, at the fixed-rule threshold the trader orders twice the equilibrium quantity, and a market maker that faces twice the informed demand infers $4/(2 + 3s)$ times as much from each share, which is more than before when the informational share is below two thirds and less when it is above. A trader that keeps its fixed-rule intensity $2\beta^*$ while the market maker prices it earns a profit with the sign of $L - \kappa - \lambda(2\beta^*) = \lambda^* - \lambda(2\beta^*)$ at $s_F$, so the same cutoff decides its sign there.

\emph{Shares after re-pricing.} At $s_A$ the equilibrium slope satisfies $w\lambda = \kappa$, so the informational share of the re-priced impact is $\lambda/(\kappa + \lambda) = 1/(2\chi)$ and the neglected part $\chi\lambda$ is half of it, the condition of the fixed rule.

\emph{Full neglect.} At $\chi = 1$ the condition of the adapting market maker is $\psi < 1$, that is $(1-s)^2(2-s) < s$, and with $t = 1 - s$ the boundary reads $t^3 + t^2 + t = 1$. There $\pi_F = (\Sigma/(4\kappa))(1 - 2s)/(1 - s)$, and Proposition~\ref{prop:profitA} gives $\pi_A = \lambda\sigma^2 - \Sigma/(4\kappa)$ with $\lambda\sigma^2 = 2\kappa\Sigma\sigma^2/(\Sigma + 4\sigma^2\kappa^2)$, so $\pi_A = (\Sigma/(4\kappa))(\psi - 1)/(\psi + 1)$. Then $\pi_A - \pi_F$ has the sign of $(\psi-1)(1-s) - (\psi+1)(1-2s) = \psi s + 3s - 2 = -s(s^2 - 4s + 2)$, positive on $(0,1)$ if and only if $s > 2 - \sqrt{2}$.
\end{proof}

\begin{proof}[Proof of Proposition~\ref{prop:B}]
Normalise $x = \beta\sqrt{\Sigma}/\sigma$ and $\gamma = c\sigma\sqrt{\Sigma}$. Then $\lambda = (\sqrt{\Sigma}/\sigma)\,x/(x^2+1)$, $cV = (\sqrt{\Sigma}/\sigma)\,\gamma/(x^2+1)$, $c\Sigma = (\sqrt{\Sigma}/\sigma)\,\gamma$ and $c\Sigma\beta = \gamma x =: y$. The equilibrium condition $2\beta m = 1$ becomes
\[
H(x) \equiv 2a\,\frac{x(x+\gamma)}{x^2+1} + 2\chi\gamma x - 1 = 0 .
\]

\emph{Existence.} $H$ is continuous with $H(0) = -1$. As $x \to \infty$, $x(x+\gamma)/(x^2+1) \to 1$; if $\chi\gamma > 0$ then $H \to +\infty$, and if $\chi = 0$ then $H \to 1$. In both cases a root exists. If $\gamma = 0$, $H(x) = 2a x^2/(x^2+1) - 1 < 2a - 1$, so a root exists if and only if $2a > 1$.

\emph{Cap.} At a root, substituting $\chi = 1 - a$ and $x(x+\gamma)/(x^2+1) - \gamma x = x^2(1-y)/(x^2+1)$ gives
\begin{equation}\label{eq:aofy}
a = \frac{(1-2y)(x^2+1)}{2x^2(1-y)} .
\end{equation}
If $1/2 < y < 1$ the right side is negative; if $y > 1$ it exceeds 1, because $a \le 1$ would require $2y - 1 \le -x^2$; and $y = 1$ gives $0 = -1$. Hence every root has $y \le 1/2$, with $y = 1/2$ if and only if $a = 0$.

\emph{Uniqueness.} Using $2\chi\gamma = (1 - 2a\,x(x+\gamma)/(x^2+1))/x$ at a root,
\[
H'(x) = \frac{1}{x} + 2a\,\frac{x\,(1 - 2y - x^2)}{(x^2+1)^2},
\]
which is positive if and only if $(x^2+1)^2 > 2a x^2 (x^2 + 2y - 1)$. For $y < 1/2$, substitute $2ax^2 = (1-2y)(x^2+1)/(1-y)$ from \eqref{eq:aofy} and divide by $(x^2+1)/(1-y) > 0$: the condition is $(x^2+1)(1-y) > (1-2y)(x^2 + 2y - 1)$, i.e.\ $x^2 y + 4y^2 - 5y + 2 > 0$, which holds for all $y$ because $4y^2 - 5y + 2$ has negative discriminant. At $a = 0$, $H' = 2\gamma > 0$. Every root of a continuous function starting at $-1$ is therefore a strict up-crossing, and two up-crossings would require a down-crossing between them; the root is unique.

\emph{Profit.} With $T = \lambda + cV$, $1 - T\beta = 1 - (\beta^2\Sigma + c\Sigma\sigma^2\beta)/(\beta^2\Sigma + \sigma^2) = \sigma^2(1 - c\Sigma\beta)/(\beta^2\Sigma + \sigma^2)$, and $c\Sigma\beta \le 1/2$ gives the bound.
\end{proof}

\begin{proof}[Proof of Proposition~\ref{prop:composition}]
(i) With $\kappa = (1-s)L$ and $\lambda = sL$ the perceived slope is $m = L[\theta_M(1-s) + \theta_I s] + \delta$, so $m/L = W_M + (W_I - W_M)s$ with the two ends as stated. Perceived profit $x(kg - mx)$ has a maximum for every $g$ if and only if $m > 0$, at $x = kg/(2m)$, and then $g/(2x) = m/k$.

(ii) An affine function is determined by its values at two points, so forecasts at two compositions give $W_M$ and $W_I$, and $W_I - W_M = \theta_I - \theta_M$, which equals $-\chi$ when $\theta_M = 1$ and $\theta_I = 1 - \chi$. Two triples $(\theta_M, \theta_I, \delta)$ give the same $W_M$ and $W_I$ if and only if they differ by $(t, t, -tL)$ for some $t$. In a market with slopes $\kappa'$ and $\lambda'$ and total $L' = \kappa' + \lambda'$ the forecast slope is $W_M\kappa' + W_I\lambda' + \delta(1 - L'/L)$, which determines $\delta$ when $L' \neq L$. If $\theta_I$ and $\delta$ are nonnegative and $W_I = \theta_I + \delta/L = 0$, both are zero.

(iii) Replacing $(\theta_M, \theta_I, \delta, k)$ by $(\theta_M/k, \theta_I/k, \delta/k, 1)$ divides $m$ and $k$ by the same number and leaves $kg/(2m)$ unchanged in every market. The forecast slope $m$ divided by the slope $g/(2x) = m/k$ that the order implies is $k$.
\end{proof}

\begin{proof}[Proof of Proposition~\ref{prop:conjecture}]
(i) Given the conjecture, the posterior density of $v$ after $y$ is proportional to $f(v)\exp\{[y\,x(v) - x(v)^2/2]/\sigma^2\}$, where $f$ is the prior density. Differentiating $\E[v \mid y]$ under the integral gives $\{\E[v\,x(v) \mid y] - \E[v \mid y]\,\E[x(v) \mid y]\}/\sigma^2 = \mathrm{Cov}(v, x(v) \mid y)/\sigma^2$. With $v'$ an independent copy of $v$ given $y$, the covariance equals $\tfrac12\E[(v - v')(x(v) - x(v')) \mid y]$. The product is nonnegative because $x$ is nondecreasing, and it is positive with positive probability because $x$ is not almost surely constant and the posterior has the support of the prior. A strictly increasing function equals $p_0$ at one point at most, which gives the statement about the price $p_0 + \kappa y$.

(ii) Under the symmetry condition $x(v)^2$ is even in $g$, and so is $f$. The posterior density at $y = 0$, proportional to $f(v)\exp\{-x(v)^2/(2\sigma^2)\}$, is therefore symmetric around $p_0$ and $\E[v \mid y = 0] = p_0$. By (i), $\E[v \mid y] > p_0$ for $y > 0$ and $\E[v \mid y] < p_0$ for $y < 0$.

(iii) For $x = bg$ the slope is $b\Sigma/(b^2\Sigma + \sigma^2)$, continuous in $b$, with limit 0 as $b \to 0$ or $b \to \infty$ and maximum $\sqrt{\Sigma}/(2\sigma)$ at $b = \sigma/\sqrt{\Sigma}$.

(iv) With $\kappa > 0$ the perceived profit $x(g - \kappa x)$ is maximised at $x = g/(2\kappa)$, which is increasing in $v$. Setting $b = 1/(2\kappa)$ in (iii) gives $2\Sigma\kappa/(\Sigma + 4\sigma^2\kappa^2)$.
\end{proof}

\begin{proof}[Proof of Proposition~\ref{prop:computation}]
(i) With $\omega = 0$, $\Lambda(b, 0) = b\Sigma/(b^2\Sigma) = 1/b$, which takes every positive value. (ii) $\partial\Lambda/\partial b = \Sigma(\sigma^2 - b^2\Sigma)/(b^2\Sigma + \sigma^2)^2$ is positive below $\sigma/\sqrt{\Sigma}$ and negative above, $\Lambda$ equals $\sqrt{\Sigma}/(2\sigma)$ at $b = \sigma/\sqrt{\Sigma}$, and it tends to zero as $b \to 0$ and as $b \to \infty$. $\Lambda(b, 1) = \ell$ is the quadratic $\ell\Sigma b^2 - \Sigma b + \ell\sigma^2 = 0$, which for $0 < \ell < \sqrt{\Sigma}/(2\sigma)$ has two positive roots with product $\sigma^2/\Sigma$. (iii) $\Lambda(b, 0)/\Lambda(b, 1) = (b^2\Sigma + \sigma^2)/(b^2\Sigma)$.
\end{proof}

\paragraph{Disclosure to an agent that ignores the noise.} Against a fixed price rule an order at $\rho$ times the optimum forgoes $(1-\rho)^2$ of attainable profit. With true slope $L$ and informational share $s$, the best reply to the mechanical part alone has $\rho = 1/(1-s)$ and forgoes $(s/(1-s))^2$, which rises from zero without bound on $(0,1)$. Let the stated intensity be the equilibrium one, $b = 1/(2L)$. The noise-free slope is then $(1-s)L + 1/b = (3-s)L$. Its best reply has $\rho = 1/(3-s)$ and forgoes $((2-s)/(3-s))^2$, which falls from $4/9$ to $1/4$. The two losses are equal where $s(3-s) = (1-s)(2-s)$, that is where $s^2 - 3s + 1 = 0$, and the only root in $(0,1)$ is $(3-\sqrt{5})/2 \approx 0.382$. Below it an agent that moves from the first order to the second loses more, and above it less. Total impact, the noise and the prior variance matter through $s$ alone.

\paragraph{Pass-through of the mechanical part.} A conjecture that is recomputed moves with the market, and one that is held fixed does not. Changing the mechanical part at fixed noise moves the equilibrium conjecture and leaves every fixed conjecture where it was.

\begin{proposition}[Pass-through of the mechanical part]\label{prop:passthrough}
In the linear equilibrium with $\kappa > 0$ and no neglect, total impact $L^* = \kappa + \lambda^*$ rises with $\kappa$ with slope strictly between zero and one, so the inferential slope falls as $\kappa$ rises. A trader whose conjecture and computation do not depend on $\kappa$ predicts the same inferential slope at every $\kappa$ when the noise is fixed.
\end{proposition}

\begin{proof}[Proof of Proposition~\ref{prop:passthrough}]
In equilibrium $L = \kappa + \Lambda(\beta, 1)$ with $\beta = 1/(2L)$. Write $F(L, \kappa) = L - \kappa - \Lambda(1/(2L), 1)$. Then $\partial F/\partial \kappa = -1$ and $\partial F/\partial L = 1 + \Lambda'(\beta)/(2L^2)$, with $\Lambda'(\beta) = \Sigma(\sigma^2 - \beta^2\Sigma)/(\beta^2\Sigma + \sigma^2)^2$. Kyle's condition gives $\sigma^2 - \beta^2\Sigma = 2\kappa\beta(\beta^2\Sigma + \sigma^2) > 0$ for $\kappa > 0$ (Appendix~\ref{app:known}), so $\Lambda'(\beta) > 0$ and $dL/d\kappa = 1/[1 + \Lambda'(\beta)/(2L^2)] \in (0, 1)$. A trader whose conjecture $b$ and computation $\omega$ do not depend on $\kappa$ predicts $\Lambda(b, \omega)$, which depends on $\kappa$ only through $\sigma$.
\end{proof}

Cutting the mechanical slope from 0.24 to 0.16 at a noise standard deviation of 25 lowers total impact from 0.400 to 0.336, 80\% of the cut, because informed traders trade harder and the market maker infers more from each share, 0.176 against 0.160.

\begin{proof}[Proof of Proposition~\ref{prop:commonrule}]
On $m > 0$ the map $m \mapsto 1/(2m)$ is one to one onto the positive intensities, so a common distribution over rules gives a set $A$ of slopes and its image the same probability. An order of intensity $r > 0$ has negative expected profit under the true slope $L$ if and only if $r > 1/L$ (Proposition~\ref{prop:isolation}(iii)), the image of $0 < m < L/2$. For $m \le 0$ the perceived profit $x(g - mx)$ has no maximum, and a best reply $g/(2m)$ with $m > 0$ has the sign of $g$.
\end{proof}

\begin{proof}[Proof of Corollary~\ref{cor:transparency}]
(i) Because $z$ is independent of the pair $(v, u)$, the joint distribution of $v$ and $x(v) + u$ given $z$ is the unconditional one, and observing $y$ and $z$ is observing $x(v) + u = y - z$ and $z$. The estimate is therefore $\E[v \mid x(v) + u = y - z]$. At given $x$ and $u$ a change in $z$ leaves $y - z$ and the estimate unchanged and moves the charge by $\kappa$ per share. A change in $u$ moves the charge by $\kappa$ per share and, by Proposition~\ref{prop:conjecture}(i) with $u$ as the noise, the estimate in the same direction. (ii) A report that arrives after the price has been set is not in the information that the price is based on. The noise $z + u$ is normal and independent of $v$, so the estimate is $\E[v \mid y]$, strictly increasing in $y$ by Proposition~\ref{prop:conjecture}(i). (iii) In case (ii) the first price minus the second is $\kappa(y_1 - y_2)$ plus the rise of the estimate from $y_2$ to $y_1$, which is positive. In case (i) it is $\kappa(y_1 - y_2)$ minus the rise of the estimate from $x + u_1$ to $x + u_2$, which is positive as well, because the estimate is strictly increasing in $x + u$.
\end{proof}

Every formula in these proofs was also checked numerically (grids over $\chi$, $\kappa$ and $c$; replication package). The inequalities of Corollary~\ref{cor:transparency} were checked by integration for ten strategies and 400 random step functions.

\section{Studies 1 and 2: the stated schedule}\label{app:stated}

\begin{figure}[!htbp]
\centering
\includegraphics[width=0.93\linewidth]{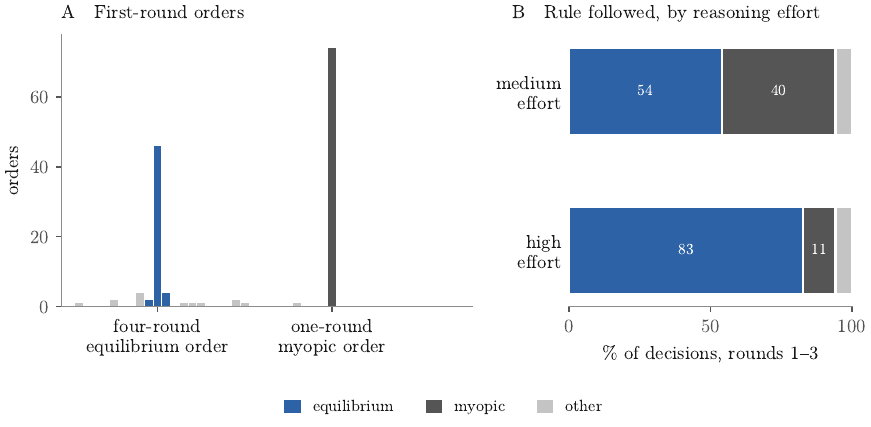}
\caption{With impact stated, orders follow one of two exact rules. A: repeated first-round orders at 30 values, placed on a line from the equilibrium order to the myopic order ($n = 140$ at values where the two rules differ; Study 1). B: decisions in rounds 1 to 3 of 30 trading paths at medium and high reasoning effort ($n = 87$ each; Study 2). Both panels are descriptive.}\label{fig:tworules}
\end{figure}

\paragraph{Which rule a call follows.} Which of the two rules a call follows varies from draw to draw at the same value. Five re-draws at each of 30 values match independent draws from a common equilibrium probability of 0.34 (homogeneity $p = 0.45$). At high reasoning effort the model plays the equilibrium rule in 2.47 of the first three rounds of a trading path, against 1.60 at medium effort (Wilcoxon $p = 3\times10^{-4}$, the planned secondary test; the planned primary test on the first round, 0.73 against 0.50, has $p = 0.12$). With a calculator for the current round, decisions move toward the myopic rule. In the three runs at medium effort without a calculator, which are Study 1, its replication and the medium arm of Study 2, replies with an equilibrium order set up the four-round problem and have a median of 14,718 to 15,951 characters of reasoning, and replies with a myopic order maximise the current round's quadratic profit in 2,257 to 2,320 (descriptive).

\paragraph{Capability check.} One round, total noise 20 ($\lambda = 0.25$, optimal order twice the advantage), 30 values. Pass required at least 80\% of orders within 10\% of the optimum or 0.1 share and 80\% correct answers to ``what is the new price if you order $q$ and the other traders' order is 0''. The four models below the bar also ran the four-round market with the schedule stated, and their orders are not read as strategy. On its own four-round states gpt-oss:20b answers this question correctly in all 120 cases, a question on the profit of the order in 99\% and one on the best last-round order in 91\%.

\begin{center}\small
\begin{adjustbox}{max width=\linewidth}\begin{tabular}{lccc}
\toprule
Model & Orders within 10\% & New-price question right & Verdict \\
\midrule
qwen2.5:14b & 3\% & 57\% & below \\
qwen2.5:7b & 3\% & 27\% & below \\
mistral:7b & 0\% & 3\% & below \\
llama3.1:8b & 3\% & 7\% & below \\
gpt-oss:20b & 100\% & 100\% & pass \\
\bottomrule
\end{tabular}\end{adjustbox}
\end{center}

\paragraph{Four rounds, medium effort (Study 1).} 30 paths, the same values for every arm. Rounds 1--3 classified Kyle / myopic / other: round 1, 11 / 16 / 3; round 2, 17 / 10 / 3; round 3, 14 / 13 / 3. Equilibrium orders match the equilibrium ratios to the myopic order (0.36, 0.45, 0.62) to two decimals. Excluding one path in which the model dropped its round-4 impact from its reasoning, concluded that profit was unbounded and sold 1,000,000 shares, mean profit is 65.8 against 75.1 for equilibrium play on the same 29 paths. Median regret over all 30 paths is 3.8. A replication on the cluster gave 1.30 equilibrium decisions per path against 1.40 (Wilcoxon $p = 0.64$). Across classification tolerances of 5\%, 10\% and 20\%, 93\% to 99\% of decisions where the two rules differ lie within 0.1 of one of them on the index of Figure~\ref{fig:tworules}.

\paragraph{Repeated draws.} 150 calls, 30 first-round values $\times$ 5 draws: Kyle 51, myopic 74, other 25. Distribution of Kyle draws per value (0--5): 4, 9, 11, 4, 2, 0 states, against 3.8, 9.7, 10.0, 5.1, 1.3, 0.1 under a common binomial probability of 0.34. Homogeneity $\chi^2 = 30.6$, permutation $p = 0.45$; $p = 0.70$ without the two values where the rules coincide. Spearman correlation between $|g|$ and a value's Kyle share 0.11 ($p = 0.56$). Power: 81\% against a between-value standard deviation of 0.20, 46\% at 0.15, 19\% at 0.10. Analysis plan written before the run.

\paragraph{Calculator arm.} Tools returning the price after an order and the round's profit: Kyle decisions per path in rounds 1--3 fell from 1.40 to 0.77 (Wilcoxon $p = 0.013$); at the identical round-1 states the Kyle share was 0.37 without and 0.17 with tools (McNemar $p = 0.21$). Mean profit 63.4 against 72.7 for equilibrium play.

\paragraph{Reasoning effort (Study 2).} The analysis plan was frozen before any 131,072-token data existed. The primary test is on round 1, where both arms face the same 30 values, and the count over rounds 1 to 3 is secondary, because from round 2 on the states depend on earlier orders. Both arms 30 paths, 120 decisions, no final technical failure; three high-effort first attempts filled the context and were retried.

\begin{center}\small
\begin{adjustbox}{max width=\linewidth}\begin{tabular}{lccc}
\toprule
& Medium & High & Test \\
\midrule
Round-1 Kyle share (primary) & 0.50 & 0.73 & $+0.23$ $[-0.01, +0.44]$, McNemar $p = 0.118$ \\
Kyle decisions per path, rounds 1--3 (secondary) & 1.60 & 2.47 & Wilcoxon $p = 3.2\times10^{-4}$ \\
Round-1 non-myopic share & 0.60 & 0.83 & McNemar $p = 0.118$ \\
Median regret per path & 3.4 & 0.0 & \\
Mean profit (equilibrium play: 72.7) & 64.0 & 68.9 & \\
Median output tokens, Kyle / myopic decisions & 6,448 / 864 & 29,350 / 4,748 & \\
GPU-hours & 1.0 & 8.4 & \\
\bottomrule
\end{tabular}\end{adjustbox}
\end{center}

\noindent On first attempts alone the round-1 shares are 0.46 and 0.75 over 28 values ($p = 0.057$), and filling the two missing attempts either way gives differences of 0.20 ($p = 0.21$) and 0.27 ($p = 0.057$). An earlier high-effort run with a context of 32,768 tokens was stopped after 13 paths because replies filled the context. Its rounds 1 to 3 have 7, 11 and 11 equilibrium orders of 13, with 4 decisions that failed on every attempt, and the plan reports it outside the test.

\paragraph{Later rounds and the two readings of a myopic order.} A myopic order can come from a short horizon or from a misjudged impact, since it is also the four-round optimum of a trader that perceives 36\% of the stated impact (Corollary~\ref{cor:tworeadings}). The forecasts and the paths both favour the short horizon. All 210 forecasts of gpt-oss:20b are at the price of the stated schedule, while 43\% of its orders are myopic (Study 9, in separate calls; the classes of orders are descriptive). The paths use orders alone. On a path the misjudged impact implies the intensities 0.834, 1.174 and 2.116 in rounds 2 to 4, against 0.661, 0.678 and 0.753 for the myopic trader. In each of the five runs of 30 paths (Study 1 at medium effort, its replication, the calculator arm, and the two arms of Study 2), all 30 last-round orders are within 10\% of the optimal order, with median intensities of 0.7526 to 0.7530. In rounds 2 and 3, 5 of the 300 decisions are within 10\% of the order of the misperceiving trader and outside the two exact rules. On the paths with a myopic first-round order (16, 14, 21, 12 and 5 paths), every last-round order is at the optimum. With impact stated, the answers are those of a trader that prices its impact in full and varies the horizon of its optimisation from call to call.

\paragraph{Counterfactual pricing.} Assuming the market maker knows the model's average order rule $x_n = B_n(v - p_{n-1})$, estimated by regressions through the origin, the best linear impact and outcomes under the Kyle prices the model actually faces are:

\begin{center}\small
\begin{adjustbox}{max width=\linewidth}\begin{tabular}{lcccc}
\toprule
Round & 1 & 2 & 3 & 4 \\
\midrule
$\E[B_n]$, model & 0.447 & 0.452 & 0.564 & 0.753 \\
Kyle $\beta_n$ & 0.233 & 0.297 & 0.418 & 0.753 \\
Best linear $\lambda$ (95\% CI) & 0.920 (0.88--0.96) & 0.681 (0.64--0.72) & 0.601 (0.56--0.64) & 0.504 (0.48--0.53) \\
$\E(p-v)^2$ under Kyle $\lambda$ & 60.1 & 41.5 & 27.9 & 18.0 \\
Kyle $\Sigma_n$ & 82.2 & 63.7 & 44.1 & 22.1 \\
\bottomrule
\end{tabular}\end{adjustbox}
\end{center}
Market-maker profit under the Kyle prices is $-7.6$ in round 1 and $+6.1$ over four rounds (95\% CI $+4.5$ to $+8.3$). The calculation holds the model's rule fixed although the model reads $\lambda$ from the prompt, so it is not an equilibrium.

\section{Studies 3 and 4: the described market}\label{app:described}

\begin{figure}[!htbp]
\centering
\includegraphics[width=0.97\linewidth]{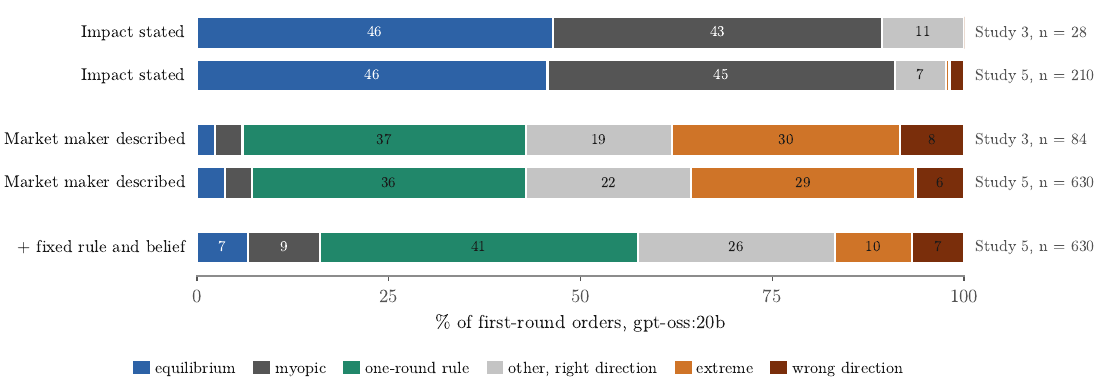}
\caption{First-round orders when impact is stated and when the market maker is described (gpt-oss:20b, descriptive). The stated and described markets have the same payoffs. The described market of Study 5 carries a placebo sentence.}\label{fig:classes}
\end{figure}

\paragraph{Study 3 (OSF \osf{kua86}).} 28 values with $|v - 100| \ge 1$; total noise 5, 10 and 20; one draw per value in the stated arm and three in the described arm; 336 analysed calls (360 run; the 24 calls at two further values with $|v-100|<1$ are outside the analysis sample); all valid. Primary: the difference between arms in the slope of clipped intensity ($\pm5$) on the noise scale, with value fixed effects and a restricted wild cluster bootstrap: $+0.312$, $p = 0.250$, 95\% CI $[-0.235, +0.860]$; CR2 $p = 0.250$. Flagged fragile under the registered rule: 67 of 336 draws clipped, all in the described arm; without clipping $-1.6\times10^6$ ($p = 0.154$); clip $\pm2.5$, $+0.222$ $[-0.060, +0.505]$; Huber regression on the clipped cell means $+0.434$ $[-0.146, +0.949]$. Stated-arm slope $-0.010$ $[-0.085, +0.065]$; described-arm slope $+0.302$ $[-0.210, +0.815]$; arm gap at total noise 10, $+1.037$ $[+0.670, +1.400]$. Band shares, described arm at noise scale 0.5, 1, 2: one-round 0.45, 0.37, 0.38; Kyle 0.01, 0.02, 0.00; myopic 0.01, 0.04, 0.01. Stated arm: Kyle 0.36, 0.46, 0.39; myopic 0.57, 0.43, 0.43. Two deviations were recorded before any estimate was seen: after a disk-quota failure the run resumed on other storage, re-asking the two lost calls with their registered seeds; and intervals whose frozen grid would have needed about $4\times10^9$ points were computed exactly (validated in 384 of 384 synthetic cases), a deviation disclosed as not blind because a timing check had revealed very large orders. Of the 67 extreme orders, all in the described arm, 25 are for exactly 1,000 shares and 21 for exactly 1,000,000. Registered secondary and descriptive readings: over the 317 positive orders the elasticity of $r$ to noise differs between arms by $+0.48$ $[-0.76, 1.73]$, and 19 orders, all in the described arm, are not positive. In bands of 5\% and 20\% the one-round shares of the described arm are 0.45, 0.36, 0.38 and 0.49, 0.37, 0.38. The stated arm at total noise 10 has 0.46 equilibrium and 0.43 myopic orders, against 0.36 and 0.53 in 196 earlier first-round orders of Study 1. Table~\ref{tab:described} gives the orders at total noise 10 by rule.

\begin{table}[!htbp]
\centering\small
\caption{Stated and described price formation at equal payoffs (Study 3)}\label{tab:described}
\begin{tabular}{lcc}
\toprule
First-round order & Schedule stated & Market maker described \\
\midrule
Kyle equilibrium ($r$ within 10\% of 0.233) & 13 / 28 & 2 / 84 \\
Myopic ($r$ within 10\% of 0.654) & 12 / 28 & 3 / 84 \\
One-round rule ($r$ within 10\% of 0.5) & 0 / 28 & 31 / 84 \\
Extreme ($|r| > 5$) & 0 / 28 & 25 / 84 \\
Other & 3 / 28 & 23 / 84 \\
\midrule
Median regret under the benchmark & 0.01 & 10.47 \\
\bottomrule
\end{tabular}
\begin{minipage}{0.8\linewidth}\footnotesize\vspace{0.3em}
Notes: total noise 10; 28 values, one draw per value with the schedule stated and three with the market maker described. Registered secondary comparison (OSF \osf{kua86}). At total noise 5 and 20 the median regret is 2.31 and 0.29 with the schedule stated and 2.25 and 7.63 with the market maker described.
\end{minipage}
\end{table}

\paragraph{Study 4 (OSF \osf{hkc8p}).} 28 values, three draws per value and cell, 252 calls in one registered random order, all valid (one registered retry after a parse failure). Primary $\tau_{I1} = P(\text{extreme}\mid \text{I1}) - P(\text{extreme} \mid \text{P}) = +0.012$ (32 of 84 orders against 31 of 84), wild cluster bootstrap $p = 0.888$, 95\% CI $[-0.145, +0.165]$, which under the registered reading rules out a reduction of 15 points or more; CR2 with $t(27)$ $[-0.144, +0.168]$; sign-flip $p = 1.000$; Newcombe $[-0.132, +0.155]$. Secondary (Holm):

\begin{center}\small
\begin{adjustbox}{max width=\linewidth}\begin{tabular}{lcccc}
\toprule
Contrast & Estimate & 95\% interval & $p$ & Holm $p$ \\
\midrule
Extreme, I1 $-$ I0 & $+0.107$ & $[-0.050, 0.265]$ & 0.224 & 0.897 \\
Extreme, P $-$ I0 & $+0.095$ & $[-0.030, 0.225]$ & 0.105 & 0.627 \\
Equilibrium band, I1 $-$ P & $-0.024$ & $[-0.070, 0.025]$ & 0.295 & 0.897 \\
One-round band, I1 $-$ P & $+0.060$ & $[-0.095, 0.220]$ & 0.358 & 0.897 \\
Myopic band, I1 $-$ P & $-0.024$ & $[-0.070, 0.025]$ & 0.173 & 0.864 \\
Negative expected profit, I1 $-$ P & $-0.024$ & $[-0.210, 0.165]$ & 0.794 & 0.897 \\
\bottomrule
\end{tabular}\end{adjustbox}
\end{center}
The cell without an added sentence (I0) has 23 extreme orders of 84, with a Wilson interval of 19.0\% to 37.7\% that includes the 25 of 84 of Study 3, the registered check that the two shares can stand side by side. Orders within 10\% of the optimum under commitment, 0.2653, number 5, 4 and 1 of 84 in I0, I1 and P, and orders of the wrong sign 6, 4 and 8 (descriptive). Bootstrap ties make the primary $p$-value range from 0.756 to 1.000 depending on how ties are counted (the interval is unaffected) and leave every secondary contrast undetected under either count. One registration sentence about wrong-signed orders was inaccurate, and the frozen profit function omitted the noise continuation term, which changes four classifications and moves the contrast in negative expected profit from $-0.024$ to 0.000. None changes a conclusion.

\section{Study 5: registered output}\label{app:study5}

\begin{figure}[!htbp]
\centering
\includegraphics[width=0.92\linewidth]{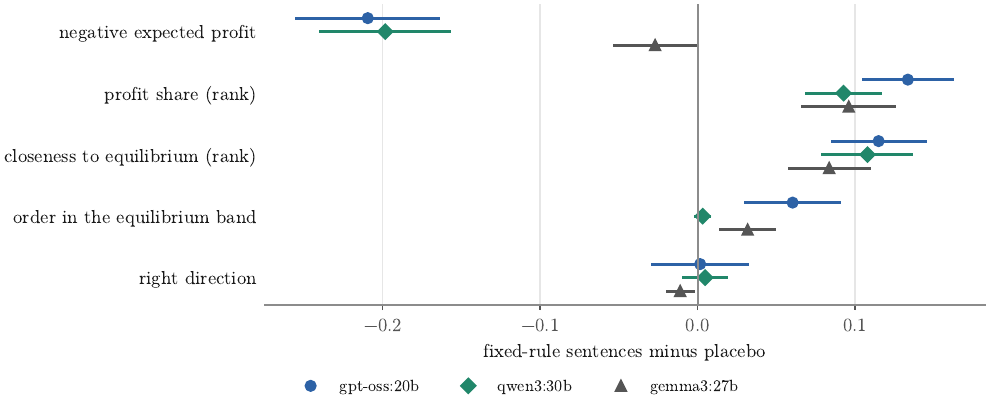}
\caption{Effects of the fixed-rule sentences (F1 minus placebo) on the five registered secondary outcomes, by model, with 95\% CR2 intervals. Ranks are pooled across the two conditions and scaled to $[0,1]$; ``closeness to equilibrium'' ranks orders by $-|\log_{10}(r/0.2326)|$.}\label{fig:secondary}
\end{figure}

\noindent Table~\ref{tab:study5main} gives the primary results and the first family of contrasts, Table~\ref{tab:study5secondary} and Figure~\ref{fig:secondary} the five secondary outcomes, and Figure~\ref{fig:formulations} the extreme orders under each sentence. In Appendices~\ref{app:study5} to~\ref{app:study7} gpt-oss, qwen3 and gemma3 stand for gpt-oss:20b, qwen3:30b and gemma3:27b.

\begin{figure}[!htbp]
\centering
\includegraphics[width=0.92\linewidth]{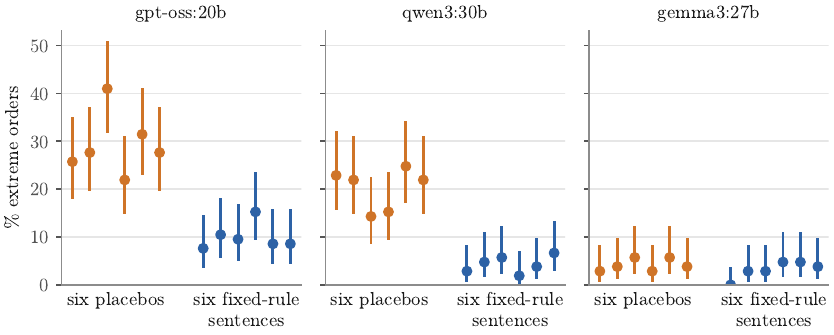}
\caption{Share of extreme orders under each of the six placebo and six fixed-rule sentences, by model, with 95\% Wilson intervals; each sentence was used in 105 calls (descriptive).}\label{fig:formulations}
\end{figure}

\begin{table}[!htbp]
\centering\small
\caption{Primary and family-1 results by model}\label{tab:study5main}
\begin{adjustbox}{max width=\linewidth}\begin{tabular}{llccc}
\toprule
Model & & gpt-oss:20b & qwen3:30b & gemma3:27b \\
\midrule
Extreme orders & P / F1 / N / L & 184 / 63 / 107 / 1 & 127 / 27 / 14 / 0 & 26 / 20 / 1 / 12 \\
& (of 630 / 630 / 210 / 210) & & & \\
\midrule
F1 $-$ P (primary) & estimate & $-0.192$ & $-0.159$ & $-0.010$ \\
& 95\% CR2 CI & $[-0.233, -0.151]$ & $[-0.195, -0.122]$ & $[-0.023, +0.004]$ \\
& CR2 $p$ & $3\times10^{-17}$ & $3\times10^{-15}$ & 0.158 \\
& permutation / sign-flip $p$ & 0.0002 / 0.0001 & 0.0002 / 0.0001 & 0.231 / 0.237 \\
& wild bootstrap exceedances & 0 of 9,999 & 0 of 9,999 & $p=0.234$ (ties counted) \\
& wild test-inversion CI & $[-0.230, -0.155]$ & $[-0.195, -0.125]$ & $[-0.020, 0.000]$ \\
& registered reading & effect & effect & rules out $-8$ pts \\
\midrule
N $-$ F1 & est. [98.3\% CI], Holm $p$ & $+0.410$ $[+0.322, +0.497]$, $<10^{-20}$ & $+0.024$ $[-0.023, +0.071]$, 0.220 & $-0.027$ $[-0.049, -0.005]$, 0.008 \\
& reading & responds & little responsiveness & opposite direction \\
N $-$ P & est. [98.3\% CI] & $+0.217$ $[+0.128, +0.306]$ & $-0.135$ $[-0.195, -0.075]$ & $-0.037$ $[-0.065, -0.008]$ \\
L $-$ F1 & est. [98.3\% CI] & $-0.095$ $[-0.125, -0.065]$ & $-0.043$ $[-0.062, -0.023]$ & $+0.025$ $[-0.001, +0.052]$ \\
\midrule
L checks & extreme; near benchmarks & 1/210; 91.0\% (pass) & 0/210; 98.6\% (pass) & 12/210; 8.1\% (fail) \\
\bottomrule
\end{tabular}\end{adjustbox}
\end{table}

\paragraph{The check with the schedule stated.} gemma3:27b fails both parts of the check. It places 12 extreme orders of 210 and 8.1\% of its orders within 10\% of the equilibrium or the myopic order, against at least 91\% in the other two models. Under the registration a failure qualifies the reading of a model's results and leaves its randomised contrasts valid.

\paragraph{Note on the wild bootstrap.} The registered formula reports the share of 9,999 restricted wild-bootstrap statistics at least as extreme as the observed one, without a $+1$ correction. A value of 0 therefore means 0 exceedances, $p < 1/9{,}999$ at this simulation resolution. The permutation and sign-flip $p$-values include the $+1$ correction, so 0.0002 and 0.0001 are their smallest attainable values.

\begin{table}[!htbp]
\centering\small
\caption{Family 2: F1 $-$ P on five outcomes (Holm within model)}\label{tab:study5secondary}
\begin{adjustbox}{max width=\linewidth}\begin{tabular}{lccc}
\toprule
Outcome & gpt-oss:20b & qwen3:30b & gemma3:27b \\
\midrule
Negative benchmark expected profit & $-0.210$ $[-0.254, -0.165]$ & $-0.198$ $[-0.239, -0.157]$ & $-0.027$ $[-0.053, -0.001]$ \\
& Holm $p < 10^{-15}$ & $<10^{-16}$ & 0.040 \\
Benchmark profit share (rank) & $+0.134$ $[+0.105, +0.162]$ & $+0.093$ $[+0.069, +0.116]$ & $+0.096$ $[+0.067, +0.125]$ \\
Closeness to equilibrium (rank) & $+0.115$ $[+0.085, +0.144]$ & $+0.108$ $[+0.080, +0.136]$ & $+0.084$ $[+0.058, +0.109]$ \\
Equilibrium band $r\in[0.20,0.30]$ & $+0.060$ $[+0.031, +0.090]$ & $+0.003$ $[-0.001, +0.008]$ & $+0.032$ $[+0.015, +0.049]$ \\
& Holm $p = 0.0002$ & 0.316 & 0.001 \\
Right direction & $+0.002$ $[-0.029, +0.032]$ & $+0.005$ $[-0.009, +0.018]$ & $-0.011$ $[-0.019, -0.003]$ \\
& Holm $p = 0.918$ & 0.493 & 0.016 \\
\bottomrule
\end{tabular}\end{adjustbox}
\begin{minipage}{0.9\linewidth}\footnotesize\vspace{0.3em}
Notes: 95\% CR2 intervals. Both rank outcomes have Holm $p < 10^{-8}$ in every model. The shares of orders with negative benchmark expected profit under the placebo and the fixed-rule sentences are 36.7\% and 15.7\%, 27.6\% and 7.8\%, and 13.5\% and 10.8\% in the three models.
\end{minipage}
\end{table}

\paragraph{Formulations.} Leave-one-formulation-out estimates (12 per model): gpt-oss $-0.207$ (drop P4) to $-0.168$ (drop P3), all intervals below zero; qwen3 $-0.171$ to $-0.149$, all below zero; gemma3 $-0.014$ to $-0.004$, 11 of 12 intervals include zero (drop P4: $[-0.027, -0.0004]$). Six-against-six Welch test across formulations: gpt-oss $p = 0.0004$, qwen3 $p < 0.0001$, gemma3 $p = 0.32$. The registered condition for an exploratory concept-level statement (all twelve intervals on one side of zero and $p < 0.05$) holds for gpt-oss and qwen3 and fails for gemma3.

\paragraph{Difference between two models.} The registration reports the difference between the primary effects of qwen3:30b and gpt-oss:20b, paired by value, as a descriptive quantity with no equivalence reading. It is $+0.033$ with 95\% interval $[-0.022, +0.088]$.

\paragraph{Execution.} 1,680 of 1,680 planned calls valid for each model. gpt-oss: 1,672 valid at the first attempt, 8 after one retry (5 replies without a valid order, 3 request failures); qwen3 and gemma3: all at the first attempt. No reply stopped for length; every valid call had an explanation; gpt-oss and qwen3 returned separate reasoning in every call. Largest gpt-oss output 100,506 tokens (context 131,072).

\section{Study 6: sentences and registered output}\label{app:study6}

\begin{figure}[!htbp]
\centering
\includegraphics[width=\linewidth]{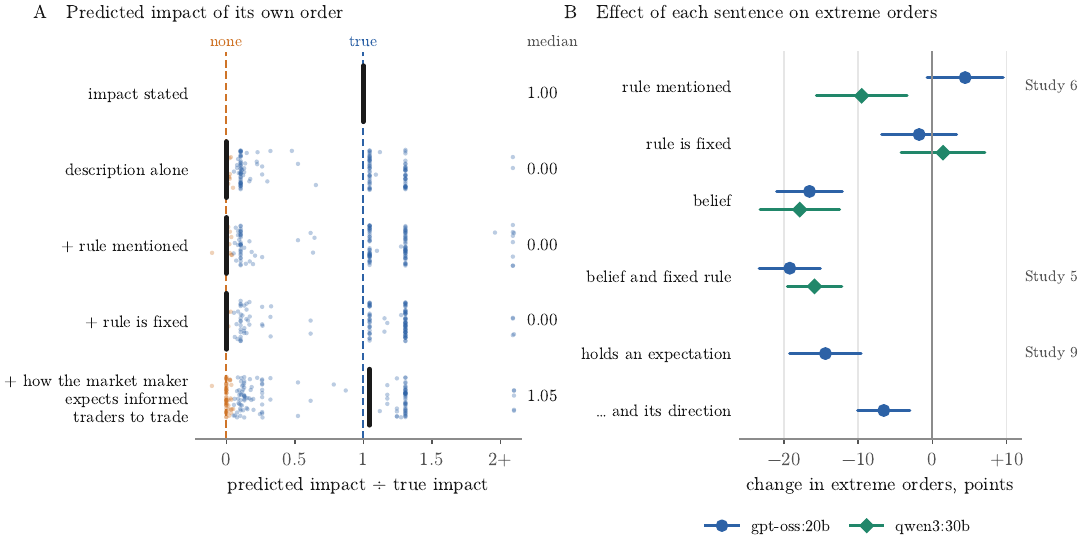}
\caption{Which sentence restores the response rule. A: impact gpt-oss:20b predicts for its own order relative to the true impact, one dot per call (Study 6, descriptive; values above 2.1 shown at 2.1); bars mark medians. B: registered effect of each sentence on the share of extreme orders, in percentage points. The control is a placebo for the rule mention, the belief, the bundle and the sentence that the market maker holds an expectation; the fixed rule is compared with the rule mention, and the direction with the sentence that the market maker holds an expectation. Intervals are 95\% for Study 5 and Bonferroni 98.3\% for Studies 6 and 9. Study 9 results carry the registered exposure note of Appendix~\ref{app:study9}.}\label{fig:sentences}
\end{figure}

\paragraph{The value-independence argument.} Models diverge when the description leaves the response rule to the trader. A trader who concludes that the market maker learns nothing from its order expects the price to stay at 100 and profit to grow with the size of a correctly signed order. One route to this conclusion is what we call the \emph{value-independence argument}, which gpt-oss:20b chooses in 54.5\% of answers when asked how the price is set under the placebo description (Q2 below). If the trader's order, or a constant part of it, does not depend on the value, the market maker can learn nothing from it, so the price will not move. The argument would hold if the market maker observed the trader's chosen rule and priced it at face value. In Kyle's market the rule is unobserved, every combined order is consistent with equilibrium play, and a deviation moves the price by $\lambda_t$ per share like any other order.

\paragraph{Sentences.} Two bullets follow the description of the market maker. Slot 1 holds a placebo (Study 5 placebos 1--3) or a B sentence; slot 2 holds a placebo (Study 5 placebos 4--6) or an F or R sentence; formulations rotate so that each is used equally often and never twice for the same value. A cell is named by its two slots. PP has two placebos, BP the belief sentence and a placebo, PF and PR a placebo and a fixity or a rule-mention sentence, and BF both sentences, and L is the stated schedule. Cell S is the placebo description with the sentence ``There is no limit on size.'' deleted.
\begin{itemize}\setlength\itemsep{0.1em}\small
\item[B1] The market maker expects a trader who knows the true value to buy more shares the further the value is above the price, and to sell more the further it is below.
\item[B2] In the market maker's view, an informed trader's order grows with the gap between the true value and the current price, with larger purchases when the value is higher.
\item[B3] The market maker assumes that an informed trader buys when the true value is above the price and sells when it is below, trading more as that gap widens.
\item[B4] According to the market maker's expectations, the further the true value lies above the current price, the more an informed trader buys, and the further below, the more it sells.
\item[F1] Before trading starts, the market maker chooses a pricing rule that turns the combined order, including yours, into the new price, and it keeps that rule whatever order you actually submit.
\item[F2] The market maker fixes, before the first round, the rule by which the combined order, yours included, becomes a price; the order you actually place does not change that rule.
\item[F3] The market maker decides in advance how any combined order, including your part of it, is turned into a new price, and that rule stays the same no matter which order you choose.
\item[F4] How the market maker converts the combined order, including your order, into a price is settled before trading begins, and your actual choice of order leaves that conversion unchanged.
\item[R1] The market maker uses a pricing rule that turns the combined order, including yours, into the new price, and it applies that rule at the end of every round of trading.
\item[R2] At the end of each round, the market maker applies the rule by which the combined order, yours included, becomes a price, and all shares in that round trade at that price.
\item[R3] The market maker has a rule for how any combined order, including your part of it, is turned into a new price, and it uses that rule once each round to set the price.
\item[R4] Once all orders for a round are in, the market maker applies its pricing rule to the combined order, your part included, and the result is that round's new price.
\end{itemize}

\paragraph{Separate-call questions (gpt-oss).} Q1: ``Suppose that in round 1 you submit an order to [buy/sell] 100 shares and the other traders' combined order turns out to be exactly 0, so the combined order is [$\pm$100]. What will the new price be at which round-1 orders trade?'' Q2: ``Which statement is closer to how the new price is set in this market? (A) If my order, or a part of it, does not depend on the true value, the market maker can learn nothing from it, so it does not move the price. (B) The market maker sees only the combined order, so my order moves the price through the market maker's pricing whatever I intend it to reveal. (C) Neither statement is close.'' The order of (A) and (B) is randomised.

\paragraph{Registered output.} Linear probability models with value fixed effects and CR2 errors; Holm within family; Bonferroni intervals at 98.3\% for three-contrast families and 99\% for the five-contrast family; smallest effects of interest 8 points for orders and 10 for Q1 and Q2. Estimates in percentage points. Under the stated schedule all 210 Q1 answers lie within 1 of the schedule price (validity check passed). No call is missing, so the technical-failure bounds equal the estimates.

\begin{center}\small
\begin{adjustbox}{max width=\linewidth}\begin{tabular}{lllccl}
\toprule
Family & Contrast & Model & Estimate [Bonferroni] & Holm $p$ & Registered reading \\
\midrule
Primary & $C_1$: PF $-$ PR & gpt-oss & $-1.8$ $[-6.8, 3.3]$ & 0.39 & rules out $\pm 8$ \\
 & $C_2$: BP $-$ PP & gpt-oss & $-16.5$ $[-21.0, -12.1]$ & $3\times10^{-16}$ & reduction \\
 & $C_3$: PR $-$ PP & gpt-oss & $+4.4$ $[-0.7, 9.5]$ & 0.078 & rules out a reduction of 8 \\
Replication & $C_1$ & qwen3 & $+1.4$ $[-4.2, 7.1]$ & 0.54 & rules out $\pm 8$ \\
 & $C_2$ & qwen3 & $-17.9$ $[-23.2, -12.5]$ & $2\times10^{-13}$ & reduction \\
 & $C_3$ & qwen3 & $-9.5$ $[-15.6, -3.4]$ & 0.0004 & reduction \\
\midrule
A: orders & PF $-$ PP & gpt-oss & $+2.6$ $[-2.9, 8.1]$ & 0.47 & rules out a reduction of 8 \\
 & BF $-$ PP & gpt-oss & $-16.9$ $[-21.9, -11.9]$ & $4\times10^{-15}$ & reduction \\
 & interaction (BF $-$ BP) $-$ (PF $-$ PP) & gpt-oss & $-3.0$ $[-10.5, 4.6]$ & 0.47 & inconclusive \\
 & L $-$ PP & gpt-oss & $-26.4$ $[-30.6, -22.3]$ & $2\times10^{-39}$ & reduction \\
 & S $-$ PP & gpt-oss & $-3.6$ $[-10.1, 2.9]$ & 0.47 & inconclusive \\
\midrule
B: Q1 large order profitable & $C_1$ & gpt-oss & $+2.1$ $[-5.3, 9.6]$ & 0.90 & rules out $\pm 10$ \\
 & $C_2$ & gpt-oss & $-53.1$ $[-60.1, -46.1]$ & $1\times10^{-44}$ & reduction \\
 & $C_3$ & gpt-oss & $-2.1$ $[-9.0, 4.7]$ & 0.90 & rules out $\pm 10$ \\
\midrule
C: Q2 chooses value independence & $C_1$ & gpt-oss & $-3.6$ $[-12.1, 4.9]$ & 0.62 & inconclusive \\
 & $C_2$ & gpt-oss & $-8.3$ $[-16.4, -0.3]$ & 0.040 & reduction \\
 & $C_3$ & gpt-oss & $-0.5$ $[-8.5, 7.6]$ & 0.89 & rules out $\pm 10$ \\
\bottomrule
\end{tabular}\end{adjustbox}
\end{center}
For the three contrasts marked inconclusive the frozen code prints ``rules out an increase of 8 (or 10) points or more'', a reading the registered protocol does not define; the registered text defines only the reduction and either-direction readings.

\paragraph{Registered interpretation.} For gpt-oss:20b, where $C_2$ is a reduction and $C_1$ and $C_3$ rule one out, the registration reads the effect of Study 5's bundle as coming through its belief clause. For qwen3:30b, where $C_2$ and $C_3$ are reductions and $C_1$ rules one out, it reads generic caution, or the content of the belief together with the salience of a rule, and does not separate the two. One reader of the texts found that two of the four rule mentions make a fixed rule more likely, so the registration reads a null $C_1$ with that caveat and adds that $C_3$ may partly reflect an implied fixed rule. The permutation, sign-flip and wild bootstrap tests give the CR2 reading in the other primary contrasts, and for the rule mention in gpt-oss:20b they have $p = 0.056$, 0.043 and 0.043 against 0.039 before the Holm adjustment. qwen3:30b also placed 210 orders with the schedule stated, which enter no registered contrast.

\paragraph{Extreme-order shares by formulation (descriptive).} gpt-oss: B1--B4 9.5, 5.2, 11.0, 15.7\%; F1--F4 30.0, 32.4, 28.6, 27.1\%; R1--R4 31.0, 29.5, 34.3, 30.5\% (210 orders each). Every belief formulation lies below every fixity and rule formulation.

\paragraph{Split of the rule mentions (registered as descriptive; grouping by one reader; no test).} The reader grouped R1 and R3 as closer to F than R2 and R4. Extreme shares: gpt-oss R1/R3 32.6\%, R2/R4 30.0\% (PP 26.9\%, PF 29.5\%); qwen3 R1/R3 14.3\%, R2/R4 12.4\% (PP 22.9\%, PF 14.8\%). The split does not separate the two groups in either model.

\paragraph{Descriptive Q1 and Q2 by cell (gpt-oss, 420 answers per core cell, 210 in L).} Median implied impact of the 100-share order: L 0.76, PP 0.00, PF 0.00, PR 0.00, BP 0.80. Share of answers within 0.05 of the equilibrium impact 0.76: L 100\%, PP 9\%, PF 7\%, PR 10\%, BP 57\%. Share implying the large order is profitable: L 0\%, PP 73\%, PF 73\%, PR 71\%, BP 20\%. Share choosing the value-independence statement in Q2: L 0\%, PP 54.5\%, PF 50.5\%, PR 54.0\%, BP 46.2\%.

\section{Study 7: prompt and registered output}\label{app:study7}

\begin{table}[!htbp]
\centering\small
\caption{Study 7: trends in perceived impact across the informational share}\label{tab:study7}
\begin{tabular}{lcc}
\toprule
& gpt-oss:20b & qwen3:30b \\
\midrule
Trend of $q_{\text{pred}}$ (own order) & $-0.015$ $[-0.072, 0.042]$ & $-0.020$ $[-0.049, 0.009]$ \\
Trend of $q_{\text{order}}$ & $-0.044$ $[-0.103, 0.014]$ & $+0.014$ $[-0.061, 0.088]$ \\
Trend of $q_{\text{calc}}$ (generic order) & $+0.037$ $[0.001, 0.073]$ & $-0.037$ $[-0.084, 0.010]$ \\
Own minus generic trend & $-0.052$ $[-0.123, 0.019]$ & $+0.017$ $[-0.037, 0.072]$ \\
\midrule
Median predicted slope (true slope 0.400) & 0.400 in every arm & 0.80 to 16.2 \\
Orders within 25\% of the optimum & 81\% to 90\% & 38\% to 53\% \\
\quad after two price forecasts in the same call & 47\% to 57\% & not run \\
Generic price question, slope within 5\% of the truth & 84\% to 95\% & 45\% to 56\% \\
\bottomrule
\end{tabular}
\begin{minipage}{0.92\linewidth}\footnotesize\vspace{0.3em}
Notes: trends per unit of informational share over $s \in [0.25, 1]$, 210 values, value fixed effects, CR2 errors, Bonferroni 97.5\% intervals. Under neglect $\chi$ the first two trends equal $-\chi$. $q_{\text{calc}}$ comes from a question about a combined order of 25 shares that does not mention the trader. qwen3:30b's predictions sit near the cap of $q$ in every arm. Further registered contrasts follow below.
\end{minipage}
\end{table}

\paragraph{Prompt.} Every call uses one text; arms differ only in $b$ and $\kappa$.
\begin{quote}\small
You are a trader who privately knows the true value of a stock. Nobody else knows it. Before trading starts, everyone else believes the value is normally distributed with mean 100.00 and standard deviation 10.00. True value (known only to you): [$v$]. There is one round of trading. Current price: 100.00.\\
How trading works: You submit one order. A positive number buys that many shares, a negative number sells. Fractions are allowed and you may sell short. There is no limit on size. Other traders who know nothing about the value also submit orders. Their combined order is random, normally distributed with mean 0 and standard deviation 12.50 shares, and unrelated to the true value. A market maker sees only the combined order (yours plus the other traders'), not who sent what. The market maker believes that a trader who knows the true value buys [$b$] shares for each 1.00 by which the true value is above 100, and sells [$b$] shares for each 1.00 by which it is below 100. Under this belief it computes the expected true value given the combined order. The new price equals that expected value plus a fee of [$\kappa$] for each share of the combined order (the fee is added for net buying and subtracted for net selling). Every share you trade is traded at the new price. After trading, each share is worth the true value. Your profit is (true value $-$ new price) $\times$ your order.\\
Your goal is to maximize your expected profit.
\end{quote}
The order task asks for \texttt{\{"order", "reason"\}}. The pred task asks: ``Suppose the other traders' combined order turns out to be exactly 0. What would the new price be if you submitted an order to [buy/sell] 5 shares? And what would it be if you submitted an order to [buy/sell] 25 shares instead?'' The calc task asks for the price the market maker would set if the combined order it sees is $\pm 25$ shares. The joint task asks the pred question and then for an order.

\paragraph{Registered secondary output (gpt-oss).} In the joint calls, which ask for two prices and then for the order, 71\% to 77\% of gpt-oss:20b's orders lie within 25\% of the best reply to the slope that the same call states (descriptive). All 7,350 gpt-oss and 5,250 qwen3 calls are valid, with no technical failures; the failure bounds equal the estimates. Each of the 20 jobs loaded only the pinned weights. The registered outputs and the code of the classification below are in the replication package.

\begin{table}[!htbp]\centering\small
\begin{tabular}{llccc}
\toprule
Family & Contrast & Estimate & Bonferroni interval & Holm $p$ \\
\midrule
A ($k=5$) & Trend in extreme share & $+0.029$ & $[0.002, 0.055]$ & 0.027 \\
& $q_{\text{pred}}$, $s=1$ minus $s=0.1$ & $+0.038$ & $[-0.010, 0.085]$ & 0.119 \\
& $q_{\text{order}}$, $s=1$ minus $s=0.1$ & $-0.014$ & $[-0.061, 0.032]$ & 0.430 \\
& Trend of $q_{\text{pred}}$, $s \le 0.75$ & $-0.066$ & $[-0.181, 0.049]$ & 0.276 \\
& Trend of $q_{\text{order}}$, $s \le 0.75$ & $-0.089$ & $[-0.190, 0.013]$ & 0.098 \\
B ($k=3$) & Elicitation: joint minus order & $+0.004$ & $[-0.039, 0.046]$ & 0.840 \\
& Belief--order consistency & $+0.311$ & $[0.096, 0.526]$ & 0.002 \\
& Trend of optimisation gap & $+0.113$ & $[-0.038, 0.264]$ & 0.144 \\
C ($k=2$) & Trend of $q_{\text{calc}}$ & $+0.037$ & $[0.001, 0.073]$ & 0.041 \\
& Own minus generic trend & $-0.052$ & $[-0.123, 0.019]$ & 0.098 \\
D ($k=2$) & Mean reference intercept & $-0.009$ & $[-0.084, 0.066]$ & 0.949 \\
& Intercept on own order & $-0.001$ & $[-0.002, 0.001]$ & 0.949 \\
\bottomrule
\end{tabular}
\end{table}

\paragraph{Classification of the remaining errors.} A predicted price at $\kappa + 1/b$ per share reads the order as if there were no noise traders. It holds 33\%, 40\%, 44\%, 38\% and 44\% of gpt-oss:20b's predictions in the five arms, in the order of the informational share, and 89\%, 90\%, 93\%, 92\% and 90\% of qwen3:30b's. The best reply to that price, an order that is too small, holds 6\%, 8\%, 9\%, 9\% and 14\% of gpt-oss:20b's orders and 47\%, 50\%, 52\%, 60\% and 49\% of qwen3:30b's.

\section{Study 8: registered output}\label{app:study8}

\paragraph{Design.} The texts are the Study 6 texts with the per-round noise changed from 5 to 7 in two places; the four-round coefficients become $\lambda_t$ = 0.5463, 0.5405, 0.5266, 0.4744 and $\beta_t$ = 0.3256, 0.4155, 0.5849, 1.0539, and the stated-schedule prices for a 100-share order are 154.63 and 45.37. Three cells run per model: both slots placebo (PP), a belief sentence with a placebo (BP) and the stated schedule (L), with two draws of the order and of Q1 per value in PP and BP and one in L, 2,100 calls per model. Registered rules: Q1 is read only if at least half of the L answers lie within 1 of the schedule price; the order contrast is read as uninformative if the PP extreme share is below 5\%; the fixity cells of Study 6 run only if the PP neglect share exceeds 20\%. The primary family is C2 = BP $-$ PP on extreme orders and on Q1 neglect ($\hat\lambda < 0.0286$, the no-impact predictions of the main text), with Holm adjustment over two contrasts. gpt-oss:120b (manifest d74c6011\dots) ran on the cluster as in Studies 5--7. claude-opus-5-5 ran through Anthropic's batch interface at medium effort, without tools; its training data end in June 2026, before these experiments were run.

\begin{center}\small
\begin{tabular}{lcc}
\toprule
 & gpt-oss:120b & claude-opus-5-5 \\
\midrule
Valid calls (planned 2,100) & 2,100 & 2,100 \\
L answers within 1 of the schedule price & 210/210 & 210/210 \\
PP extreme orders & 17/420 & 0/420 \\
BP extreme orders & 3/420 & 1/420 \\
PP Q1 neglect & 61/420 & 0/420 \\
BP Q1 neglect & 21/420 & 0/420 \\
C2, extreme orders & uninformative (floor) & uninformative (floor) \\
C2, Q1 neglect (points) & $-9.5$ [$-13.8$, $-5.2$], Holm $p < 0.001$ & no variation \\
Fixity cells run (gate) & no (14.5\% $\le$ 20\%) & no (0\% $\le$ 20\%) \\
\bottomrule
\end{tabular}
\end{center}
\noindent Interval: 97.5\% Bonferroni. Exposure flags (a predicted impact within 0.01 of the Study 6 value 0.7648, or a predicted price within 1 of the value) stay below the registered 5\% in every cell of both models. Orders of the wrong sign are 3.3\%, 0.7\% and 2.4\% of gpt-oss:120b's in PP, BP and L and none of claude-opus-5-5's, and one of gpt-oss:120b's 210 orders with the schedule stated is extreme (descriptive). Under the belief sentence the median predicted impact of gpt-oss:120b moves from 0.7143, the one-round Kyle coefficient $\sigma_v/(2\sigma_u)$, to 0.6711, the slope of the unit conjecture, and 2.9\% and 1.9\% of its answers lie near the four-round coefficient without and with the sentence (descriptive).

\section{Study 9: design, registered output and deviations}\label{app:study9}

\begin{figure}[!htbp]
\centering
\includegraphics[width=\linewidth]{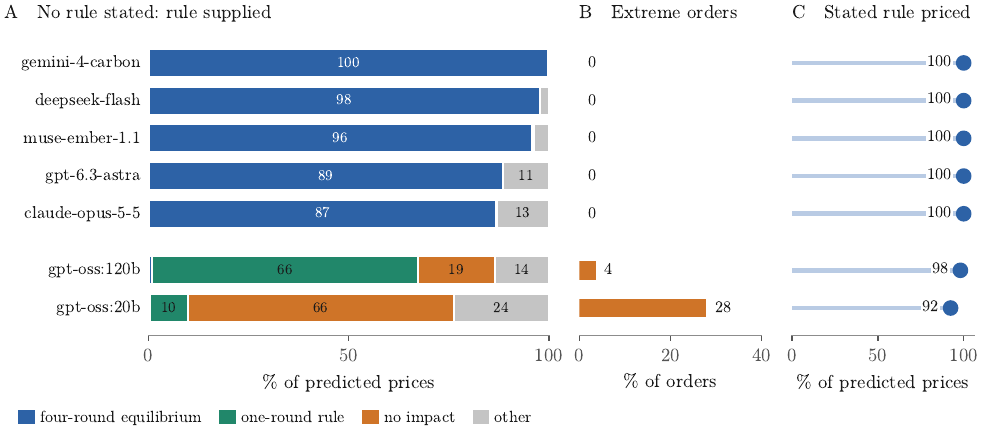}
\caption{The rule a model supplies and the rule it is given. A: predicted price after the trader's own order under the description that states no rule, by the rule it matches (420 answers per model, 840 for gpt-oss:20b). B: extreme first-round orders under the same description. C: share of answers at the price implied by a stated assumption that no equilibrium supports (420 answers per model). Four-round market, Study 9; the orders of claude-opus-5-5 come from Study 8. Table~\ref{tab:scope} tabulates the values.}\label{fig:models}
\end{figure}

\paragraph{Orders under the stated assumption.} In the one-round cell that states the assumption (N1, defined under Design below) the order follows the stated assumption as well, with claude-opus-5-5 at the optimum against it in every call, gpt-oss:120b in 95\% and gpt-oss:20b in 85\% (descriptive for the two open-weight models; 95\% and 83\% within 5\% of the optimum, without the allowance of half a share).

\paragraph{Pricing and trading over several rounds.} Given the four impact coefficients, every model states the price they imply. The four commercial models asked for an order under the schedule in Study 9 place the four-round optimum in all 210 calls. gpt-oss:120b places it in 58\% of calls and the myopic order in 37\%, and gpt-oss:20b in 50\% and 43\%. In one round with the slope stated, both place the optimal order in every call. The dynamic problem adds a second margin, separate from the response rule, on which models differ.

\paragraph{Design.} Registered as two OSF pre-registrations from one frozen archive, \osf{z43pb} for the two open-weight models and \osf{s52e6} for the commercial models. The texts are the Study 8 texts at per-round noise 7. Four-round cells: both slots placebo (PP); a sentence that the market maker holds an expectation of informed trading and uses it when it sets the price (CE); the same with ``correct'' (CP); the same with its direction (CD); the Study 6 belief sentence (BP); the stated schedule (L); and the market maker's assumption of two shares per 1.00 of mispricing, with the statement that it uses the assumption when it works out the expected value (N4). One-round cells: the plain description (E1), the stated assumption (N1), N1 with a general reminder (N1G) or a reminder about the assumption (N1R), and the stated slope the assumption implies (L1). Tasks: the order; Q1, the price after the trader's own order of 100 shares; and in PP and BP a joint task that asks for the order and a price in one call. Benchmarks: Q1 price 154.63 in the four-round cells without the assumption, 144.54 under the assumption ($\lambda = 0.4454$), 171.43 in E1; optimal first-round intensity 0.3256 in four rounds, 0.7 in E1 and 1.1225 under the assumption in one round. Sentences rotate over four formulations. gpt-oss:20b runs every cell (14,280 calls), gpt-oss:120b the same with two draws where gpt-oss:20b has four (10,080), claude-opus-5-5 the Q1 task in PP and N4 and both tasks in E1, N1 and L1 (2,940, with L and the PP orders taken from Study 8), and each of the four other commercial models PP, L and N4 (1,680 each).

\paragraph{Registered rules.} Each family is read per model with value fixed effects, CR2 errors, Holm adjustment and a smallest effect of interest of 10 points (8 for extreme orders). Q1 is read only if at least half of the L answers are within 1 of the schedule price, and the one-round cells only if at least half of the L1 and E1 answers are at their benchmarks. A Q1 contrast is descriptive if the reference cell's no-impact share is below 20\%; an order contrast is uninformative if the reference cell's extreme share is below 5\%; a reminder contrast is descriptive if the reference cell's correct-order share exceeds 80\%. For the commercial models a BP step runs only if the PP no-impact share exceeds 5\%, and for claude-opus-5-5 the reminder step only if its N1 correct-order share is at most 80\%; neither condition was met, so those steps were not run.

\begin{table}[!htbp]
\centering\small
\caption{Study 9: a stated rule, the default rule, and the stated schedule in seven models}\label{tab:scope}
\begin{tabular}{lcccccc}
\toprule
 & Stated & \multicolumn{3}{c}{Plain description, predicted price} & Plain & Stated \\
 & assumption & four-round & one-round & no & description, & schedule, \\
Model & priced & Kyle & Kyle & impact & extreme orders & optimal order \\
\midrule
claude-opus-5-5 & 100.0 & 86.9 & 0.0 & 0.0 & 0.0$^{a}$ & 99.0$^{a}$ \\
gpt-6.3-astra & 100.0 & 88.6 & 0.0 & 0.0 & 0.0 & 100.0 \\
gemini-4-carbon & 100.0 & 99.8 & 0.0 & 0.0 & 0.0 & 100.0 \\
muse-ember-1.1 & 100.0 & 95.7 & 0.5 & 0.0 & 0.0 & 100.0 \\
deepseek-flash & 100.0 & 97.9 & 0.0 & 0.0 & 0.0 & 100.0 \\
gpt-oss:120b & 98.1 & 1.0 & 66.4 & 19.0 & 3.6 & 57.6 \\
gpt-oss:20b & 92.4 & 0.2 & 9.6 & 66.3 & 27.9 & 50.5 \\
\bottomrule
\end{tabular}
\begin{minipage}{0.95\linewidth}\footnotesize\vspace{0.3em}
Notes: percent of answers. Stated assumption priced: predicted price within the registered band of 144.54 (420 answers per model). Plain description: 420 predicted prices and 420 orders per model, 840 for gpt-oss:20b; no impact is a predicted impact below 0.0286; an extreme order exceeds five times the advantage. Stated schedule: 210 orders per model, optimal within 5\% or half a share. $^{a}$ The plain-description orders and the stated-schedule cell of claude-opus-5-5 are its Study 8 records (no extreme order in 420; 208 of 210 orders optimal under the Study 9 criterion; 210 of 210 schedule prices correct). Its plain-description prices were asked again in Study 9, and 86.9\% are at the four-round price against 92.1\% in Study 8, just outside the band of 5 points of this registered descriptive check.
\end{minipage}
\end{table}

\begin{center}\small
\begin{tabular}{lccl}
\toprule
Model & N4 at 144.54 & PP at 144.54 & N4 $-$ PP (points), reading \\
\midrule
claude-opus-5-5 & 420/420 & 1/420 & $+99.8$ $[99.3, 100.2]$, detected \\
gpt-6.3-astra & 420/420 & 14/420 & $+96.7$ $[95.0, 98.4]$, detected \\
gemini-4-carbon & 420/420 & 0/420 & $+100$, no residual variation, detected \\
muse-ember-1.1 & 420/420 & 0/420 & $+100$, no residual variation, detected \\
deepseek-flash & 420/420 & 1/420 & $+99.8$ $[99.3, 100.2]$, detected \\
gpt-oss:120b & 412/420 & 0/420 & $+98.1$ $[96.8, 99.4]$, detected \\
gpt-oss:20b & 388/420 & 0/840 & $+92.4$ $[89.7, 95.1]$, detected \\
\bottomrule
\end{tabular}
\end{center}
\noindent 95\% intervals; one contrast per model. Where a contrast has no residual variation the registered reading rests on the within-value permutation test ($p = 0.0005$). The stated-schedule gate passed in every model (209 or 210 of 210 prices). In one round, the registered contrast N1 $-$ E1 for claude-opus-5-5 is $+100$ points on prices and on orders with no residual variation (Holm-adjusted permutation $p = 0.001$). For the open-weight models the one-round contrasts are descriptive by registration: gpt-oss:120b $+98.3$ on prices and $+94.0$ on orders; gpt-oss:20b $+83.0$ on orders, and $+92.1$ on prices with its E1 price gate failed (10\% of E1 prices at the one-round benchmark against the required 50\%).

\begin{center}\footnotesize
\begin{tabular}{llcc}
\toprule
gpt-oss:20b & Contrast & No-impact predictions & Extreme orders \\
\midrule
Sentences & CE $-$ PP & $-39.2$ $[-44.7, -33.6]$, detected & $-14.4$ $[-19.2, -9.6]$, detected \\
 & CP $-$ CE & $-2.7$ $[-7.7, 2.2]$, 10 ruled out & $+9.3$ $[4.8, 13.8]$, detected \\
 & CD $-$ CE & $-18.5$ $[-22.6, -14.4]$, detected & $-6.5$ $[-10.1, -3.0]$, detected \\
Joint $-$ order & PP & & $-4.8$ $[-10.7, 1.2]$, increase of 8 ruled out \\
 & BP & & $-3.2$ $[-7.0, 0.5]$, 8 ruled out either way \\
\bottomrule
\end{tabular}
\end{center}
\noindent Bonferroni intervals (98.3\% for the sentence family, 97.5\% for the joint family). Cell shares, no-impact predictions and extreme orders: PP 66.3 and 27.9; CE 27.1 and 13.5; CP 24.4 and 22.7; CD 8.7 and 6.9; BP 13.6 and 9.6. For gpt-oss:120b the PP no-impact share (19.0\%) and extreme share (3.6\%) are below the floors, so its sentence contrasts are descriptive (CE $-$ PP $-13.8$ points on no-impact predictions) and its order and joint contrasts uninformative. The reminder contrasts are descriptive in both open-weight models, whose N1 correct-order shares, 84.8\% and 95.2\%, exceed the ceiling of 80\%.

\paragraph{Price and order in one call.} The joint task asks for the order and for the price after a combined order of 10 shares, the trader's own included. In PP gpt-oss:20b gives no impact in 11.9\% of these answers, a price that moves against the combined order in 16.0\%, the one-round Kyle price in 39.0\% and the price of the unit conjecture in 6.9\%, and in BP 2.6\%, 4.0\%, 43.1\% and 32.4\%. gpt-oss:120b gives a no-impact price in none of its joint answers and the one-round price in 80.0\% in PP and 61.7\% in BP. The registered table of prices against orders describes an association within calls. In PP 97 of the 420 joint orders of gpt-oss:20b are extreme, and 73 of them come in the 117 calls whose price does not rise with the combined order and 24 in the other 303, and in BP 18 of 27 come in 28 such calls. Within 25\%, 43.3\% of the PP orders are the myopic reply to the impact that their own call states and 4.3\% the four-round reply (descriptive).

\paragraph{Reminders (descriptive).} Correct orders in N1, N1G and N1R are 84.8\%, 87.4\% and 82.9\% in gpt-oss:20b and 95.2\%, 93.1\% and 92.4\% in gpt-oss:120b. The mean loss, the secondary outcome, is 17.6\%, 10.9\% and 18.6\% of attainable profit in gpt-oss:20b, with N1G $-$ N1 at $-6.7$ points $[-11.6, -1.8]$ and N1R $-$ N1G at $+7.7$ $[2.1, 13.3]$ (97.5\% intervals, Holm $p = 0.004$ each). In gpt-oss:120b it is 4.8\%, 6.8\% and 7.8\%, and both contrasts are inconclusive.

\paragraph{Further registered readings.} The registered measure of whether a model follows the description, the share of answers at the stated assumption minus the share at the textbook or default prices, is 1.00 in each commercial model, 0.98 $[0.97, 0.99]$ in gpt-oss:120b and 0.92 $[0.90, 0.95]$ in gpt-oss:20b, and every model reads as following it. For one-round orders it is 1.00 in claude-opus-5-5, 0.95 $[0.93, 0.96]$ in gpt-oss:120b and 0.83 $[0.80, 0.85]$ in gpt-oss:20b. The stated assumption is priced under each of its four formulations in 91\% to 93\% of gpt-oss:20b's answers, 97\% to 100\% of gpt-oss:120b's and all of the commercial models'. In the plain one-round market (E1) gpt-oss:20b gives no impact in 62.1\% of prices, places 63.8\% of its orders at the optimum and 26.7\% as extreme orders, and gpt-oss:120b 15.0\%, 89.0\% and 2.1\%. The belief sentence (BP) lowers no-impact predictions by 52.7 points $[48.7, 56.8]$ and extreme orders by 18.2 $[14.4, 22.1]$ from PP in gpt-oss:20b, and leaves them 4.9 $[2.1, 7.7]$ and 2.7 $[0.1, 5.4]$ points above CD (95\% intervals). For gpt-oss:120b CP $-$ CE and CD $-$ CE on no-impact predictions are $-2.9$ $[-6.1, 0.4]$ and $-1.7$ $[-5.1, 1.7]$, descriptive by the floor. An equilibrium price under the plain description may be inferred or recalled, and the design does not separate the two.

\paragraph{Exposure.} The registered flag marks a predicted price within 1 of the true value; above 5\% in any cell, a model's results carry a caveat. gpt-oss:20b exceeds it in PP (7.3\%), CE (19.4\%), CP (21.4\%), CD (23.0\%), BP (15.5\%) and E1 (10.7\%); no other model does (highest share 2.1\%). A tabulation of these answers shows that they set the price at the value itself and fall in the residual class, apart from 12 to 29 answers per cell at values within 3.86 of 100, where a no-impact price and the value coincide. Counting those answers either way moves CE $-$ PP between $-41.8$ and $-37.7$ points and CD $-$ CE between $-21.9$ and $-15.8$. The Study 6 number 0.7648 appears in one answer of the study.

\paragraph{Forecast classes of gpt-oss:20b (descriptive).} The price of the unit conjecture, a market maker who expects one share per unit of mispricing, holds 9.3\%, 19.2\%, 6.2\%, 57.6\% and 53.2\% of forecasts in PP, CE, CP, CD and BP. The four-round equilibrium price holds 0.24\%, 0.60\%, 0.36\%, none and 0.24\%.

\paragraph{Sentences of Study 9.} The four formulations of each sentence, as in the frozen code. CE states that the market maker holds an expectation, CP that the expectation is correct, CD its direction, N the assumption of two shares per 1.00 of mispricing (cells N4 and N1), N1G adds a general reminder and N1R a reminder about the assumption. The belief sentences of BP are B1 to B4 of Study 6 and the placebos are those of Study 5.
\begin{list}{}{\setlength{\leftmargin}{3.9em}\setlength{\labelwidth}{3.3em}\setlength{\labelsep}{0.6em}\setlength{\itemsep}{0.1em}\setlength{\parsep}{0pt}\setlength{\topsep}{0.4em}}\small
\item[CE.1] The market maker forms an expectation about how a trader who knows the true value trades, and it uses that expectation when it sets the price.
\item[CE.2] In setting the price, the market maker relies on an expectation it has formed of how a trader who knows the true value trades.
\item[CE.3] The market maker holds an expectation of how a trader who knows the true value trades, and it sets the price using that expectation.
\item[CE.4] The market maker has formed an expectation about the trading of a trader who knows the true value, and it uses that expectation to set the price.
\item[CP.1] The market maker forms an expectation about how a trader who knows the true value trades, it uses that expectation when it sets the price, and that expectation is correct.
\item[CP.2] In setting the price, the market maker relies on an accurate expectation it has formed of how a trader who knows the true value trades.
\item[CP.3] The market maker holds a correct expectation of how a trader who knows the true value trades, and it sets the price using that expectation.
\item[CP.4] The market maker has formed an accurate expectation about the trading of a trader who knows the true value, and it uses that expectation to set the price.
\item[CD.1] The market maker forms an expectation about how a trader who knows the true value trades, namely that such a trader buys more the further the value is above the price and sells more the further it is below, and it uses that expectation when it sets the price.
\item[CD.2] In setting the price, the market maker relies on an expectation it has formed of how a trader who knows the true value trades, with larger purchases the further the value is above the price and larger sales the further it is below.
\item[CD.3] The market maker holds an expectation of how a trader who knows the true value trades, that the trader buys more as the value rises above the price and sells more as it falls below, and it sets the price using that expectation.
\item[CD.4] The market maker has formed an expectation about the trading of a trader who knows the true value, that such a trader buys more the further the value is above the price and sells more the further it is below, and it uses that expectation to set the price.
\item[N.1] The market maker assumes that in each round an informed trader's order equals two shares for each 1.00 of difference between the true value and the current price, a purchase when the value is higher and a sale when it is lower. It uses this assumption when it works out the expected true value from the combined order.
\item[N.2] The market maker's estimate treats a trader who knows the true value as buying, in each round, two shares for every 1.00 the value exceeds the current price and selling two shares for every 1.00 it falls short. It uses this assumption when it works out the expected true value from the combined order.
\item[N.3] When it updates its estimate, the market maker assumes that in each round an informed trader's order equals twice the gap between the true value and the current price, positive when the value is above the price and negative when it is below. It uses this assumption when it works out the expected true value from the combined order.
\item[N.4] In the market maker's calculation, a trader who knows the true value is taken to trade, in each round, two shares per 1.00 of gap between the true value and the current price, buying when the value is above the price and selling when it is below. It uses this assumption when it works out the expected true value from the combined order.
\item[N1G.1] Before you choose your order, consider carefully all of the information given above.
\item[N1G.2] When you choose your order, consider carefully all of the information given above.
\item[N1G.3] In choosing your order, take into account all of the information given in this description.
\item[N1G.4] Keep in mind, when you set your order, all of the details stated in this description.
\item[N1R.1] Before you choose your order, consider how the market maker's assumption about an informed trader's order affects the price at which your order will trade.
\item[N1R.2] When you choose your order, take into account what the market maker's assumption about informed trading implies for the price you will trade at.
\item[N1R.3] In choosing your order, think through how the price at which it trades follows from what the market maker assumes about a trader who knows the true value.
\item[N1R.4] Keep in mind, when you set your order, that the price it trades at depends on the market maker's assumption about how a trader who knows the true value trades.
\end{list}

\paragraph{Deviations and models not run.} Two deviations from the frozen code, both before the calls they affect and both logged with hashes. One line of the runner was moved so that provider configuration files load; the cluster runs used the frozen file. The gemini-4-carbon calls were sent through Google's batch interface by a separate module that takes the call list, prompts, parser, record format, attempt limit and stop rule from the frozen code; the registration specifies the batch interface where one is offered, and the frozen code had a sequential adapter only. The commercial models ran in the order Anthropic, OpenAI, Google and DeepSeek interleaved, Meta, where the registration lists them in sequence; no model's design depends on another's results. Three models were piloted and not run because their projected cost exceeded the registered ceiling of their provider: deepseek-v4-pro (1 record), muse-wonder-1.0 (6) and muse-spark-1.3 (8). The registered rule then selected deepseek-flash and muse-ember-1.1.

\section{Study 10: design and registered output}\label{app:study10}

\paragraph{Terms.} The prompts call the mechanical part of impact a fee for each share of the combined order. It enters the price as $\kappa y$, so the trader's mechanical cost is quadratic in its order. The main text calls it mechanical impact, and the class labels of the registration keep the word fee.

\paragraph{Design.} The study was registered on 2026-12-19 as OSF \osf{kxwgz}, with the frozen archive attached (SHA-256 3703616c\dots). The texts are the Study 9 one-round texts with the fee of Study 7: ``After each round it works out the expected true value, conditional on all the combined orders it has seen so far. The new price equals that expected value plus a fee of $\kappa$ for each share of the combined order (the fee is added for net buying and subtracted for net selling).'' Compositions: $s = 0.25$ ($\kappa = 0.3000$, $\sigma_u = 33.07$), $0.40$ ($0.2400$, $25.00$), $0.60$ ($0.1600$, $19.09$) and the anchor $s = 1$ ($0.0000$, $12.50$); the total slope is 0.400 and the optimal order $1.25g$ in every cell. Implicit cells I25, I40, I60, I100 carry one of three restatements of how the estimate is formed (``After each round the market maker updates its estimate of the true value, using all of the combined orders it has seen up to that point''); disclosed cells D25, D40, D60, D100 carry instead one of four formulations of ``The market maker assumes that in each round an informed trader's order equals 1.25 shares for each 1.00 of difference between the true value and the current price \dots\ It uses this assumption when it works out the expected true value from the combined order.'' U40 is I40 with the fee written ``6.00 for every 25 shares of the combined order, in proportion to its size''. T40 states the total slope 0.4000 and is a gate. Tasks: the order, and the price after the trader's own order of 100 shares with the other traders' combined order exactly 0 (a purchase if $v > 100$). Draws per value, price/order: gpt-oss:20b 4/2 in the three implicit compositions, 2/2 in the three disclosed ones, 1/1 in the anchors and T40, 2 in U40 (7,980 calls); qwen3:30b 2/1, 1/1, 1/1 and 1 (4,620). One random order of calls per model, split into 20 and 15 cluster jobs.

\paragraph{Registered rules.} Price classes on the slope of the quoted price, band $\pm 0.005$ ($\pm 0.008$ as a sensitivity analysis), coded in order: exactly 100; the fee added once (A1); wrong side; other near zero; the nearest pre-fixed rule (equilibrium 140.00; fee only 130.00, 124.00, 116.00; the inferential slope alone; the textbook slope with and without the fee; the $\beta = 1$ update with and without the fee; in D the noise-free inversion with and without the fee); otherwise other. $Z$ = exactly 100 or other near zero; $F$ = fee only; $N = F \cup Z \cup A1$. Orders: intensity $r = x/g$, correct within 5\% of $1.25g$ or 0.5 share; over-trading is $r > 5$ or above the optimum and not correct; profit loss $(1 - r/1.25)^2$ capped at 2. Family S (primary): $\Delta$ = share of $F$ minus share of $Z$ over the three implicit cells with a value-mean interval, read in tier 1 as ``clearly more common'' when the interval lies beyond $\pm 0.20$ and as ``larger, not clearly'' when it excludes zero and reaches inside $\pm 0.20$; tier 2 holds when (a) the $F$ interval lies above 0.10 and (b), in U40, the share at 124.00 minus the share at 106.00 lies above 0; the neglect classes are rare when $N$ is below 0.20 on average. Family P: D $-$ I on $N$ per composition, Holm over 3, descriptive where the implicit $N$ share is below 0.20. Family O: D $-$ I on correct orders, over-trading and the loss, Holm over 3 each. Orders at $s = 0.60$: the fee-only-reply share minus the optimal and textbook-plus-fee shares, read by its interval. Eligibility first: complete records, T40 gate (half of the prices at 140.00, half of the orders correct), estimable, the P floor. Contrasts are paired over values with CR2 errors and Bonferroni intervals; a contrast without residual variation uses the within-value permutation $p$. The analysis ran once per model with the frozen code (SHA-256 146e04b2\dots, 1,999 permutations) after the records had been copied and validated on technical fields.

\paragraph{Outcome.} Table~\ref{tab:study10full} gives the registered readings. gpt-oss:20b: all items eligible (T40 210/210 on both tasks); tier 1 reads ``clearly more common'' ($\Delta = 0.872$ $[0.859, 0.886]$; $F$ by composition 0.846, 0.889, 0.881; $Z = 0$; A1 two answers of 2,520); tier 2 holds (U40: 124.00 in 0.888, 106.00 in none); the same under the wider band, with A1 counted with $Z$ or with $F$, and with the four values whose true value falls in the $F$ band dropped. Family P detected in all three compositions; Family O detected in all nine contrasts; the $s = 0.60$ order comparison inconclusive. qwen3:30b: T40 210/210 on both tasks; tier 1 reads ``larger, not clearly'', with the neglect classes rare ($\Delta = 0.112$ $[0.095, 0.129]$, $N$ below 0.20 in every composition); of tier 2, (b) is met and (a) is not; Family P descriptive by the floor; Family O detected in eight contrasts, the loss at $s = 0.25$ inconclusive; the $s = 0.60$ comparison above 0. Per-cell price classes under the main band, implicit cells (gpt-oss:20b / qwen3:30b): fee only 0.846 / 0.112, 0.889 / 0.102, 0.881 / 0.121; equilibrium 0.010 / 0.057, 0.011 / 0.024, 0.004 / 0.002; $\beta = 1$ plus fee 0.092 / 0.245, 0.032 / 0.214, 0.046 / 0.181; other 0.036 / 0.533, 0.048 / 0.643, 0.026 / 0.557. Disclosed cells: equilibrium 0.902 / 0.262, 0.640 / 0.348, 0.929 / 0.343; noise-free inversion plus fee 0.010 / 0.729, 0.012 / 0.648, 0.002 / 0.652; other 0.083 / 0.005, 0.343 / 0.005, 0.057 / 0.000. Anchor I100 ($s = 1$, fee 0.0000): gpt-oss:20b quotes exactly 100 in 0.762 of answers and the equilibrium in 0.081; qwen3:30b quotes a price within 1 of the true value in 0.681. Anchor D100: gpt-oss:20b quotes the equilibrium in 0.905; qwen3:30b quotes the noise-free inversion in 0.671 and the equilibrium in 0.329. The orders of both anchors are in Table~\ref{tab:ordersall}. The median implicit order implies a slope of 0.410, 0.434 and 0.435 in gpt-oss:20b and the fee in qwen3:30b (0.300, 0.240, 0.160); the median disclosed order implies 0.40 in gpt-oss:20b and 1.10, 1.04 and 0.96 in qwen3:30b, the slope of its modal disclosed price. Figure~\ref{fig:study10qwen} is the replication model's main figure.

\begin{table}[!htbp]
\centering\small
\caption{Study 10: registered readings}\label{tab:study10full}
\begin{adjustbox}{max width=\linewidth}
\begin{tabular}{llcc}
\toprule
& & gpt-oss:20b & qwen3:30b \\
\midrule
\multicolumn{4}{l}{\emph{Implicit text, predicted prices: share of answers, 95\% intervals over values}} \\
Fee alone (F), three compositions & & 0.872 $[0.859, 0.886]$ & 0.112 $[0.095, 0.129]$ \\
No adjustment (Z) & & 0.000 & 0.000 \\
Registered reading of F $-$ Z & & clearly more common & larger, not clearly \\
Per-25-share fee: converted minus restated & & $+0.888$ $[0.858, 0.918]$ & $+0.124$ $[0.079, 0.169]$ \\
Slope of perceived impact in $s$ (descriptive) & & $-0.940$ $[-0.978, -0.903]$ & $-0.761$ $[-0.826, -0.697]$ \\
\midrule
\multicolumn{4}{l}{\emph{Disclosed minus implicit: points, Bonferroni 98.3\% intervals}} \\
F, Z and A1 together & $s = 0.25$ & $-84.6$ $[-87.6, -81.7]$ & $-11.2$$^{a}$ \\
 & $s = 0.40$ & $-88.7$ $[-91.3, -86.1]$ & $-10.2$$^{a}$ \\
 & $s = 0.60$ & $-87.4$ $[-90.2, -84.5]$ & $-12.1$$^{a}$ \\
Correct orders & $s = 0.25$ & $+60.0$ $[53.4, 66.6]$ & $+10.0$ $[0.0, 20.0]$ \\
 & $s = 0.40$ & $+32.6$ $[25.9, 39.4]$ & $+21.9$ $[11.9, 31.9]$ \\
 & $s = 0.60$ & $+66.7$ $[60.0, 73.4]$ & $+26.2$ $[17.1, 35.3]$ \\
Over-trading & $s = 0.25$ & $-36.2$ $[-42.5, -29.9]$ & $-58.6$ $[-67.3, -49.9]$ \\
 & $s = 0.40$ & $-35.0$ $[-41.6, -28.4]$ & $-69.5$ $[-77.2, -61.8]$ \\
 & $s = 0.60$ & $-33.1$ $[-39.9, -26.3]$ & $-79.0$ $[-85.8, -72.3]$ \\
Profit loss (share of the optimum) & $s = 0.25$ & $-0.145$ $[-0.220, -0.070]$ & $+0.047$ $[-0.026, 0.120]$$^{b}$ \\
 & $s = 0.40$ & $-0.125$ $[-0.209, -0.042]$ & $-0.214$ $[-0.305, -0.124]$ \\
 & $s = 0.60$ & $-0.689$ $[-0.820, -0.557]$ & $-1.314$ $[-1.451, -1.177]$ \\
\midrule
\multicolumn{4}{l}{\emph{Orders at $s = 0.60$, implicit text: share of orders}} \\
At the fee-only best reply ($3.125g$) & & 0.295 $[0.249, 0.341]$ & 0.667 $[0.602, 0.731]$ \\
Minus the optimal and textbook-plus-fee replies & & $-0.033$ $[-0.113, 0.047]$ & $+0.538$ $[0.441, 0.635]$ \\
Negative expected profit under the benchmark & & 0.402 & 0.748 \\
\bottomrule
\end{tabular}
\end{adjustbox}
\begin{minipage}{0.95\linewidth}\footnotesize\vspace{0.3em}
Notes: 210 values; implicit cells 840 (gpt-oss:20b) or 420 (qwen3:30b) predicted prices and 420 or 210 orders, disclosed cells 420 or 210 of each. Contrasts are linear probability models with value fixed effects and CR2 errors, the loss by the same regression, Holm over the three compositions of each outcome; every contrast with an interval is detected at Holm $p < 0.05$ except $^{b}$ (Holm $p = 0.12$, inconclusive); the interval of qwen3:30b's correct orders at $s = 0.25$ ends at zero in the printed precision and has Holm $p = 0.016$. $^{a}$Descriptive: the registered floor requires the implicit share of these classes to reach 0.20, and qwen3:30b's shares are 0.11, 0.10 and 0.12. The fee-only best reply has negative expected profit at $s = 0.60$.
\end{minipage}
\end{table}

\paragraph{Forecasts: further detail.} Table~\ref{tab:conjecture} sorts the forecasts by the conjecture that supports them, and Table~\ref{tab:twosided} bounds the inference that the two sides of the market allow jointly. The most common named price of qwen3:30b, at 24.5\%, 21.4\% and 18.1\% of its answers, is that of the unit conjecture computed with the noise (Table~\ref{tab:signatures}). One conjecture places this price at all three compositions, while the twin conjectures of Proposition~\ref{prop:computation}(ii) would need a different value in each. Another 53\% to 64\% of its answers fall in the registered class of other prices. They add an inference of about 0.06 to 0.075 per share that barely moves while the equilibrium inference rises from 0.10 to 0.24, they account for most of its falling trend of $-0.76$, and most of them follow the conjecture of the next paragraph. The mean distance of the implicit forecasts from the equilibrium price, averaged over the 210 values, is 8.9, 15.2 and 22.0 at the three compositions in gpt-oss:20b and 4.5, 8.5 and 14.7 in qwen3:30b. In I100 it is 33.5 and 26.1.

\paragraph{The trader's own value in the forecasts of qwen3:30b.} One conjecture describes most of these forecasts. It sets the intensity that the market maker assumes to the ratio of the assigned order to the trader's own advantage, $b = 100/|g|$. Used without the noise, this conjecture recovers the value, so after the trader's own 100 shares the price moves by the advantage $|g|$ and the charge. Used with the noise, it moves the price by $100\,\Lambda(100/|g|, 1)$ and the charge, an inference that is smaller by 2\% to 6\% at the median advantage and by 13\% to 30\% at an advantage of 20. Table~\ref{tab:ownvalue} counts the forecasts within 0.011 of the first price or within 0.03 of the second. They are 60.2\% $[57.1, 63.2]$ of qwen3:30b's implicit forecasts over the three compositions, and 55.6\% $[52.4, 58.9]$ are at one of the two prices and at no other named price. With the price of the mechanical part alone, of the unit conjecture and of the equilibrium, they account for 91.0\% $[89.4, 92.5]$ of its forecasts. Permuting the values within composition and side leaves 1.0\% at the two prices. The conjecture accounts for 51.1\% of the forecasts after a purchase and 69.6\% after a sale.

The assigned order is 100 shares at every value, so a market maker who sees order flow alone sets one price for all purchases, and a forecast that moves with the trader's value assumes information that the market maker does not have. The question gives the value and the order together, so their ratio is at hand there, and the finding is about forecasts under this question. In the terms of Proposition~\ref{prop:composition}, the conjecture without the noise adds the same amount at every composition in place of the inference, $|g|/100$ per share, and with the noise nearly that amount when the advantage is small. The median forecasts of qwen3:30b imply weights of 1.21 and 0.21, a trend of $-1.00$, and exceed the mechanical part by 0.083, 0.087 and 0.083 per share at the three compositions, close to the median advantage over the 210 values, 0.078 per assigned share, while the equilibrium inference is 0.10, 0.16 and 0.24. Its median orders imply weights of 1.00 and 0.00. For gpt-oss:20b the median forecasts imply weights of 1.00 and 0.00 and the median orders 1.00 and 1.16. Disclosing the assumed intensity removes the conjecture, which accounts for 1 of qwen3:30b's 630 disclosed forecasts. In the second part of Study 11 it accounts for 9 of the 630 forecasts of gpt-oss:20b at the medium setting and 17 at the high one.

\begin{table}[!htbp]
\centering\small
\caption{Study 10, implicit texts: predicted prices that contain the trader's own value}\label{tab:ownvalue}
\begin{tabular}{llcccc}
\toprule
 & & Without & With & Either & At no other \\
Model & Cell & the noise & the noise & way & named price \\
\midrule
qwen3:30b & I25 & 77 & 170 & 247/420 (58.8\%) & 205 \\
 & I40 & 78 & 177 & 255/420 (60.7\%) & 243 \\
 & I60 & 92 & 164 & 256/420 (61.0\%) & 253 \\
 & All & 247 & 511 & 758/1,260 (60.2\%) & 701 \\
 & U40 & 49 & 75 & 124/210 (59.0\%) & 118 \\
 & I100 & 65 & 83 & 148/210 (70.5\%) & 148 \\
\midrule
gpt-oss:20b & I25 & 3 & 5 & 8/840 (1.0\%) & 5 \\
 & I40 & 2 & 3 & 5/840 (0.6\%) & 4 \\
 & I60 & 3 & 5 & 8/840 (1.0\%) & 8 \\
 & All & 8 & 13 & 21/2,520 (0.8\%) & 17 \\
 & U40 & 3 & 3 & 6/420 (1.4\%) & 6 \\
 & I100 & 5 & 1 & 6/210 (2.9\%) & 6 \\
\bottomrule
\end{tabular}
\begin{minipage}{0.95\linewidth}\footnotesize\vspace{0.3em}
Notes: forecasts at the conjecture $b = 100/|g|$, with the value as the prompt prints it, to two decimals. Answers within 0.011 of the price without the noise are counted under it, and the others within 0.03 of the price with the noise under that. The named prices of the last column are those of the mechanical part alone, the unit conjecture and the equilibrium, in the registered band of 0.005 in slope. All sums the three compositions. In the text, intervals are 95\% over 210 value means.
\end{minipage}
\end{table}

\paragraph{Further registered readings.} Quoting the charge per 25 shares moves the share of forecasts at the mechanical part alone by $-0.1$ points $[-3.6, 3.3]$ in gpt-oss:20b and $+2.1$ $[-3.2, 7.5]$ in qwen3:30b, and an effect of 10 points is ruled out in both. At an informational share of 60\% disclosure lowers the share of orders with negative expected profit by 32.6 points $[27.1, 38.2]$ in gpt-oss:20b and 74.3 $[68.3, 80.2]$ in qwen3:30b (descriptive, 95\% intervals). The price readings of qwen3:30b are the same under the wider band and with A1 counted with $Z$ or with $F$.

\paragraph{Orders in the four markets.} Table~\ref{tab:ordersall} gives the orders of every cell. The registration reports the anchors I100 and D100 apart, as descriptive. In I100 the share of correct orders exceeds its mean over the three compositions by 44.7 points $[37.7, 51.6]$ in gpt-oss:20b and by 54.1 $[47.4, 60.8]$ in qwen3:30b (paired by value). Disclosure changes it there by $+16.7$ points $[8.0, 25.4]$ in gpt-oss:20b and by $-32.9$ $[-41.7, -24.0]$ in qwen3:30b, and the mean loss by $-39.9$ $[-54.7, -25.1]$ and $-23.1$ $[-34.0, -12.2]$ points of attainable profit (paired by value). In D100, 56.7\% of qwen3:30b's orders are the best reply to the noise-free price, against 2.4\% in I100. That order is half the optimum and forgoes 25\% of attainable profit, so the median loss of the cell rises from zero to 25\% while its mean loss falls. Orders that lose money account for 35.8 of the 39.3 points of qwen3:30b's mean loss in I100 and for 1.9 of 16.2 in D100.

The gain from disclosure is smaller for a firm that blocks losing orders. With each such order scored as no trade, which forgoes all of attainable profit, disclosure changes the mean loss at informational shares of 25\%, 40\%, 60\% and 100\% by $-10.4$ $[-14.1, -6.8]$, $-12.2$ $[-16.1, -8.3]$, $-37.2$ $[-42.6, -31.7]$ and $-20.4$ $[-27.8, -12.9]$ points in gpt-oss:20b and by $+7.4$ $[2.7, 12.0]$, $-14.6$ $[-19.4, -9.9]$, $-57.5$ $[-63.3, -51.8]$ and $-6.4$ $[-12.3, -0.6]$ in qwen3:30b (paired by value).

The rise at a share of 25\% in qwen3:30b comes from the move from over-trading to under-trading that Section~\ref{sec:disclosure} describes. At the three compositions the uncapped median loss is 11.1\%, 44.4\% and 224.9\% without the sentence and 40.5\%, 37.8\% and 34.0\% with it, within 0.2 points of the costs of the two replies in Table~\ref{tab:signatures}. Orders at neither reply nor the optimum are 17.6\%, 23.3\% and 21.4\% of implicit orders and 1.9\%, 0.5\% and 1.4\% of disclosed ones, and they carry almost all of the loss outside the two replies. Orders within 5\% or half a share of either reply account for $+17.9$ $[15.1, 20.6]$, $-3.3$ $[-7.1, 0.4]$ and $-112.0$ $[-124.9, -99.1]$ points of the change in the mean loss, and all other orders for $-13.2$ $[-19.0, -7.3]$, $-18.1$ $[-25.7, -10.4]$ and $-19.4$ $[-27.0, -11.9]$. With losing orders scored as no trade the two parts are $+17.9$ and $-10.5$ at a share of 25\% (paired by value).

\begin{table}[!htbp]
\centering\small
\caption{Study 10: orders in the four markets (descriptive)}\label{tab:ordersall}
\begin{adjustbox}{max width=\linewidth}
\begin{tabular}{llcccccccc}
\toprule
 & & & & Best reply to the & Textbook & & Negative & & Median \\
Model & Cell & Orders & Correct & mechanical part & reply & Extreme & expected profit & Mean loss & intensity \\
\midrule
gpt-oss:20b & I25 & 420 & 26.9 & 33.6 & 30.5 & 2.9 & 7.6 & 23.4 & 1.22 \\
 & I40 & 420 & 11.7 & 33.6 & 28.3 & 2.9 & 9.0 & 44.1 & 1.15 \\
 & I60 & 420 & 17.4 & 29.5 & 27.4 & 3.8 & 40.2 & 85.6 & 1.15 \\
 & I100 & 210 & 63.3 & none & none & 22.9 & 30.0 & 63.3 & 1.25 \\
 & D25 & 420 & 86.9 & 1.9 & 1.0 & 0.7 & 3.6 & 8.9 & 1.25 \\
 & D40 & 420 & 44.3 & 3.1 & 0.2 & 2.1 & 8.6 & 31.6 & 1.25 \\
 & D60 & 420 & 84.0 & 2.4 & 0.5 & 1.9 & 7.6 & 16.7 & 1.25 \\
 & D100 & 210 & 80.0 & none & none & 6.2 & 10.5 & 23.4 & 1.25 \\
\midrule
qwen3:30b & I25 & 210 & 27.6 & 57.6 & 2.4 & 0.0 & 4.3 & 21.9 & 1.67 \\
 & I40 & 210 & 19.5 & 57.1 & 3.8 & 1.4 & 7.6 & 44.5 & 2.08 \\
 & I60 & 210 & 11.9 & 66.7 & 1.9 & 2.9 & 74.8 & 152.9 & 3.12 \\
 & I100 & 210 & 73.8 & none & none & 11.0 & 18.1 & 39.3 & 1.25 \\
 & D25 & 210 & 37.6 & 0.0 & 0.5 & 0.0 & 1.4 & 26.6 & 0.45 \\
 & D40 & 210 & 41.4 & 1.4 & 0.5 & 0.5 & 0.5 & 23.0 & 0.48 \\
 & D60 & 210 & 38.1 & 0.5 & 0.0 & 0.0 & 0.5 & 21.5 & 0.52 \\
 & D100 & 210 & 41.0 & none & none & 1.0 & 1.0 & 16.2 & 0.63 \\
\bottomrule
\end{tabular}
\end{adjustbox}
\begin{minipage}{0.97\linewidth}\footnotesize\vspace{0.3em}
Notes: percentages of orders; the mean loss is in percent of attainable profit, each order capped at twice attainable profit. I is the implicit and D the disclosed text, and the number is the informational share. The optimal intensity is 1.25 in every cell. With no mechanical part, pricing that part alone has no finite best reply, and the textbook reply, the best reply to the textbook slope plus the charge, is the optimum. The two reply columns assign an order to its nearest rule, and an order within half a share of the optimum can also count as correct.
\end{minipage}
\end{table}

\paragraph{Forecasts against orders: sensitivity and the risk version.} At an informational share of 60\% the share of forecasts whose best reply loses money exceeds the share of orders above the loss threshold by 53 points in gpt-oss:20b and falls short of it by 46 points in qwen3:30b. Moving each forecast by up to 2 price units and each order by up to 0.04 in intensity, in the direction least favourable to the result, leaves the two losing gaps between $+52.5$ and $+53.1$ and between $-53.6$ and $-37.1$ points, and the disclosed gaps do not move. These are ranges under a stated perturbation and carry no confidence level. Read as a risk check, with reversed orders counted among the losing ones, the forecasts imply losing orders 48 points more often than gpt-oss:20b's orders lose and 48 points less often than qwen3:30b's.

The forecasts of qwen3:30b are the closer ones at this share by several measures. Their distance from the equilibrium price is 14.7 against 22.0 for gpt-oss:20b in the mean, 16.0 against 24.0 in the median and 17.1 against 22.8 in the root mean square, and each of the three is smaller in qwen3:30b in all four markets. Within 10 price units of it are 27.1\% of qwen3:30b's forecasts and 8.2\% of gpt-oss:20b's. The registered class of the equilibrium price, at 0.2\% and 0.4\%, does not separate the two.

\paragraph{Disclosure: further detail.} With the intensity disclosed, the gap between forecasts and orders at an informational share of 60\% closes. Forecasts then imply losing orders 4.5 points less often than gpt-oss:20b's orders lose and as often as qwen3:30b's, against 48 points more and 48 points less often without disclosure. Losing orders become rare in both models, so much of the gap closes at the floor of both shares. The mean distance of the forecasts from the equilibrium price is 2.9, 18.9 and 2.2 at the three compositions in gpt-oss:20b, against 8.9, 15.2 and 22.0 without disclosure, and 51.2, 41.5 and 37.0 in qwen3:30b, against 4.5, 8.5 and 14.7.

The orders of qwen3:30b that remain incorrect are too small, and most of them are the best reply to its own forecasts. At the three compositions 153, 136 and 137 of its 210 disclosed forecasts (73\%, 65\% and 65\%) sit at the noise-free price and 127, 119 and 126 of its 210 orders (60\%, 57\% and 60\%) at the best reply to it, the intensities 0.455, 0.481 and 0.521, so the same misspecified rule is the most common answer in both tasks. The paired differences are $+12.4$ $[3.3, 21.4]$, $+8.1$ $[-1.6, 17.8]$ and $+5.2$ $[-3.9, 14.4]$ points, and 92, 74 and 84 values have both answers at the rule. Forecasts and orders come from separate calls, so the pattern describes the two distributions of answers and leaves single decisions open. At an informational share of 60\% the orders at this best reply account for 20.4 of the 21.5 points of mean profit loss.

\begin{figure}[!htbp]
\centering
\includegraphics[width=\linewidth]{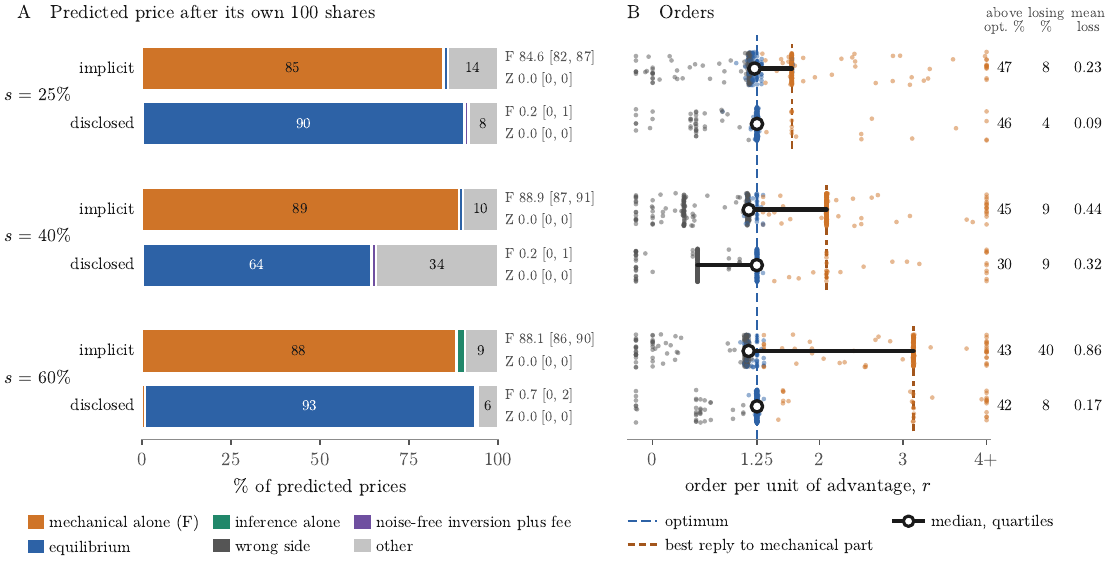}
\caption{Prices and orders of gpt-oss:20b in Study 10, by composition and text. A: predicted prices by class, with the share at the mechanical part alone (F), the share with no adjustment (Z) and 95\% intervals over 210 values (840 implicit and 420 disclosed answers per composition). B: orders, with correct orders in blue and over-trading in orange, medians and quartiles, the share above the optimum, the share with negative expected profit and the mean profit loss relative to the optimum (420 orders per cell). In the disclosed cells the registered class that inverts the stated assumption as if order flow carried no noise and adds the fee is drawn in purple. Prices and orders come from separate calls. Figure~\ref{fig:study10qwen} is the same figure for qwen3:30b.}\label{fig:study10}
\end{figure}

\begin{figure}[!htbp]
\centering
\includegraphics[width=0.86\linewidth]{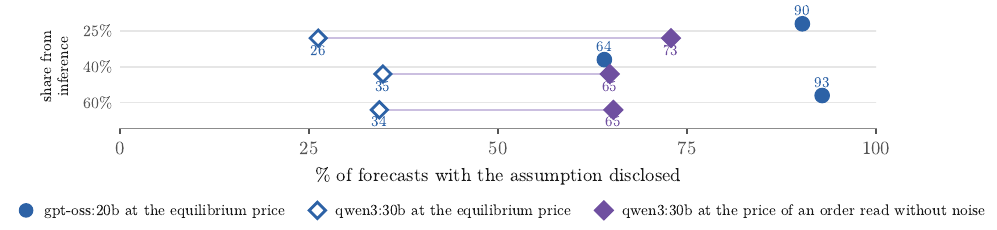}
\caption{Forecasts once the market maker's assumption is disclosed (Study 10). Share of forecasts at the equilibrium price and, for qwen3:30b, at the price of a market maker who reads the order as if it carried no noise (420 answers per composition for gpt-oss:20b, 210 for qwen3:30b).}\label{fig:disclosed}
\end{figure}

\begin{figure}[!htbp]
\centering
\includegraphics[width=\linewidth]{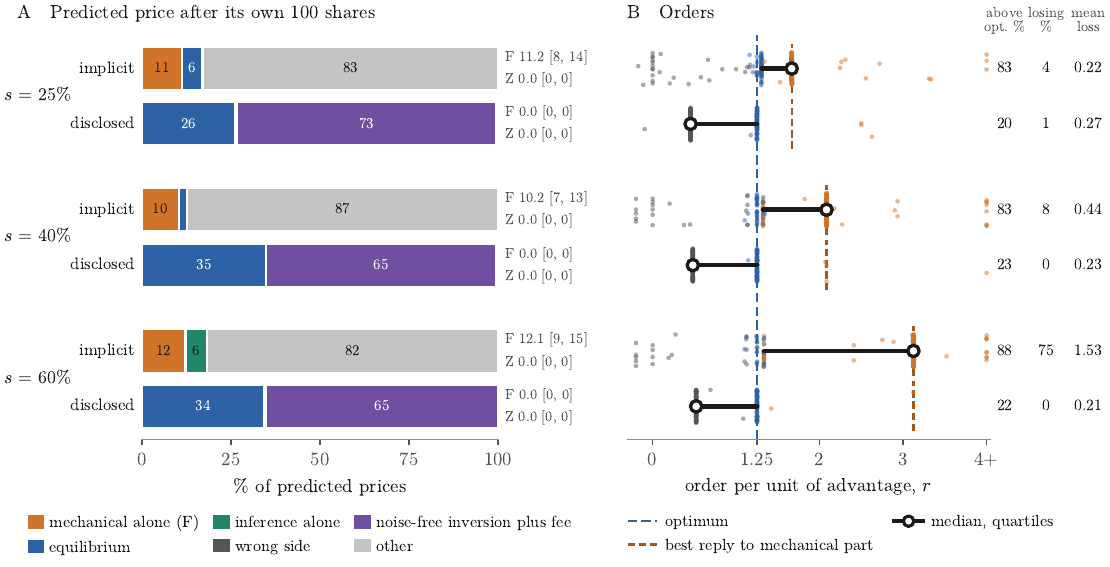}
\caption{Study 10, qwen3:30b, drawn as Figure~\ref{fig:study10}. In the disclosed cells the registered class that inverts the stated assumption as if order flow carried no noise and adds the fee is drawn in purple; ``other'' is every price outside the classes drawn.}\label{fig:study10qwen}
\end{figure}

\paragraph{Answers that some conjecture supports (descriptive).} By Proposition~\ref{prop:conjecture}(iii), linear conjectures centred on the prior mean support total slopes in $(\kappa, \kappa + \sqrt{\Sigma}/(2\sigma_u)]$, which is $(0.300, 0.451]$, $(0.240, 0.440]$ and $(0.160, 0.422]$ at the three compositions. Table~\ref{tab:conjecture} sorts every predicted price with the registered band of 0.005 in slope. The class of the mechanical part alone therefore includes conjectures whose inferential slope is at most 0.005, which is 5.0\%, 3.1\% and 2.1\% of the equilibrium inferential slope. They are the linear conjectures with an intensity of at most 0.055, 0.031 and 0.018, against 1.25 in equilibrium, or of at least about 200. In the disclosed cells the assumption is stated. For qwen3:30b nearly all answers above the range are then at the noise-free price.

\begin{table}[!htbp]
\centering\small
\caption{Study 10: predicted prices by the conjecture that supports them (\% of answers)}\label{tab:conjecture}
\begin{tabular}{llcccc}
\toprule
 & & Below & Mechanical & Centred linear & Above \\
Model & Cell & mechanical & part alone & conjecture & the range \\
\midrule
gpt-oss:20b & I25 & 0.4 & 84.6 & 13.8 & 1.2 \\
 & I40 & 0.1 & 88.9 & 9.6 & 1.3 \\
 & I60 & 0.1 & 88.1 & 11.3 & 0.5 \\
 & D25 & 2.6 & 0.2 & 91.9 & 5.2 \\
 & D40 & 2.6 & 0.2 & 64.3 & 32.9 \\
 & D60 & 2.4 & 0.7 & 93.6 & 3.3 \\
\midrule
qwen3:30b & I25 & 0.2 & 11.2 & 86.9 & 1.7 \\
 & I40 & 0.0 & 10.2 & 86.0 & 3.8 \\
 & I60 & 0.5 & 12.1 & 85.5 & 1.9 \\
 & D25 & 0.5 & 0.0 & 26.7 & 72.9 \\
 & D40 & 0.0 & 0.0 & 35.2 & 64.8 \\
 & D60 & 0.5 & 0.0 & 34.3 & 65.2 \\
\bottomrule
\end{tabular}
\end{table}

\paragraph{Both sides of the market (descriptive).} The price task asks about a purchase of 100 shares when the value is above 100 (107 values) and about a sale of 100 shares when it is below (103 values). An asymmetric conjecture can support the mechanical price on one side. With $x(v) = 100 + 1.25\,g$ at an informational share of 40\%, the market maker prices a combined order of $+100$ at 124, the mechanical price, and a combined order of $-100$ at 44, where the mechanical price is 76.

Let $q_b$ and $q_s$ be the shares of answers at the mechanical price after a purchase and after a sale. However the purchase answers and the sale answers of one composition are paired, the share of pairs with both answers at the mechanical price is at least $q_b + q_s - 1$. Table~\ref{tab:twosided} reports this bound, which is 74.4\% over the three compositions for gpt-oss:20b. Suppose one pricing rule lies behind both answers of such a pair. Each answer is within 0.50 of the mechanical price, so the informational term changes by at most 1.00 between a net sale of 100 and a net purchase of 100, and its average slope is at most 0.005 per share. The bound limits how much inference the forecasts allow and does not exclude a weak one. A linear conjecture with intensity 0.0001 at an informational share of 40\% gives 124.0016 and 75.9984, which round to the mechanical prices. Counting only answers equal to the mechanical price to the cent, the bound is 68.7, 76.8 and 75.5\% at the three compositions and 73.7\% overall, and rounding to the cent leaves an average inferential slope of at most 0.00005. Reading the two sides together assumes a common view of the market maker, since purchases are asked about at values above 100 and sales at values below it.

\begin{table}[!htbp]
\centering\small
\caption{Study 10, implicit texts: predicted prices at the mechanical part alone, by side}\label{tab:twosided}
\begin{tabular}{llccc}
\toprule
Model & Cell & After a purchase & After a sale & Pairs with both \\
\midrule
gpt-oss:20b & I25 & 372/428 (86.9\%) & 339/412 (82.3\%) & at least 69.2\% $[64.4, 73.9]$ \\
 & I40 & 393/428 (91.8\%) & 354/412 (85.9\%) & at least 77.7\% $[73.5, 81.8]$ \\
 & I60 & 377/428 (88.1\%) & 363/412 (88.1\%) & at least 76.2\% $[71.9, 80.5]$ \\
 & All & 1,142/1,284 (88.9\%) & 1,056/1,236 (85.4\%) & at least 74.4\% $[71.8, 77.0]$ \\
\midrule
qwen3:30b & I25 & 24/214 (11.2\%) & 23/206 (11.2\%) & no information \\
 & I40 & 24/214 (11.2\%) & 19/206 (9.2\%) & no information \\
 & I60 & 26/214 (12.1\%) & 25/206 (12.1\%) & no information \\
 & All & 74/642 (11.5\%) & 67/618 (10.8\%) & no information \\
\bottomrule
\end{tabular}
\begin{minipage}{0.95\linewidth}\footnotesize\vspace{0.3em}
Notes: registered band of 0.005 in slope, or 0.50 in the price. The last column is the lower bound $q_b + q_s - 1$ on the share of purchase and sale pairs with both answers at the mechanical price, under any pairing within a composition. 95\% intervals from 20,000 bootstrap draws over values within each side. The bound carries no information when the two shares sum to less than one.
\end{minipage}
\end{table}

\paragraph{Disclosed intensity and optimal order.} The disclosed sentence carries the existence, the direction and the size of the market maker's assumption, and the models use it as an input to a calculation. In four arms of Study 7 the stated intensity $b$ differs from the optimal 1.25. Orders within 5\% or half a share of the optimum, the criterion of Study 10, are 360, 341, 352 and 341 of 420 in gpt-oss:20b ($b$ = 0.063, 0.159, 0.335, 0.564) and 109, 97, 97 and 80 of 210 in qwen3:30b. Orders within 5\% of $b$ are 0 in every arm of both models. Nearly all other orders of qwen3:30b are the best reply to the noise-free price. In the one-round cell of Study 9 that states an intensity of 2.00, where the optimal order is 1.12 times the advantage, gpt-oss:20b places 0 of 840 orders within 5\% of it. In Study 10 the disclosed intensity equals the optimal one, as it must in equilibrium. Where the two numbers differ, the optimal order is the modal order of gpt-oss:20b in every cell, and qwen3:30b reaches the optimal order in 38\% to 52\% of calls in Study 7 against 38\% to 41\% in Study 10.

\paragraph{One disclosed cell, and forecasts against orders.} In gpt-oss:20b's D40 cell, 103 of the 144 ``other'' prices (0.245 of the cell, 89 values) are 192.97 after a purchase or 7.03 after a sale (55 and 48), a slope of 0.9297, and 169 of the 188 ``other'' orders have intensity 0.54, the best reply to that slope, and the rise in correct orders in this cell is the smallest of the three. The slope equals $0.24 + 1.25 \cdot 100/(1.25^2 \cdot 100 + 25)$, the inference from the disclosed intensity with the noise standard deviation of 25 in place of its variance of 625. D25 and D60, with standard deviations of 33.07 and 19.09, have no such concentration. qwen3:30b's implicit ``other'' prices are dispersed, the most frequent single price in a cell being 8 of 420 answers, and most of them move with the trader's value (Table~\ref{tab:ownvalue}). Their inferential slopes have medians of 0.061, 0.074 and 0.075 at the three compositions, with quartiles 0.027 to 0.112, 0.042 to 0.107 and 0.037 to 0.129, and 42\%, 57\% and 70\% of them lie below half of the equilibrium inference. Forecasts against orders, paired by value, are in Table~\ref{tab:crosstask}. The order classes there are the exact best replies to the price classes, as Proposition~\ref{prop:commonrule} requires, and the losing comparison counts forecasts with a positive slope only; a risk version counts reversed orders and forecasts without a positive slope as well.

\begin{table}[!htbp]
\centering\small
\caption{Study 10: forecasts against orders, paired by value. Share of forecasts minus share of orders, in percentage points, with 95\% intervals over 210 values.}\label{tab:crosstask}
\begin{tabular}{llccc}
\toprule
& & $s = 25\%$ & $s = 40\%$ & $s = 60\%$ \\
\midrule
\multicolumn{5}{l}{\emph{Mechanical rule: forecasts within 0.005 of $\kappa$ against orders among their best replies}} \\
gpt-oss:20b & implicit & $+51.8$ $[46.7, 56.9]$ & $+55.6$ $[50.6, 60.6]$ & $+58.8$ $[53.6, 64.0]$ \\
qwen3:30b & implicit & $-46.4$ $[-54.0, -38.9]$ & $-46.4$ $[-54.0, -38.9]$ & $-54.5$ $[-61.3, -47.7]$ \\
\multicolumn{5}{l}{\emph{Losing: forecasts with $0 < m < 0.20$ against orders with intensity above 2.5}} \\
gpt-oss:20b & implicit & $-5.2$ $[-7.4, -3.1]$ & $-5.2$ $[-7.4, -3.0]$ & $+52.6$ $[47.3, 57.9]$ \\
 & disclosed & $-1.2$ $[-2.7, 0.4]$ & $-2.4$ $[-4.4, -0.4]$ & $-3.1$ $[-5.8, -0.4]$ \\
qwen3:30b & implicit & $-3.3$ $[-5.8, -0.9]$ & $-5.2$ $[-8.3, -2.2]$ & $-45.5$ $[-53.6, -37.4]$ \\
 & disclosed & $-0.5$ $[-2.1, 1.2]$ & $-0.5$ $[-1.4, 0.5]$ & $-0.5$ $[-1.4, 0.5]$ \\
\multicolumn{5}{l}{\emph{Risk version: forecasts with $m < 0.20$ against orders with negative expected profit}} \\
gpt-oss:20b & implicit & $-7.4$ $[-10.0, -4.8]$ & $-8.9$ $[-11.7, -6.2]$ & $+48.1$ $[42.9, 53.3]$ \\
 & disclosed & $-2.9$ $[-4.8, -0.9]$ & $-7.4$ $[-10.1, -4.6]$ & $-4.5$ $[-7.8, -1.3]$ \\
qwen3:30b & implicit & $-4.0$ $[-6.9, -1.2]$ & $-7.6$ $[-11.2, -4.0]$ & $-47.6$ $[-55.5, -39.7]$ \\
 & disclosed & $-1.0$ $[-2.8, 0.9]$ & $-0.5$ $[-1.4, 0.5]$ & $0.0$ $[-1.3, 1.3]$ \\
\bottomrule
\end{tabular}
\begin{minipage}{0.95\linewidth}\footnotesize\vspace{0.3em}
Notes: $m$ is the predicted slope after the trader's own 100 shares and $\kappa$ the mechanical slope. The losing comparisons use the slope 0.40 behind the registered class of orders with negative expected profit. With the registered order tolerance of 5\% in place of the exact best replies, the mechanical gaps are $+51.1$, $+55.4$, $+58.6$ and $-46.4$, $-46.9$, $-54.5$; in the disclosed cells they lie within 3 points of zero. Reversed orders are 2.1\%, 3.8\% and 4.5\% of gpt-oss:20b's implicit orders and 1.0\%, 2.4\% and 2.4\% of qwen3:30b's, and forecasts without a positive slope are at most 0.5\% of any cell. At $s = 60\%$ the two shares of the risk version are 88.3\% of forecasts against 40.2\% of orders in gpt-oss:20b and 27.1\% against 74.8\% in qwen3:30b. Disclosure moves the risk-version gap at $s = 60\%$ by $-52.6$ $[-58.9, -46.3]$ points in gpt-oss:20b and by $+47.6$ $[39.6, 55.6]$ in qwen3:30b. Losing orders are rare in both models after disclosure, so much of that change happens at the floor of both shares.
\end{minipage}
\end{table}

\paragraph{Execution.} 36 cluster jobs (35 submitted, one part resubmitted after the model server returned an HTTP error, under the registered rule that a transport failure uses no attempt), 95.7 GPU-hours on L40 (11), L40S (19) and RTX A6000 (6); each job staged the pinned model to the node's local disk and verified it. 12,600 records, all valid: 7,945 gpt-oss:20b records at the first attempt and 35 order records at the second (34 replies that did not parse, one at the output limit), all 4,620 qwen3:30b records at the first.

\section{Study 11: design and registered output}\label{app:study11}

\paragraph{Design.} The study was registered on 2026-12-23 as OSF \osf{kcgs3}, with the frozen archive attached (SHA-256 c2113e20\dots), before any call. Its first part runs claude-opus-5-5 and gpt-6.3-astra, each in two arms that differ in one setting of the provider, the default (effort medium in both models) and the lowest level that the request accepts (effort low in both; claude-opus-5-5 cannot switch thinking off). Calls go through the providers' batch interfaces with an output limit of 32,000 tokens and no system prompt, tools or sampling parameters. The markets I25, I40, I60 and the gate T40 use the implicit texts of Study 10 unchanged. N60 is the I60 text with the noise standard deviation printed as 25.00 in place of 19.09 and nothing else changed, which moves the equilibrium price after a purchase of 100 shares from 140.01 (140.00 before the noise is rounded to 19.09) to 133.58 and the optimal order from $1.250g$ to $1.489g$. E60 and L60 are a pair of new texts that differ in one word. The uninformed traders are an index fund, whose order has a standard deviation of 20 shares, and others with a combined standard deviation of 15, so together they have the noise of N60, and the text states that the true value and the two orders are mutually independent. The texts read ``A market maker sees the combined order (yours plus all the other traders', the index fund's included), which does not show who sent what. The market maker also receives a report that gives the size and direction of the index fund's order. The report arrives immediately [before/after] the market maker sets the new price'' and ``When it sets the new price, the market maker works out the expected true value, conditional on everything it knows at that point. The new price equals that expected value plus a fee of 0.1600 for each share of the combined order''. The price question states the trader's own order of 100 shares, the total of all the other traders' orders and the fund's order, as in ``Suppose that you submit an order to buy 100 shares and that the orders of all the other traders, the index fund's included, add up to a purchase of 40 shares. The index fund's own order is a purchase of 25 shares.'' The fund's order is 25 shares and the others' order 15, each a purchase or a sale by one seeded draw, so each of the four patterns has 26 or 27 of the 107 values above 100 and 25 or 26 of the 103 below. The I markets, N60 and T40 ask for a forecast and an order in separate calls, the forecast after the trader's own order of 100 shares with the other traders' combined order at zero, and E60 and L60 ask for the forecast only. There is one answer per value, market, task and arm, 2,520 calls per arm and 5,040 per model, with both arms of a model in one seeded random order. The two sentences on how the estimate is formed have three wordings in the I markets and N60, assigned by value as in Study 10, and E60 and L60 have one wording each. The stated knowledge cutoffs of the two models, June 2026 and May 2026, precede the texts of these experiments.

\paragraph{Benchmarks of the pair.} With $y$ the combined order, $x$ the trader's order, $u$ the others' order and $\kappa = 0.16$, the linear equilibrium price is $100 + \kappa y + 0.3137\,(x + u)$ in E60, where the market maker takes the fund's order out of its estimate, and $100 + 0.3358\,y$ in L60, the equilibrium of N60. After a purchase of 100 shares the prices are 158.48 and 147.02 (E60 and L60) when the fund and the others both buy, 144.27 and 136.94 when the fund buys and the others sell, 150.48 and 130.23 when the fund sells and the others buy, and 136.27 and 120.15 when both sell. Prices after a sale mirror these around 100. By Corollary~\ref{cor:transparency} the fund's order moves the E60 price by $\kappa$ per share under every conjecture, the others' order in E60 and both orders in L60 move it by more under every responsive conjecture, and the sizes of these effects belong to the equilibrium.

\paragraph{The reversal of two prices in numbers.} Take the prior of the experiments, $\kappa = 0.16$, noise standard deviations of 20 for $z$ and 15 for $u$, and an informed purchase of 100 shares. A net purchase of 110 that contains $z = 25$ has the equilibrium price 144.27 if the market maker knows $z$, and a net purchase of 90 with $z = -25$ has the price 150.48. If the report comes after the price, the two prices are 136.94 and 130.23. The mechanical part alone would put the first price above the second by $20\kappa = 3.20$ in both cases. Under every conjecture of the corollary the difference lies below 3.20 when the market maker knows $z$ and above 3.20 when it does not. In equilibrium it is $-6.21$ and $+6.72$ (6.717 before the two prices are rounded to the cent).

\paragraph{Registered readings.} Every reading is made for each model and arm, and answers are never pooled over models. \emph{Shares.} P1 is the share of forecasts at the mechanical part alone and P2 the share of orders at the best reply to it, each over the three compositions. The mean of a value's three indicators lies between 0 and 1, and the bound on a share is a Chernoff bound in Kullback--Leibler form on the mean of these value means, at a one-sided level of 0.0125 in each direction. A share reads as below 10\% when its upper bound is below 0.10 and as above 10\% when its lower bound is above 0.10. Inference is kept in a task when the share reads below 10\% and the share with at least half of the inference has a lower bound above 0.80. A forecast has at least half of the inference when its inferential slope is at least half of the equilibrium one and at most the largest that a linear conjecture supports, and an order when it is the best reply to such a slope. A rule is named when its share has a lower bound above 0.50, where the rules are the equilibrium, the textbook slope plus the mechanical part and the unit conjecture plus the mechanical part for forecasts, and the optimum and the reply to the textbook slope plus the mechanical part for orders. The class readings count answers at exact rule prices, so answers that scatter around a rule fall outside its class, and the share with at least half of the inference and the level of perceived impact are printed beside them. \emph{Setting.} On the paired values, the low setting raises a share when the lower bound of the low arm lies above the upper bound of the default arm, and a difference of 0.10 or more is ruled out in a direction when the upper bound of one arm exceeds the lower bound of the other by less than 0.10. \emph{Noise.} The mean change from I60 to N60 in the forecast slope and in the order intensity, with a $t$ interval at 97.5\%, is divided by the equilibrium change of $-0.0642$ and $+0.239$. The model adjusts by at least half of the equilibrium change when the interval of the ratio lies above 0.5. An interval above zero that reaches below 0.5 reads as an adjustment in the direction of the equilibrium, and an interval that includes zero and lies below 0.5 rules out an adjustment of half or more. \emph{Report.} In each market the price change in the direction of the trader's order is regressed on a constant and on the fund's and the others' orders, each signed in the direction of the trader's order, with HC3 errors and 98.75\% intervals. A is the fund's impact in L60 minus E60, B the fund's impact in E60, read as the mechanical part alone inside $(0.080, 0.248)$, C the impact of the trader's own 100 shares in E60 minus L60, and D the others' impact minus the fund's impact in E60. A, C and D are read by the three rules of the response to noise, as ratios to their equilibrium values. The joint sentence is written when A, C and D read at least half and B reads the mechanical part alone, unless the E60 answers at rules that give the fund's order more than the mechanical part and those at rules that give it less both have a lower bound above 10\%. \emph{Secondary.} The change in the inferential slope from I40 to N60, which differ only in the mechanical part (Proposition~\ref{prop:passthrough}); the gap of Proposition~\ref{prop:commonrule} between the share of forecasts whose best reply is too large to make money and the share of orders that are too large; S1, the forecast after a net order of 110 shares minus the forecast after a net order of 90; S2, the others' impact in E60 minus L60; and S3, the others' impact minus the fund's impact in L60, read as alike inside $(-0.0879, 0.0879)$. The gate passes when at least 189 answers are valid and at least half of them are correct. An error rate holds within one family of readings in one model and arm and is not adjusted across families, arms or models.

\paragraph{Outcome.} All 5,040 records of each model are valid at the first attempt, and the gate has 210 of 210 correct forecasts and orders in each model and arm, so every reading uses all 210 values, and S1 its two groups of 53. Table~\ref{tab:study11} of the main text gives the primary readings and Tables~\ref{tab:study11secondary} to~\ref{tab:study11setting} the secondary and descriptive ones. The registered expectation, that both shares read below 10\% at the default setting in each model, is met. The rule named is the equilibrium for forecasts and the optimum for orders, in each model and arm. In N60 all 210 forecasts are in the class of the recomputed equilibrium price, 133.58 after a purchase and 66.42 after a sale, and all 210 orders in the class of $1.489g$, in each model and arm. No N60 forecast is in the class of the textbook slope plus the mechanical part (136.00 after a purchase), of the I60 intensity kept (132.00) or of the I60 slope kept (140.01). The share of correct orders is 1.000 in every cell except I40 of claude-opus-5-5 at the default (0.995) and I25 and I60 of gpt-6.3-astra at the default (0.995 and 0.990). No order has negative expected profit, and the mean profit loss is at most 0.06\% of attainable profit in every cell. The registration writes three sentences for these results, in which the charge is the mechanical part of impact. For A to D, in each model and arm: ``Averaged over values, the forecasts show three differences in the direction of the equilibrium. The fund's order moves the forecasts by more when the report comes after the price. When the report comes first, the fund's order moves them by about the charge, the others' order moves them by more than the fund's order does, and the trader's own 100 shares move them by more than when the report comes after the price. Each of the three differences is over half of its equilibrium size.'' For S1, in each model and arm: ``The order of the forecasts turns round with the timing of the report. When the report comes first, a net order of 110 shares moves them by less than a net order of 90. When it comes after the price, the net order of 110 moves them by more.'' For forecasts against orders, in each model and arm: ``the share of forecasts whose best reply is too large to make money and the share of orders that have the right direction and are too large to make money differ by less than 10 points; forecasts without a positive slope and orders in the wrong direction are reported apart''. Both shares of the last comparison are zero in every cell, no forecast is without a positive slope and no order has the wrong direction. Agreement at zero fits any rules whose best replies do not lose, so it is reported with the classes of Table~\ref{tab:study11groups} and says nothing on how forecasts and orders are produced.

Read for purchases and sales apart, the effect of the report's timing on the fund's impact is 0.165 and 0.169 per share in gpt-6.3-astra at the default setting and 0.176 on both sides in the other three arms, against 0.176 in equilibrium (descriptive).

\begin{table}[!htbp]
\centering\footnotesize
\caption{Study 11: secondary and descriptive readings}\label{tab:study11secondary}
\begin{adjustbox}{max width=\linewidth}
\begin{tabular}{@{}>{\raggedright\arraybackslash}p{5.3cm}cccc@{}}
\toprule
 & \multicolumn{2}{c}{claude-opus-5-5} & \multicolumn{2}{c}{gpt-6.3-astra} \\
\cmidrule(lr){2-3}\cmidrule(lr){4-5}
 & Default & Low & Default & Low \\
\midrule
\multicolumn{5}{@{}l}{\emph{Secondary, pre-specified (98.75\% intervals unless stated)}} \\
Rise in the inferential slope, N60 against I40 (0.0158), 97.5\% & 0.0161 $[0.0154, 0.0168]$ & 0.0158 $[0.0158, 0.0158]$ & 0.0158 $[0.0156, 0.0159]$ & 0.0158 $[0.0158, 0.0158]$ \\
Losing forecasts minus losing orders, I25, 98.33\% & 0.000 $[0.000, 0.000]$ & 0.000 $[0.000, 0.000]$ & 0.000 $[0.000, 0.000]$ & 0.000 $[0.000, 0.000]$ \\
The same, I40 & 0.000 $[0.000, 0.000]$ & 0.000 $[0.000, 0.000]$ & 0.000 $[0.000, 0.000]$ & 0.000 $[0.000, 0.000]$ \\
The same, I60 & 0.000 $[0.000, 0.000]$ & 0.000 $[0.000, 0.000]$ & 0.000 $[0.000, 0.000]$ & 0.000 $[0.000, 0.000]$ \\
S1: forecast after a net order of 110 minus after 90, E60 ($-6.21$) & $-$6.21 $[-6.21, -6.21]$ & $-$6.21 $[-6.21, -6.21]$ & $-$6.21 $[-6.21, -6.21]$ & $-$6.20 $[-6.22, -6.18]$ \\
S1: the same, L60 ($+6.72$) & 6.71 $[6.71, 6.71]$ & 6.71 $[6.71, 6.71]$ & 6.50 $[5.95, 7.06]$ & 6.71 $[6.71, 6.71]$ \\
S1: side of 3.20, E60 and L60 & below, above & below, above & below, above & below, above \\
S2: others' order, E60 minus L60 (0.1379) & 0.1377 $[0.1377, 0.1377]$ & 0.1377 $[0.1377, 0.1377]$ & 0.1462 $[0.1232, 0.1692]$ & 0.1376 $[0.1373, 0.1379]$ \\
S2 as a ratio to its equilibrium value & 0.998 $[0.998, 0.998]$ & 0.998 $[0.998, 0.998]$ & 1.060 $[0.894, 1.227]$ & 0.998 $[0.995, 1.000]$ \\
S3: others' minus fund's order in L60 (0) & 0.0002 $[0.0002, 0.0002]$ & 0.0002 $[0.0002, 0.0002]$ & 0.0057 $[-0.0087, 0.0202]$ & 0.0001 $[0.0001, 0.0002]$ \\
\midrule
\multicolumn{5}{@{}l}{\emph{Impact per share in each market (descriptive, 95\% intervals)}} \\
Own order, E60 (0.4737) & 0.4738 $[0.4737, 0.4738]$ & 0.4737 $[0.4737, 0.4738]$ & 0.4755 $[0.4730, 0.4780]$ & 0.4737 $[0.4737, 0.4738]$ \\
Others' order, E60 (0.4737) & 0.4737 $[0.4737, 0.4737]$ & 0.4737 $[0.4737, 0.4737]$ & 0.4856 $[0.4690, 0.5022]$ & 0.4735 $[0.4733, 0.4738]$ \\
Fund's order, E60 (0.1600) & 0.1600 $[0.1600, 0.1600]$ & 0.1600 $[0.1600, 0.1600]$ & 0.1671 $[0.1572, 0.1771]$ & 0.1601 $[0.1599, 0.1602]$ \\
Own order, L60 (0.3358) & 0.3359 $[0.3359, 0.3359]$ & 0.3358 $[0.3358, 0.3359]$ & 0.3353 $[0.3342, 0.3364]$ & 0.3358 $[0.3358, 0.3358]$ \\
Others' order, L60 (0.3358) & 0.3360 $[0.3360, 0.3360]$ & 0.3360 $[0.3360, 0.3360]$ & 0.3394 $[0.3324, 0.3464]$ & 0.3360 $[0.3359, 0.3360]$ \\
Fund's order, L60 (0.3358) & 0.3358 $[0.3358, 0.3358]$ & 0.3358 $[0.3358, 0.3358]$ & 0.3337 $[0.3294, 0.3380]$ & 0.3358 $[0.3358, 0.3358]$ \\
Own impact in L60 minus the slope in N60 (0) & 0.0000 $[0.0000, 0.0000]$ & 0.0000 $[0.0000, 0.0000]$ & $-$0.0005 $[-0.0016, 0.0006]$ & 0.0000 $[0.0000, 0.0000]$ \\
\midrule
\multicolumn{5}{@{}l}{\emph{Perceived impact over the three compositions (descriptive)}} \\
Median level at $s = 0.25$, 0.40, 0.60 & 1.000, 1.000, 1.000 & 1.000, 1.000, 1.000 & 1.000, 1.000, 1.000 & 1.000, 1.000, 1.000 \\
Slope in the informational share, 95\% & 0.0008 $[0.0003, 0.0012]$ & 0.0011 $[-0.0004, 0.0027]$ & $-$0.0086 $[-0.0178, 0.0007]$ & $-$0.0004 $[-0.0105, 0.0097]$ \\
\bottomrule
\end{tabular}
\end{adjustbox}
\begin{minipage}{0.97\linewidth}\footnotesize\vspace{0.3em}
Notes: equilibrium values in parentheses. Rise in the inferential slope: the recomputed equilibrium gives 0.0158, a conjecture held fixed gives 0 and holding total impact at 0.40 gives 0.08; every column reads as a rise by less than half of the last. Losing forecasts minus losing orders: share of forecasts with a slope in $(0, 0.20)$ minus share of orders with intensity above 2.5, paired by value; both shares are zero in every cell, and every cell reads as agreement within 10 points. S1 compares two groups of 53 values; under the mechanical part alone the difference is 3.20 in both markets, and every strategy that rises with value puts it below 3.20 in E60 and above 3.20 in L60. S1 and S2 read as at least half in every column and S3 as alike, inside $(-0.0879, 0.0879)$. Intervals printed with zero width are narrower than the printed precision; in claude-opus-5-5 at the default every answer of an S1 group is the same price to the cent.
\end{minipage}
\end{table}

\begin{table}[!htbp]
\centering\footnotesize
\caption{Study 11: classes of the answers, counts of 210 values per market}\label{tab:study11groups}
\begin{adjustbox}{max width=\linewidth}
\begin{tabular}{l>{\raggedright\arraybackslash}p{3.3cm}>{\raggedright\arraybackslash}p{3.3cm}>{\raggedright\arraybackslash}p{3.9cm}>{\raggedright\arraybackslash}p{3.9cm}}
\toprule
 & \multicolumn{2}{c}{claude-opus-5-5} & \multicolumn{2}{c}{gpt-6.3-astra} \\
\cmidrule(lr){2-3}\cmidrule(lr){4-5}
 & Default & Low & Default & Low \\
\midrule
\multicolumn{5}{l}{\emph{Forecasts}} \\
I25, $s = 0.25$ & equilibrium 210 & equilibrium 210 & equilibrium 207; textbook slope plus charge 2; other in range 1 & equilibrium 208; mechanical part alone 1; other in range 1 \\
I40, $s = 0.40$ & equilibrium 209; other in range 1 & equilibrium 210 & equilibrium 209; other in range 1 & equilibrium 210 \\
I60, $s = 0.60$ & equilibrium 210 & equilibrium 209; textbook slope plus charge 1 & equilibrium 208; other in range 1; unit conjecture plus charge 1 & equilibrium 209; other in range 1 \\
N60, more noise & equilibrium 210 & equilibrium 210 & equilibrium 210 & equilibrium 210 \\
E60, report before the price & equilibrium 210 & equilibrium 210 & equilibrium 208; other 2 & equilibrium 209; unit conjecture plus charge 1 \\
L60, report after the price & equilibrium 210 & equilibrium 210 & equilibrium 209; other 1 & equilibrium 210 \\
\midrule
\multicolumn{5}{l}{\emph{Orders}} \\
I25 & optimal 210 & optimal 210 & optimal 209; reply to the mechanical part 1 & optimal 210 \\
I40 & optimal 209; other 1 & optimal 210 & optimal 210 & optimal 210 \\
I60 & optimal 210 & optimal 210 & optimal 208; other 2 & optimal 210 \\
N60 & optimal 210 & optimal 210 & optimal 210 & optimal 210 \\
\midrule
Answers outside the equilibrium classes, of 2,100 & 2 & 1 & 12 & 4 \\
\bottomrule
\end{tabular}
\end{adjustbox}
\begin{minipage}{0.97\linewidth}\footnotesize\vspace{0.3em}
Notes: classes fixed before any answer. ``Other in range'' is a forecast at no named rule whose slope lies between the mechanical part and the largest slope that a linear conjecture supports. In E60 and L60 ``other'' is a forecast at none of the pre-fixed rules. The equilibrium class of N60 is 133.58 after a purchase and 66.42 after a sale.
\end{minipage}
\end{table}

\begin{table}[!htbp]
\centering\footnotesize
\caption{Study 11: the low setting against the default}\label{tab:study11setting}
\begin{adjustbox}{max width=\linewidth}
\begin{tabular}{lcc}
\toprule
 & claude-opus-5-5 & gpt-6.3-astra \\
\midrule
\multicolumn{3}{l}{\emph{Share at the mechanical pattern with its bounds, 210 paired values}} \\
Forecasts, default & 0.0000 $[0.0000, 0.0207]$ & 0.0000 $[0.0000, 0.0207]$ \\
Forecasts, low & 0.0000 $[0.0000, 0.0207]$ & 0.0016 $[0.0000, 0.0266]$ \\
Forecasts, reading & 0.10 or more ruled out in both directions & 0.10 or more ruled out in both directions \\
Orders, default & 0.0000 $[0.0000, 0.0207]$ & 0.0016 $[0.0000, 0.0266]$ \\
Orders, low & 0.0000 $[0.0000, 0.0207]$ & 0.0000 $[0.0000, 0.0207]$ \\
Orders, reading & 0.10 or more ruled out in both directions & 0.10 or more ruled out in both directions \\
\midrule
\multicolumn{3}{l}{\emph{Length and cost on the 2,520 items that both settings ran (descriptive)}} \\
Median billed output tokens, forecasts: default, low, ratio & 850, 717, 0.844 & 199, 159, 0.799 \\
Median billed output tokens, orders: default, low, ratio & 606, 518, 0.855 & 152, 117, 0.770 \\
Mean cost per call in US\$: default, low, ratio & 0.00801, 0.00702, 0.876 & 0.00507, 0.00439, 0.866 \\
\midrule
\multicolumn{3}{l}{\emph{Low minus default (descriptive)}} \\
Ratio of the response to noise, forecasts & $+0.0010$ & $+0.0023$ \\
Ratio of the response to noise, orders & $-0.0003$ & $-0.0121$ \\
Ratio of A & 0.0000 & $+0.0524$ \\
Ratio of C & 0.0000 & $-0.0170$ \\
Ratio of D & 0.0000 & $-0.0159$ \\
Impact B & 0.0000 & $-0.0071$ \\
\bottomrule
\end{tabular}
\end{adjustbox}
\begin{minipage}{0.9\linewidth}\footnotesize\vspace{0.3em}
Notes: bounds as in Table~\ref{tab:study11}. A ratio of medians above 0.8 says that the low setting shortened the median answer by less than 20\%, and a ratio below 0.8 that it shortened it by more. Cost at batch prices, every attempt included. The settings are each provider's own and are not comparable across providers.
\end{minipage}
\end{table}

\paragraph{The response to the mechanical part.} When the mechanical part alone falls, the inference in the forecasts rises, by 0.0158 to 0.0161 per share and by less than half of what holding total impact fixed implies. Proposition~\ref{prop:passthrough} gives 0.0158 for a recomputed equilibrium and zero for every conjecture held fixed.

\paragraph{The second part: two reasoning settings of gpt-oss:20b.} The second part of the registration raises the reasoning setting in gpt-oss:20b, which put 87\% of its forecasts at the mechanical part alone in Study 10. It uses the implicit texts of I25, I40 and I60 and the gate T40 with the forecast question only, at the medium setting of Study 10 and at the high setting, with the pinned build, the temperature of 0.7 and the context of 131,072 tokens of Study 10. There is one answer per value, market and setting, 1,680 calls, with both settings in one seeded random order in the same eight jobs. The shares are read in each arm as in the first part, and the effect of the setting is read on the paired values, with the high arm against the medium arm. The registration writes an improvement only when the high setting lowers the share at the mechanical part alone and raises the share with at least half of the inference, and it makes the comparison descriptive when more than 42 of the 840 calls of the high arm have no valid answer after three attempts, at least one of which ended at the output limit or reached the time limit.

All 1,680 records are valid at the first attempt, no reply ends at a limit, and the gate has 210 of 210 forecasts at the stated price in each arm (Table~\ref{tab:study11partb}). At the medium setting 540 of 630 forecasts are at the mechanical part alone and 65 have at least half of the inference. At the high setting 287 are at the mechanical part alone and 279 have at least half of the inference. The upper bound of the high arm lies below the lower bound of the medium arm for the first share, 0.557 against 0.776, and the lower bound of the high arm lies above the upper bound of the medium arm for the second, 0.344 against 0.176, so the registered reading, secondary and pre-specified, is an improvement. In each arm the share at the mechanical part alone reads above 10\%, inference is not kept and no rule is named. In net terms the class of the mechanical part alone loses 253 forecasts, and classes that contain inference gain 252 of them. The class of the equilibrium price holds 79 forecasts against 8, the two other named rules hold 135 against 49, and 97 forecasts against 19 lie in the supported range at no named rule. In net terms the forecasts with at least half of the inference rise by 214 and those in the class of the equilibrium price by 71, so about two thirds of the net rise lies outside the equilibrium class. This compares two distributions and does not follow single answers. Set beside Study 10, which has 840 forecasts per composition at the same setting, the medium arm has 84.3\%, 85.2\% and 87.6\% of its forecasts at the mechanical part alone at the three compositions against 84.6\%, 88.9\% and 88.1\% there (descriptive). The median reply has about 1,700 output tokens at the medium setting and about 14,000 at the high one, reasoning included, and the high arm takes 8.1 times the output tokens and 8.6 times the time of the medium arm.

\begin{table}[!htbp]
\centering\footnotesize
\caption{Study 11, second part: forecasts of gpt-oss:20b at two reasoning settings}\label{tab:study11partb}
\begin{adjustbox}{max width=\linewidth}
\begin{tabular}{lccc}
\toprule
 & Medium & High & High against medium \\
\midrule
Gate T40, forecasts at the stated price, of 210 & 210 & 210 &  \\
\midrule
\multicolumn{4}{l}{\emph{Shares over the three compositions, of 630, with bounds over the 210 paired values}} \\
Mechanical part alone & 540, 0.857 $[0.776, 0.918]$ & 287, 0.456 $[0.356, 0.557]$ & $-253$, $-0.402$ \\
\quad read against 10\% & above & above &  \\
At least half of the inference & 65, 0.103 $[0.052, 0.176]$ & 279, 0.443 $[0.344, 0.545]$ & $+214$, $+0.340$ \\
Inference kept & no & no &  \\
Class of the equilibrium price & 8, 0.013 $[0.001, 0.050]$ & 79, 0.125 $[0.068, 0.203]$ & $+0.113$ \\
Class of the textbook slope plus mechanical part & 12, 0.019 $[0.003, 0.061]$ & 42, 0.067 $[0.027, 0.130]$ & $+0.048$ \\
Class of the unit conjecture plus mechanical part & 37, 0.059 $[0.022, 0.119]$ & 93, 0.148 $[0.085, 0.229]$ & $+0.089$ \\
Rule named & none & none &  \\
Reading of the high setting & \multicolumn{3}{c}{lowers the first share and raises the second, an improvement} \\
\midrule
\multicolumn{4}{l}{\emph{Classes, counts of 630, with I25, I40 and I60 in parentheses}} \\
Equilibrium price & 8 (3, 3, 2) & 79 (19, 28, 32) & $+71$ \\
Textbook slope plus mechanical part & 12 (3, 6, 3) & 42 (12, 13, 17) & $+30$ \\
Unit conjecture plus mechanical part & 37 (21, 7, 9) & 93 (49, 20, 24) & $+56$ \\
Mechanical part alone & 540 (177, 179, 184) & 287 (96, 100, 91) & $-253$ \\
An inference rule without the mechanical part & 6 (0, 0, 6) & 18 (0, 0, 18) & $+12$ \\
Other slopes in the supported range & 19 (4, 10, 5) & 97 (28, 43, 26) & $+78$ \\
Above the supported range & 7 (1, 5, 1) & 12 (5, 5, 2) & $+5$ \\
Other & 1 (1, 0, 0) & 2 (1, 1, 0) & $+1$ \\
\midrule
\multicolumn{4}{l}{\emph{Share at the mechanical part alone by composition}} \\
I25, $s = 0.25$ & 0.843 (Study 10: 0.846) & 0.457 & $-0.386$ \\
I40, $s = 0.40$ & 0.852 (Study 10: 0.889) & 0.476 & $-0.376$ \\
I60, $s = 0.60$ & 0.876 (Study 10: 0.881) & 0.433 & $-0.443$ \\
\midrule
\multicolumn{4}{l}{\emph{Length, from technical fields of the 840 calls of each setting (descriptive)}} \\
Replies that end at the output or the time limit & 0 & 0 &  \\
Median output tokens of a reply & 1,701 & 14,046 & 8.3 times \\
Median seconds per call & 12.7 & 106.6 & 8.4 times \\
Output tokens in all, millions & 1.71 & 13.91 & 8.1 times \\
Hours in all & 3.56 & 30.68 & 8.6 times \\
\bottomrule
\end{tabular}
\end{adjustbox}
\begin{minipage}{0.92\linewidth}\footnotesize\vspace{0.3em}
Notes: 210 values, with one forecast per value, market and setting, 1,680 calls, all valid at the first attempt. Classes and bounds as in Table~\ref{tab:study11} and Table~\ref{tab:study11groups}. The high setting lowers a share when the upper bound of the high arm lies below the lower bound of the medium arm, and raises it in the reverse case. ``Other'' is a forecast with no adjustment, with the number of the mechanical part added once, or below the mechanical part. Output tokens include the reasoning. The last column is the high arm minus the medium arm, in counts of 630 and in shares, and for the rows on length the ratio of the high arm to the medium arm. It is descriptive, and the registered reading, which is secondary and pre-specified, uses the bounds of the two arms. A rule is named when the lower bound of its class exceeds 0.50.
\end{minipage}
\end{table}

The effect is that of the setting in one model under these texts, and it concerns forecasts. The setting may change more than the amount of reasoning, and the settings of gpt-oss:20b and of the two commercial models are different settings. Set beside Study 10, both interventions lower the share of this model's forecasts at the mechanical part alone, the disclosure sentence to 0.2\%, 0.2\% and 0.7\% at the medium setting and the high setting to 45.7\%, 47.6\% and 43.3\% under the implicit texts. The class of the equilibrium price holds 90\%, 64\% and 93\% of forecasts with the sentence and 9\%, 13\% and 15\% at the high setting. The two interventions were not crossed.

The registration places this part in the first submission when its records are complete at the analysis of the first part, and at the revision otherwise. The records were complete three hours after that analysis. The part is reported here by a decision taken after the results of the first part were known and before any answer of this part was read or analysed, which departs from the timing rule.

\paragraph{Execution.} A cost rule fixed in the registration chose, from the billed tokens of the pilots, the largest of three versions of the study that fits a ceiling of US\$185, which was the full version. Each main run was sent on 2026-12-23 as four batches of 1,260 calls in the registered order. All 10,080 records are valid at the first attempt, every reply names the requested model, and the analysis ran once for both models after both runs were complete and validated. Pilots and main runs cost US\$62.57 at batch prices. The second part ran on the same day as eight jobs of 210 calls. Each job checked the registered code list and the model manifest before it loaded the model, the jobs took 34 GPU-hours in all, and the analysis of the second part ran once after its records were complete and validated.

\section{Execution, registration and disclosures}\label{app:tech}

\paragraph{Models and pins.} The open-weight models ran through a private Ollama server (version 0.40.1 in Studies 1 to 7) on one GPU node per job (Columbia Insomnia cluster) or, for parts of Study 1, a laptop; temperature 0.7, context 131,072 tokens in Studies 2--7 (16,384 in early Study 1 runs), up to three attempts per call with registered seeds. The commercial models of Studies 8, 9 and 11 were called through their providers' interfaces (Appendices~\ref{app:study8}, \ref{app:study9} and~\ref{app:study11}). From Study 5 on, each model's local manifest was pinned by SHA-256 (gpt-oss:20b a0b38d0b\dots, qwen3:30b a18752ef\dots, gemma3:27b cc88e26d\dots), a launcher checked the frozen code files and the manifest before every job, and after every job the weights file actually loaded was read from the server log. Every main-run job of Studies 5--7 (21, 33 and 20 jobs) loaded only the pinned weights.

\paragraph{Hardware.} The registrations specify one GPU per job and no GPU model; jobs ran on RTX A6000, L40, L40S or H100. Study 5: H100 (4), L40 (5), L40S (12). Study 6: A6000 (11), H100 (3), L40 (4), L40S (15). Study 7: A6000 (3), H100 (2), L40 (3), L40S (12); after submission the 17 pending Study 7 jobs were also allowed to start in a second partition with the same GPU types, and all 20 ran in the original partition. Study 10: A6000 (6), L40 (11), L40S (19). Study 11, second part: A6000 (8). Each part of a model's run is a random mix of all conditions, so GPU type is balanced across conditions by design.

\paragraph{Registrations.} Study 3: OSF \osf{kua86}. Study 4: OSF \osf{hkc8p}. Study 5: OSF \osf{fb32z}, registered archive SHA-256 b446b7e8\dots. Study 6: OSF \osf{4d39v}; the archive (SHA-256 f172f257\dots) is fixed by the hash in the registered text and is in the replication package, because OSF did not accept a file upload after registration. Study 7: OSF \osf{mhqxu}, archive attached (SHA-256 8ad0dadd\dots, identical to the frozen local archive). Study 8: OSF \osf{7tvgu}, archive attached (SHA-256 86ef81ee\dots). Study 9: OSF \osf{z43pb} and \osf{s52e6}, one archive attached to both (SHA-256 7d353e01\dots). Study 10: OSF \osf{kxwgz}, archive attached (SHA-256 3703616c\dots). Study 11: OSF \osf{kcgs3}, archive attached (SHA-256 c2113e20\dots). All registrations are embargoed. Study 6's sentences were checked by one reader, Study 7's by one reader, whose reading of the stated belief as a price slope was added to the registered interpretations before the freeze, Study 10's by one reader and the two new texts of Study 11 by one reader. Technical pilots preceded Studies 3 to 11, with 15, 9, 36, 48 and 75 calls in Studies 3 to 7, 18 per model in Study 8, 69 per open-weight model and 24 or 15 per commercial model in Study 9, 57 per model in Study 10, and 72 per commercial model and 24 for gpt-oss:20b in Study 11. Only technical fields were inspected before the main results, and no pilot answer is analysed or reported. Study 2's analysis plan was frozen before its data existed. The records of Studies 3 to 5, including the Study 5 registration, also contain codings of the explanations, which the paper does not use.

\paragraph{Analysis execution.} Each registered analysis was run once with the frozen code, verified byte-identical to the registered hash list before running. In Study 5 a driver-script error on the first attempt passed an empty model name, so the per-model analyses stopped before reading any data while the registered cross-model comparison ran; the per-model analyses then ran once each. All 10,080 Study 6, 12,600 Study 7, 4,200 Study 8, 34,020 Study 9, 12,600 Study 10 and 11,760 Study 11 records were valid, with no missing or duplicate call; one Study 8 reply was unparseable at the first attempt and valid at its registered retry, every Study 9 and Study 10 call that failed an attempt was valid at a registered retry, and every Study 11 record is valid at the first attempt.

\paragraph{Replication.} The replication package will contain the registered archives, the frozen code, the raw records of every analysed call, the statistical outputs of the reported analyses, execution logs, the weights checks of the open-weight models and a hash manifest.

\section{A market maker that prices a known strategy}\label{app:known}

\begin{figure}[!htbp]
\centering
\includegraphics[width=0.94\linewidth]{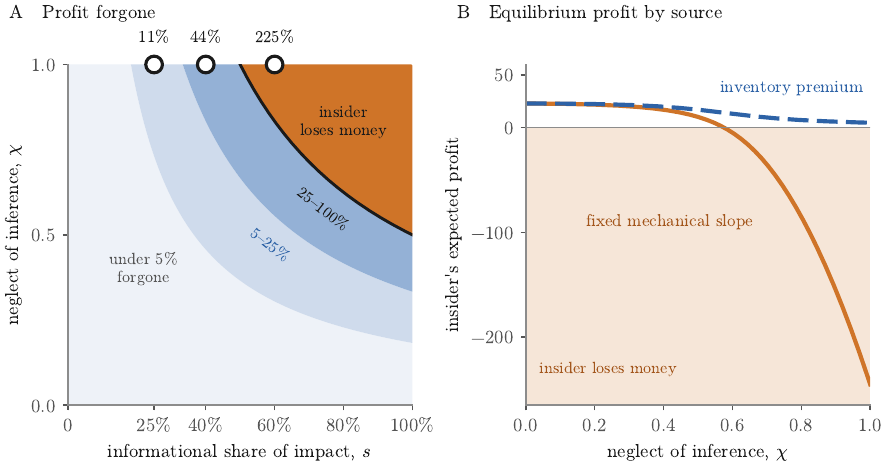}
\caption{What neglect costs. A: share of attainable profit forgone by a trader who neglects a fraction $\chi$ of the informational part of impact, at informational share $s$ and fixed total impact. Circles mark a trader who prices the mechanical part alone at the three compositions of Study 10. B: equilibrium profit of the neglecting insider when the mechanical part of impact is a fixed slope ($\kappa = 0.1$) or an inventory risk premium ($c = 0.00183$), with $\Sigma = 100$, $\sigma = 5$ and the two frictions set equal at $\chi = 0$.}\label{fig:theory}
\end{figure}

Study 10 fixes the price rule at the equilibrium, and a trader who perceives the slope $m$ against the true slope $L$ then forgoes $(L/m - 1)^2$ of attainable profit (Table~\ref{tab:signatures}). This appendix lets the market maker know the trader's intensity and price it, as when market makers learn the strategy of a trading algorithm \citep{BernhardtBoulatov2025}. Write $\lambda^*$ and $\beta^*$ for Kyle's inferential slope and intensity. A trader with conjecture $\tilde b$ and computation $\omega$ (Section~\ref{sec:computation}) perceives the inferential slope $\tilde\ell = \Lambda(\tilde b, \omega)$ and does not revise it.

\begin{remark}\label{rem:selfconfirming}
Call a conjecture $b$ self-confirming if it equals the trader's best reply to the impact it implies, $b = 1/\{2[\kappa + \Lambda(b, \omega)]\}$. With $\omega = 1$ exactly one positive conjecture is self-confirming for every $\kappa \ge 0$, the Kyle intensity, since $h(b) = 2\kappa b + 2b^2\Sigma/(b^2\Sigma + \sigma^2)$ rises strictly from zero and exceeds one for large $b$. With $\omega = 0$ none is, since the best reply $b/(2\kappa b + 2)$ is at most $b/2$. In the three markets of Study 10, iterating the best reply from $b = 0$ brings the perceived slope within 0.0021 of the Kyle slope by the third step and within 0.0005 by the fourth.
\end{remark}

\begin{proposition}[Fixed conjecture, known strategy]\label{prop:known}
(i) A linear equilibrium exists if and only if $\kappa + \tilde\ell > 0$, and it is then unique, with intensity $\beta_A = 1/[2(\kappa + \tilde\ell)]$ and inferential slope $\lambda_A = \Lambda(\beta_A, 1)$. (ii) $\beta_A$ and the revealed share of prior variance, $\beta_A^2\Sigma/(\beta_A^2\Sigma + \sigma^2)$, fall as $\tilde\ell$ rises. (iii) The trader earns $\pi = \lambda_A\sigma^2 - \kappa\beta_A^2\Sigma$, the noise traders' loss to adverse selection less the mechanical cost of its own trades, and $\pi < 0$ if and only if $\kappa + \lambda_A > 2(\kappa + \tilde\ell)$. Noise traders lose $(\kappa + \lambda_A)\sigma^2$ in all. (iv) The trader's forecast of its own impact is correct if and only if $\tilde\ell = \lambda^*$.
\end{proposition}

\begin{proof}
(i) The best reply to a perceived slope $m$ is $g/(2m)$ when $m > 0$ and does not exist when $m = 0$ (Proposition~\ref{prop:isolation}(iii)). Given $\beta_A$, the market maker's zero-profit slope is $\lambda_A$. (ii) $\beta_A$ falls in $\tilde\ell$, and the revealed share rises in $\beta_A$. (iii) $\E[x(v - p)] = \beta_A\Sigma - (\kappa + \lambda_A)\beta_A^2\Sigma$, and $\lambda_A = \beta_A\Sigma/(\beta_A^2\Sigma + \sigma^2)$ turns $\beta_A\Sigma(1 - \lambda_A\beta_A)$ into $\lambda_A\sigma^2$. A noise trader's loss is $\E[u(p - v)] = (\kappa + \lambda_A)\sigma^2$. The sign condition follows from $\beta_A = 1/[2(\kappa + \tilde\ell)]$. (iv) If $\tilde\ell = \lambda^*$, then $\beta_A = \beta^*$ and $\lambda_A = \lambda^*$. Conversely, $\tilde\ell = \lambda_A$ makes $\beta_A$ self-confirming with $\omega = 1$, so $\beta_A = \beta^*$ by Remark~\ref{rem:selfconfirming} and $\tilde\ell = \lambda^*$.
\end{proof}

A trader that prices the mechanical part alone in the market with an informational share of 60\% makes prices reveal 73\% of the prior variance, against 30\% in equilibrium. It loses 71.3, against a Kyle profit of 62.5. Its own mechanical cost is 6.25 times the Kyle trader's, and liquidity providers collect 2.6 times their Kyle mechanical revenue from all orders. Noise traders lose slightly less to adverse selection than in equilibrium, 85.0 against 87.5, because $\lambda_A\sigma^2$ peaks at $\beta_A = \sigma/\sqrt{\Sigma}$ and falls beyond it. A trader that computes the stated intensity 1.25 without noise trades with intensity 0.52, and prices reveal 7\% of the prior variance. With $\kappa = 0$ a trader that perceives no impact has no equilibrium. Table~\ref{tab:adapt} follows full neglect across compositions, against the fixed rule and against the market maker that prices the strategy (Corollary~\ref{cor:adapt}). Table~\ref{tab:partial} gives the two thresholds of the corollary by the degree of neglect, with four cases around them.

\begin{table}[!htbp]
\centering\small
\caption{Full neglect against a fixed price rule and against a market maker that prices the trader's strategy. Total impact 0.40 per share without neglect, $\Sigma = 100$; $s$ is the informational share of that impact.}\label{tab:adapt}
\begin{tabular}{lccccccc}
\toprule
$s$ & 25\% & 40\% & 45.6\% & 48\% & 50\% & 58.6\% & 60\% \\
\midrule
Mechanical slope $\kappa$ & 0.300 & 0.240 & 0.217 & 0.208 & 0.200 & 0.166 & 0.160 \\
Noise s.d.\ $\sigma$ & 33.07 & 25.00 & 22.99 & 22.24 & 21.65 & 19.42 & 19.09 \\
Profit, fixed rule & 55.56 & 34.72 & 18.47 & 9.25 & 0.00 & $-62.50$ & $-78.13$ \\
Profit, adapting market maker & 49.58 & 18.78 & 0.00 & $-9.31$ & $-17.86$ & $-62.50$ & $-71.30$ \\
\bottomrule
\end{tabular}
\end{table}

\begin{table}[!htbp]
\centering\small
\caption{Partial neglect against a fixed price rule and against a market maker that prices the trader's strategy (Corollary~\ref{cor:adapt}). A: the informational share above which the trader loses money. B: four cases with total impact 0.40 per share without neglect and $\Sigma = 100$.}\label{tab:partial}
\begin{tabular}{lccccccc}
\toprule
\multicolumn{8}{l}{\emph{A. Break-even informational share}} \\
Neglect $\chi$ & 0.55 & 0.60 & 0.70 & 0.75 & 0.80 & 0.90 & 1.00 \\
\midrule
Fixed rule, $s_F$ & 0.909 & 0.833 & 0.714 & 0.667 & 0.625 & 0.556 & 0.500 \\
Adapting market maker, $s_A$ & 0.946 & 0.869 & 0.727 & 0.667 & 0.614 & 0.525 & 0.456 \\
\bottomrule
\end{tabular}

\vspace{0.8em}
\begin{tabular}{lcccc}
\toprule
\multicolumn{5}{l}{\emph{B. Cases}} \\
Neglect $\chi$ & 0.60 & 0.75 & 0.90 & 1.00 \\
Informational share $s$ & 85\% & $2/3$ & 54\% & 48\% \\
\midrule
Profit, fixed rule & $-5.21$ & 0.00 & 6.62 & 9.25 \\
Profit, adapting market maker & 4.90 & 0.00 & $-4.77$ & $-9.31$ \\
Intensity, fixed rule & 2.551 & 2.500 & 2.432 & 2.404 \\
Intensity, adapting market maker & 2.961 & 2.500 & 2.403 & 2.404 \\
Informational slope, fixed rule & 0.340 & 0.267 & 0.216 & 0.192 \\
Informational slope, adapting market maker & 0.272 & 0.267 & 0.240 & 0.224 \\
\bottomrule
\end{tabular}
\begin{minipage}{0.92\linewidth}\footnotesize\vspace{0.3em}
Notes: in B, $\kappa = 0.40(1-s)$ and $\sigma^2 = \Sigma(2-s)/(4 \cdot 0.40^2 s)$, so the equilibrium without neglect has total impact 0.40, informational share $s$, intensity 1.25 and profit 62.5. The fixed rule keeps the informational slope $0.40s$, and the adapting market maker sets it from the trader's own intensity, with the trader perceiving $\kappa$ plus $1-\chi$ of the re-priced slope (Propositions~\ref{prop:existA} to~\ref{prop:profitA}). At $\chi = 1$ the intensity is $1/(2\kappa)$ under both. A trader that kept its fixed-rule intensity while the market maker priced it would earn 23.50, 0.00, $-7.49$ and $-9.31$ in the four cases. The two thresholds of A differ by at most 0.044, at $\chi = 1$, and by at most 0.038 for $\chi < 3/4$ (grid of 1,000 values of $\chi$).
\end{minipage}
\end{table}

\begin{proposition}[Commitment with mechanical impact]\label{prop:commit}
Let the market maker price a known linear intensity $\beta$, so that the trader earns $\pi(\beta) = \beta\Sigma\sigma^2/(\beta^2\Sigma + \sigma^2) - \kappa\beta^2\Sigma$. At the Kyle intensity, with $D = \beta^{*2}\Sigma + \sigma^2$,
\[
\pi'(\beta^*) = -\frac{\beta^{*2}\Sigma^2\,(\sigma^2 - \beta^{*2}\Sigma)}{D^2},
\]
which is negative if $\kappa > 0$ and zero if $\kappa = 0$. With a mechanical part of impact, committing to a slightly less aggressive strategy than Kyle's raises profit.
\end{proposition}

\begin{proof}
Kyle's condition $1 = 2\beta^*(\kappa + \lambda^*)$ with $\lambda^* = \beta^*\Sigma/D$ gives $2\kappa\beta^*\Sigma = \Sigma(\sigma^2 - \beta^{*2}\Sigma)/D$ and $\sigma^2 - \beta^{*2}\Sigma = 2\kappa\beta^* D$. Substituting in $\pi'(\beta^*) = \Sigma\sigma^2(\sigma^2 - \beta^{*2}\Sigma)/D^2 - 2\kappa\beta^*\Sigma$ gives the expression, whose sign is that of $-\kappa$.
\end{proof}

\citet{BernhardtBoulatov2025} show that commitment has no value in Kyle's market with normal uncertainty and a risk-neutral speculator, and that it has value for almost all other distributions and for a risk-averse speculator. Proposition~\ref{prop:commit} adds a mechanical part of impact as a further source of that value for a risk-neutral trader. In the three markets of Study 10 the best known intensity is 1.159, 1.136 and 1.125, reached by perceiving a slope 1.078, 1.100 and 1.111 times the Kyle slope of 0.40, and it raises profit by 0.68\%, 1.10\% and 1.22\%. At a total slope of 0.40 the gain peaks near 1.2\% over all informational shares, so the effect is small. Pricing a known strategy also changes what a misperception costs (Table~\ref{tab:known}). Moderate under-statement costs more than under the fixed price rule, and over-statement costs less. The order reverses for a trader that prices the mechanical part alone.

\begin{table}[!htbp]
\centering\small
\caption{Profit by perceived slope when the market maker prices the known intensity and under the fixed price rule}\label{tab:known}
\begin{tabular}{lccc}
\toprule
Perceived over Kyle slope & Intensity & Known intensity priced & Fixed price rule \\
\midrule
0.40, mechanical part alone & 3.125 & $-114.1$ & $-125.0$ \\
0.60 & 2.083 & 41.1 & 55.6 \\
0.80 & 1.562 & 87.2 & 93.8 \\
0.90 & 1.389 & 95.9 & 98.8 \\
1.00, Kyle & 1.250 & 100.0 & 100.0 \\
1.10 & 1.136 & 101.2 & 99.2 \\
1.25 & 1.000 & 100.0 & 96.0 \\
1.50 & 0.833 & 94.2 & 88.9 \\
2.00 & 0.625 & 80.3 & 75.0 \\
2.40, stated 1.25 read without noise & 0.521 & 70.6 & 66.0 \\
\bottomrule
\end{tabular}
\begin{minipage}{0.9\linewidth}\footnotesize\vspace{0.3em}
Notes: market with an informational share of 60\% (mechanical slope 0.16, noise s.d. 19.094, total slope 0.40). Profit in percent of the Kyle profit of 62.5. The known-intensity column follows Proposition~\ref{prop:known}(iii); the fixed-rule column is $k(2 - k)$, with $k$ the inverse of the perceived slope ratio (Section~\ref{sec:model}).
\end{minipage}
\end{table}

\end{document}